\documentclass[11pt,a4paper]{article}
\usepackage[a4paper]{geometry}
\usepackage{amssymb,latexsym,amsmath,amsfonts,amsthm,enumerate}
\usepackage{graphicx}
\usepackage{epstopdf}
\usepackage{tikz}
\usepackage{pgflibraryshapes}
\usetikzlibrary{arrows,decorations.markings}
\usepackage{subfigure}
\usepackage{overpic}
\usepackage{fullpage}
\usepackage{comment,verbatim}
\usepackage{hyperref}
\usepackage{color}
\usepackage{mathrsfs}
\usepackage[title,titletoc]{appendix}
\usepackage{ulem}
\usepackage{enumitem}
\usepackage{authblk}
\usepackage[numbers,sort&compress]{natbib}

\def\Im {\mathop{\rm Im}\nolimits}
\def\arg {\mathop{\rm arg}\nolimits}

\def\Ai {{\rm Ai}}

\def\Bes{{\rm Bes}}

\def\sgn {\mathop{\rm sgn}\nolimits}
\newtheorem{theorem}{Theorem}[section]
\newtheorem{lemma}[theorem]{Lemma}
\newtheorem{proposition}[theorem]{Proposition}
\theoremstyle{definition}
\newtheorem{remark}[theorem]{Remark}

\numberwithin{equation}{section}

\numberwithin{equation}{section}
\begin{document}

\title{Space-time asymptotics of a time-dependent sine-kernel determinant and Painlev\'e IV transitions}

\author[1,2]{Zhi-Xuan Meng}
\author[3]{Shuai-Xia Xu}
\author[4]{Yu-Qiu Zhao}
\affil[1]{Department of Mathematics, Sun Yat-sen University, Guangzhou 510275, China.}
\affil[2]{Department of Mathematics, Jiaying University, MeiZhou 514015, China.}
\affil[3]{Institut Franco-Chinois de l'Energie Nucl\'{e}aire, Sun Yat-sen University, Guangzhou 510275, China.}
\affil[4]{School of Science, Sun Yat-sen University, Shenzhen 518107, China}

\renewcommand{\thefootnote}{\fnsymbol{footnote}}
\footnotetext{Email addresses: mengzhx@mail3.sysu.edu.cn (Z.-X. Meng); xushx3@mail.sysu.edu.cn (S.-X. Xu); stszyq@mail.sysu.edu.cn (Y.-Q. Zhao)}

\date{}
\maketitle
\begin{abstract}
In the present paper, we study the Fredholm determinant $\det(I-\gamma \mathcal{K}_{x,t})$ of a time-dependent sine kernel and the corresponding solution to the defocusing nonlinear Schr\"odinger equation. For $\gamma\in[-1,1]$, we derive large-time and large-distance asymptotics  of the determinant in the space-like, time-like and transition regions. For fixed $0<|\gamma|<1$, second-order phase transitions are observed across the critical lines $x=\pm2t$. At $\gamma=\pm1$, a fourth-order phase transition occurs across $x=\mp2t$, respectively. These transitions are described in terms of special solutions to the Jimbo-Miwa-Okamoto $\sigma$-form of the Painlev\'e IV equation. We prove  pole-freeness of  these solutions on the relevant line and derive their asymptotic behavior including the connection formulas. Our analysis is based on the Riemann-Hilbert problems and the Deift-Zhou nonlinear steepest descent method.

\vskip .3cm
 \noindent
\textbf{2010 mathematics subject classification:} 33E17; 34E05; 34M55; 41A60
\vskip .3cm
 \noindent
\textbf{Keywords and phrases:} Sine kernel; defocusing nonlinear Schr\"odinger equations; Painlev\'e IV equation; Fredholm determinant;
 Riemann-Hilbert problems; Deift-Zhou method
\end{abstract}

\tableofcontents

\noindent

\section{Introduction}

In this paper, we study the asymptotics of the logarithm of the Fredholm determinant
\begin{equation}\label{D}
    D(x,t)=D(x,t;\gamma)=\ln\det(I-\gamma\mathcal{K}_{x,t}), 
\end{equation}
where $\gamma\in[-1,1]$ and $\mathcal{K}_{x,t}$ is the integral operator acting on $L^{2}(-1,1)$ with the time-dependent sine kernel
\begin{equation}\label{kernel}
    K_{x,t}(\lambda,\mu)=\frac{\sin(t(\lambda^{2}-\mu^{2})+x(\lambda-\mu))}{\pi(\lambda-\mu)},
\end{equation}
which is a particular case of the deformed sine kernel of \cite{S1996,MXZ2026}. The variables $x\in\mathbb{R}$ and $t\ge0$ are interpreted as space and time, respectively. The dependence on $\gamma$ is suppressed in the notation $D(x,t)$. Fredholm determinants associated with time-dependent deformations of the sine kernel arise in the studies of correlation functions of one-dimensional integrable quantum systems at zero or finite temperature \cite{CZ2003,IIKS1990,IIK1992,KBI1993,MXZ2025}. More general time-dependent deformations have been analyzed in \cite{KKMST2009,K2011}.

At $t=0$, the kernel \eqref{kernel} reduces to the classical sine kernel
\begin{equation}\label{eq:K0}
      K^{(\sin)}(\lambda,\mu; x)=\frac{\sin x (\lambda-\mu)}{\pi(\lambda-\mu)},
\end{equation}
which plays a central role in random matrix theory and the theory of one-dimensional free fermions. For $x>0$, its Fredholm determinant gives the gap probability in the bulk scaling limit of the Gaussian Unitary Ensemble (GUE), and also describes the probability that an interval contains no particles in the one-dimensional free Fermi gas at zero temperature. The sine-kernel determinant is connected with integrable equations. With $\mathcal{K}^{(\sin)}$ also denoting the corresponding operator on $L^{2}(-1,1)$, the function $\sigma_V(x)=x\frac{d}{dx}\ln\det(I-\gamma \mathcal{K}^{(\sin)})$ satisfies the $\sigma$-form of the Painlev\'e V equation
\begin{equation}\label{eq:sigmaPV}
(x\sigma_V'')^2+4(4\sigma_V-4x\sigma_V'-\sigma_V'^2)(\sigma_V-x\sigma_V')=0;
\end{equation}
see \cite{JMMS1980}.

The large $x$ asymptotics of the classical sine-kernel determinant have been studied extensively. For $\gamma=1$, the Fredholm determinant admits the asymptotic expansion
\begin{equation}\label{asym_sine}
    \ln\det(I-\mathcal{K}^{(\sin)})=-\frac{x^{2}}{2}-\frac{1}{4}\ln x+\frac{1}{12}\ln 2+3\zeta'(-1)+O(x^{-1}), \quad x\to+\infty,
\end{equation}
where $\zeta'(z)$ is the derivative of the Riemann zeta-function; see \cite{Dyson1976,DIKZ2007,Ehrhardt2006,Krasovsky2004}. For $\gamma\in(-\infty,1)$, one has, as $x\to+\infty$,
\begin{equation}\label{asym_sine_gamma}
    \ln\det(I-\gamma \mathcal{K}^{(\sin)})=4kx+2k^{2}\ln x+4k^{2}\ln2+2\ln(G(1-ik)G(1+ik))+O(x^{-1}),
\end{equation}
where $k=\frac{1}{2\pi}\ln(1-\gamma)$ and $G(z)$ denotes the Barnes $G$-function; see \cite{BW1983,BB1996,BDIK2017,BIP2019}. The sine-kernel determinant has also been studied on several disjoint intervals \cite{DIZ1997,FK2024,Charlier2021}, and asymptotic results for deformed sine kernels have been obtained in \cite{CT2024,X2024,IIKS1990,BI2014,BI2015,TW1996}. 

The function $D$ defined in \eqref{D} is related to a solution $q=q(x,t)$ of the defocusing nonlinear Schr\"odinger (NLS) equation
\begin{equation}\label{eq:dNLS}
    2|q|^{2}q=q_{xx}+2iq_{t},
\end{equation}
through the identity \cite[(6.25)]{IIKS1990}
\begin{equation}\label{D_xx}
    \frac{\partial^{2}}{\partial x^{2}}D(x,t)=-|q(x,t)|^{2}.
\end{equation}
The solution $q$ considered here is specified by the associated Riemann-Hilbert (RH) problem through \eqref{expression_q}. Moreover, we have the symmetry relations
\begin{equation}\label{sym}
    D(x,t;\gamma)=D(-x,t;-\gamma),\quad
    q(x,t;\gamma)=-q(-x,t;-\gamma).
\end{equation}
These symmetry relations allow us to relate the asymptotics for positive and negative $x$.

For $\gamma=1$, the asymptotics of $D$ in the $(x,t)$-plane for $x,t\ge0$ were studied in \cite{MXZ2026}, where we showed that a third-order phase transition occurs across the critical line $x=t$. This transition is characterized by a special solution to the Jimbo-Miwa-Okamoto $\sigma$-form of the Painlev\'e II equation. A Painlev\'e IV transition was found in \cite{MXZ2025} in the study of the zero-temperature correlation functions of the one-dimensional impenetrable Bose gas; see also \cite{DK2009,BEG2018} for related applications of the Painlev\'e IV equation in the asymptotics of orthogonal polynomials.

In the present paper, we study the asymptotics of $D$ and the corresponding solution $q$ to the defocusing NLS equation \eqref{eq:dNLS} in the $(x,t)$-plane for $x\in\mathbb{R}$, $t\ge0$ and $\gamma\in[-1,1]$. For $\gamma\in[-1,1)$, a main difficulty in the asymptotic analysis arises when the stationary point of the oscillatory phase approaches an endpoint of the integration interval. The phase in \eqref{kernel} is given by $\theta(\lambda)=t\lambda^{2}+x\lambda$. For $t>0$, its stationary point is $\lambda=-x/(2t)$, which lies outside the integration interval $(-1,1)$ when $|x|>2t$ and inside the interval when $|x|<2t$. These two cases correspond to the space-like and time-like regions, respectively. On the critical lines $x=\pm2t$, the stationary point coincides with an endpoint of the interval and phase transition occurs.

We derive asymptotic expansions  of $D$ in the space-like, time-like and transition regions.  For fixed $0<|\gamma|<1$, second-order phase transitions are observed in the leading-order asymptotics across $x=\pm2t$. These transitions are characterized by a special solution to the Jimbo-Miwa-Okamoto $\sigma$-form of the Painlev\'e IV equation. We establish the existence of this solution, prove its pole-freeness on the relevant line and derive its asymptotics including the connection formulas. In addition, we extend the results of \cite{MXZ2026} by deriving the asymptotics for $x\le0$ at $\gamma=1$. In this case, a fourth-order phase transition occurs across $x=-2t$ and is described by another solution to the $\sigma$-form Painlev\'e IV equation. This complements the third-order Painlev\'e II transition at $x=t$. The main results are stated below.

\subsection{Statement of results}

We state the asymptotic properties of the logarithm $D$ of the Fredholm determinant \eqref{D} and of the corresponding solution $q$ to the defocusing NLS equation \eqref{eq:dNLS} in several different regions in the $(x,t)$-plane. The regimes for $\gamma\in(-1,1)$ and $\gamma=1$ are illustrated in Figures \ref{region_gamma} and \ref{region_1}, respectively.  The asymptotics for $\gamma=-1$ follow from the symmetry relations \eqref{sym}. We first give the asymptotics of $D$ for $\gamma\in(-1,1)$, in which the Painlev\'e IV solution is characterized by Proposition \ref{thP4}.

    \begin{theorem}[Asymptotics of $D$ for $\gamma\in(-1,1)$]\label{th_gamma} 
	Let $D(x,t)$ be the Fredholm determinant defined in \eqref{D} with $\gamma\in(-1,1)$ and let $k=\frac{1}{2\pi}\ln(1-\gamma)$ and $l=\frac{1}{2\pi}\ln(1+\gamma)$, then we have the following asymptotic expansions in the regions described in Figure \ref{region_gamma}:
    \begin{figure}
        \centering
        \includegraphics[width=0.8\linewidth]{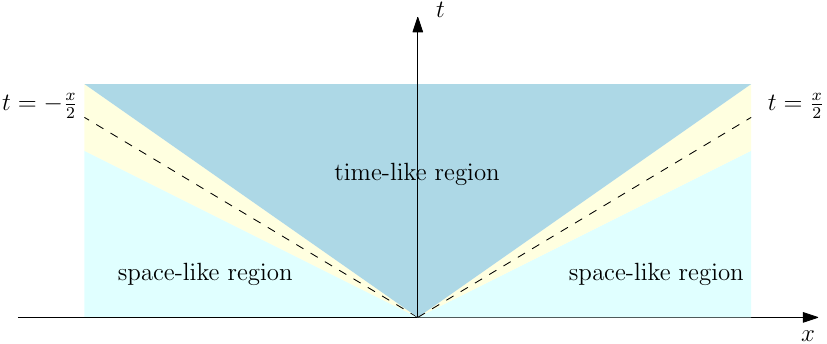}
        \caption{The space-like, time-like and transition regions for $\gamma\in(-1,1)$}
        \label{region_gamma}
    \end{figure}
  \begin{itemize}
    \item \textup{(Asymptotics in the space-like region)} 
    As $x\to\pm\infty$, we have uniformly for $0\le2t(1+t^{-\frac{1}{6}})\le|x|$ that
\begin{equation}\label{th1D}   D(x,t)=4kx+k^{2}\ln(x^{2}-4t^{2})+4k^{2}\ln2+2\ln(G(1-ik)G(1+ik))+O((x-2t)^{-1}),\quad x\to+\infty,
\end{equation}
\begin{equation}\label{th1D'}
    D(x,t)=-4lx+l^{2}\ln(x^{2}-4t^{2})+4l^{2}\ln2+2\ln(G(1-il)G(1+il))+O((|x|-2t)^{-1}), \quad x\to-\infty,
\end{equation}
where $G(z)$ denotes the Barnes G-function. 
    
\item \textup{(Asymptotics in the time-like region)} 
For any sufficiently small fixed constant $0<\delta<1$, as $t\to+\infty$, we have uniformly for $\frac{x}{2t}\in[-1+\delta,1-\delta]$ that 
  \begin{equation}\label{th2D}\begin{aligned}   
    D(x,t)=&2(k-l)x+\frac{x^{2}+4t^{2}}{2t}(k+l)+(3l^{2}+2kl)\ln(2t-x)+(3k^{2}+2kl)\ln(2t+x) \\&-\frac{3}{2}(k+l)^{2}\ln t+C+O(t^{-\frac{1}{2}}),
\end{aligned}\end{equation}
where $C$ is a constant independent of $x$ and $t$.

\item \textup{(Asymptotics in the transition region)}
For any large fixed constant $M_{1}>0$, as $t\to+\infty$, we have uniformly for $\frac{|x|}{2t}-1\in[- M_{1}t^{-\frac{1}{2}},t^{-\frac{1}{6}}]$ that
    \begin{equation}\label{th3D}
    \begin{aligned}
     D(x,t)=&4kx+\frac{k^{2}}{2}\ln t+k^{2}\ln(2t+x)-\int_{e^{\frac{\pi i}{4}}s}^{+\infty}\left[e^{-\frac{\pi i}{4}}\sigma_{IV}(e^{-\frac{\pi i}{4}}\tau;\gamma)
    +2k\tau-\frac{k^{2}\tau}{\tau^{2}+1}\right]\mathrm{d}\tau\\
    &+\frac{k^{2}}{2}\ln(1+|s|^{2})+2\ln(G(1-ik)G(1+ik))+\frac{9k^{2}}{2}\ln2+O(t^{-\frac{1}{2}}), \quad x>0,
           \end{aligned} \end{equation}
             \begin{equation}\label{th3D'}
    \begin{aligned}
     D(x,t)=&-4lx+\frac{l^{2}}{2}\ln t+l^{2}\ln(2t-x)-\int_{e^{\frac{\pi i}{4}}s}^{+\infty}\left[e^{-\frac{\pi i}{4}}\sigma_{IV}(e^{-\frac{\pi i}{4}}\tau;-\gamma)
    +2l\tau-\frac{l^{2}\tau}{\tau^{2}+1}\right]\mathrm{d}\tau\\
    &+\frac{l^{2}}{2}\ln(1+|s|^{2})+2\ln(G(1-il)G(1+il))+\frac{9l^{2}}{2}\ln2+O(t^{-\frac{1}{2}}), \quad x<0,
           \end{aligned} \end{equation}
where $s=e^{-\frac{\pi i}{4}}\sqrt{2t}\left(\frac{|x|}{2t}-1\right)$ and $\sigma_{IV}(s)=\sigma_{IV}(s;\gamma)$ is the solution to the Jimbo-Miwa-Okamoto $\sigma$-form of the Painlev\'e IV equation
\begin{equation}\label{eq:sigmaPIV}
    \left(\frac{\mathrm{d}^{2}\sigma}{\mathrm{d}s^{2}}\right)^{2}-4\left(s\frac{\mathrm{d}\sigma}{\mathrm{d}s}-\sigma\right)^{2}+4\frac{\mathrm{d}\sigma}{\mathrm{d}s}\left(\frac{\mathrm{d}\sigma}{\mathrm{d}s}+4\Theta\right)\left
    (\frac{\mathrm{d}\sigma}{\mathrm{d}s}+2\Theta+2\Theta_{\infty}\right)=0,
\end{equation}
    with $\Theta=0$ and $\Theta_{\infty}=\frac{i}{2\pi }\ln(1-\gamma)$. 
    
 \end{itemize}
    \end{theorem}

Let
\begin{equation}\label{def_H}
    H =\frac{1}{2}\sigma_{IV} +(\Theta+\Theta_{\infty})s,
\end{equation}
be the Hamiltonian of the Painlev\'e IV equation
\begin{equation}\label{eq:P4}
	    \frac{\mathrm{d}^{2}u}{\mathrm{d}s^{2}}=\frac{1}{2u}\left(\frac{\mathrm{d}u}{\mathrm{d}s}\right)^{2}+\frac{3}{2}u^{3}+4su^{2}+2(s^{2}+1-2\Theta_{\infty})u-\frac{8\Theta^{2}}{u},
	\end{equation}
and define the function $y$ by the following differential equation
\begin{equation}\label{p4_y}
    \frac{\mathrm{d}y}{\mathrm{d}s}=-(u+2s)y,
\end{equation}
as given in \cite{FIK2006,JM1981}. Then the asymptotics of $\sigma_{IV}$, $u$ and $y$ are given in the following proposition.

\begin{proposition}[Large $s$ asymptotics of Painlev\'e IV]\label{thP4}
Let $\gamma\in[-1,1)$ and set $k=\frac{1}{2\pi}\ln(1-\gamma)$, $l=\frac{1}{2\pi}\ln(1+\gamma)$. For the parameters $\Theta=0$, $\Theta_{\infty}=ik$ and the Stokes multipliers
\begin{equation}
    \{s_{1}=\frac{\gamma}{1-\gamma},\quad s_{2}=s_{3}=0,\quad s_{4}=-\frac{\gamma}{1-\gamma}\},
\end{equation}
there exists a unique pole-free solution $\sigma_{IV}(s)$ to the Jimbo-Miwa-Okamoto $\sigma$-form of the Painlev\'e IV equation \eqref{eq:sigmaPIV} on the line $s\in e^{-\frac{\pi i}{4}}\mathbb{R}$. We have the asymptotic expansions of the solution $\sigma_{IV}(s)$, as $e^{\frac{\pi i}{4}}s\to+\infty$,
\begin{equation}\label{th4H}
     \sigma_{IV}(s)=-2iks+\frac{k^{2}}{s}+O(s^{-3}), \quad\gamma\in[-1,1),
\end{equation}
and as $e^{\frac{\pi i}{4}}s\to-\infty$,
\begin{equation}\label{th5H}
    \sigma_{IV}(s)=2ils+\frac{3l^{2}+2kl}{s}+O(s^{-2}), \quad \gamma\in(-1,1),
\end{equation}
\begin{equation}\label{th5H_1}
    \sigma_{IV}(s)=\frac{4s^{3}}{27}-\frac{2ik}{3}s-\frac{1}{3s}-\frac{k^{2}}{s}+O(s^{-3}), \quad \gamma=-1.
\end{equation}
Moreover, we have the asymptotic expansions of $u$ and $y$, as $e^{\frac{\pi i}{4}}s\to+\infty$, 
\begin{equation}\label{th4u}
u(s)=-2s+O(s^{-1}), \quad \gamma\in[-1,1),
\end{equation}
\begin{equation}\label{th4y}
   y(s)= ik2^{2ik}s^{2ik-1}\frac{(1-\gamma)^{\frac{1}{2}}\Gamma(1-ik)}{\Gamma(1+ik)}+O(s^{-3}),\quad \gamma\in[-1,1),
\end{equation}
where $\arg s=-\frac{\pi}{4}$, and as $e^{\frac{\pi i}{4}}s\to-\infty$,
\begin{equation}\label{th5u}
u(s)=e^{s^{2}}\frac{\gamma l \Gamma(1+il)\Gamma(i(k+l))}{\sqrt{\pi}(1-\gamma)(1+\gamma)^{\frac{5}{2}}\Gamma(1-il)}2^{-ik-3il}s^{-2ik-6il}+O(s^{-1}),\quad \gamma\in(-1,1),
\end{equation}
\begin{equation}\label{th5u_1}
    u(s)=-\frac{2s}{3}+O(s^{-1}),\quad \gamma=-1.
\end{equation}
\begin{equation}\label{th5y}\begin{aligned}
    y(s)=&-\frac{2(k+l)\sqrt{\pi}e^{-s^{2}}}{\gamma\Gamma(1+i(k+l))}2^{i(k+l)}(1-\gamma^{2})s^{2il}-\frac{1}{s}\frac{il\Gamma(1+il)}{\Gamma(1-il)}2^{-2il}(1+\gamma)^{-\frac{3}{2}}s^{-4il-2ik}+O(s^{-2}) , \\ &\quad \gamma\in(-1,1),
\end{aligned}\end{equation}
\begin{equation}\label{th5y_1}
    y(s)=2e^{-\frac{2s^{2}}{3}}3^{2ik}s^{-2ik}\left[\frac{i}{3}s-\frac{i}{6s}-\frac{k}{2s}+\frac{ik^{2}}{2s}+O(s^{-3})\right],\quad \gamma=-1,
\end{equation}
where $\arg s=\frac{3\pi}{4}$.
\end{proposition}

\begin{remark}
    Let $m=\frac{x}{t}$, for $\gamma\in(-1,1)$, as $t\to+\infty$, it follows from \eqref{th1D} and \eqref{th2D} that
    \begin{equation}
D(x,t)=\left\{\begin{aligned}
  &  4mkt+O(\ln t), & \quad m>2,\\
  & \frac{1}{2}\left[k(m+2)^{2}+l(m-2)^{2}\right]t+O(\ln t) ,&\quad -2<m<2,\\
  &-4mlt+O(\ln t), &\quad m<-2.
        \end{aligned}\right.
 \end{equation}
 As $m\to2$ and for $\gamma\ne0$, the second derivative of the coefficient of the leading‑order asymptotics of $D$ is discontinuous at $m=2$, indicating a second-order phase transition. Similarly, a second-order phase transition occurs at $m=-2$. These two transitions can be described by the solution to the Jimbo-Miwa-Okamoto $\sigma$-form of the Painlev\'e IV equation, whose asymptotics are described in \eqref{th4H} and \eqref{th5H}.
\end{remark}

\begin{remark}
    As $x\to+\infty$, the asymptotic expansion of \eqref{th1D} remains valid for $\gamma\le-1$ and $0\le2t(1+t^{-\frac{1}{6}})\le x$.
\end{remark}

\begin{remark} The constants in  \eqref{th1D},   \eqref{th1D'}, \eqref{th3D} and \eqref{th3D'} are determined from the sine-kernel asymptotics \eqref{asym_sine_gamma} at $t=0$, together with uniform asymptotic expansions of the derivatives of $D$ with respect to $x$ and $t$.   Determining the constant $C$ in \eqref{th2D} requires evaluating a total integral of  the $\sigma$-form of the Painlev\'e IV equation in  \eqref{th3D} and \eqref{th3D'}. We will address this problem in a separate paper.\end{remark}

\begin{theorem}[Asymptotics of $D$ for $\gamma=1$]\label{th_1} 
	Let $D(x,t)$ be the Fredholm determinant defined in \eqref{D} with $\gamma=1$ and $l=\frac{1}{2\pi}\ln2$.  We have the following asymptotic expansions in the regions described in Figure \ref{region_1}.
    \begin{figure}
        \centering
        \includegraphics[width=0.7\linewidth]{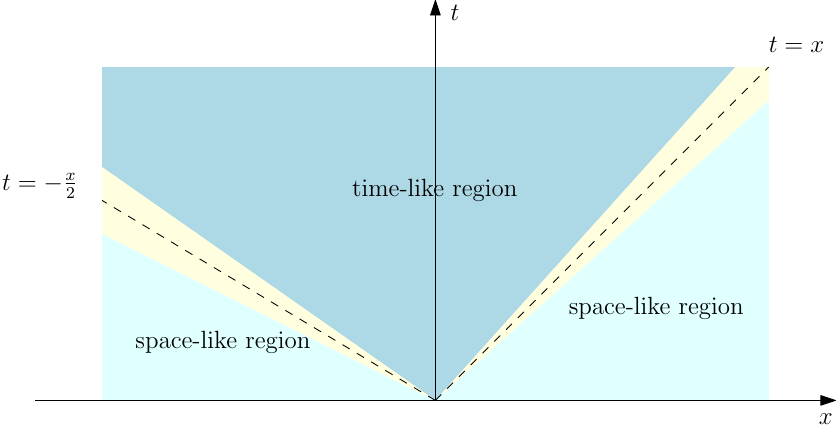}
        \caption{The space-like, time-like and transition regions for $\gamma=1$}
        \label{region_1}
    \end{figure}

 \begin{itemize}
    \item \textup{(Asymptotics in the space-like region)} 
    As $x\to+\infty$, we have uniformly for $0\le (1+t^{-\frac{5}{12}})t\le x$ that
    \begin{equation}\label{th1D_1}
D(x,t)=-\frac{2x^{2}+t^{2}}{4}-\frac{1}{8}\ln(x^{2}-t^{2})+\frac{1}{12}\ln2+3\zeta'(-1)+O((x-t)^{-1}),
\end{equation}
where $\zeta'(z)$ denotes  the derivative of the Riemann zeta function.
\item \textup{(Asymptotics in the transition region)} 
For any large fixed constant $M_{1}>0$, as $t\to+\infty$, we have uniformly for $\frac{x}{t}-1\in[-t^{-\frac{3}{5}}, t^{-\frac{5}{12}}]$  that
 \begin{equation}\label{th3D_1}
   \begin{aligned}
    D(x,t)=&-\frac{2x^{2}+t^{2}}{4}-\frac{1}{24}\ln t-\frac{1}{8}\ln(x+t)-\int_{s}^{+\infty}\left[\sigma_{II}(\tau)-\frac{\tau^{2}}{4}+\frac{\tau}{8(\tau^{2}+1)}\right]\mathrm{d}\tau\\&-\frac{1}{16}\ln(s^{2}+1)
-\frac{1}{24}\ln3 +\frac{1}{6}\ln2 +3\zeta'(-1)+O(t^{-\frac{1}{2}}),
   \end{aligned}\end{equation}
where $s=\left(\frac{4}{3t}\right)^{\frac{1}{3}}\left(x-t\right)$ and $\sigma_{II}$ satisfies the Jimbo-Miwa-Okamoto $\sigma$-form of  the Painlev\'e II equation
\begin{equation}\label{eq:sigmaPII}
\left(\sigma_{II}''\right)^{2}+4\left(\sigma_{II}'\right)^{3}-4s\left(\sigma_{II}'\right)^{2}+4\sigma_{II}'\sigma_{II}-\left(2\alpha\right)^{2}=0,
\end{equation}
with the parameter $\alpha=0$.
\item \textup{(Asymptotics in the time-like region)} 
   For any sufficiently small fixed constant $0<\delta<1$, as $t\to+\infty$,  we have uniformly for $\frac{x}{t}\in[-2(1-\delta),1- t^{-\frac{3}{5}}]$ that 
\begin{equation}\label{th2D_1}\begin{aligned}
       D(x,t)=&-\frac{(x+2t)^{4}}{108t^{2}}+\frac{8l(t-x)^{\frac{3}{2}}}{3\sqrt{3t}}+l^{2}\ln\left(\frac{(t-x)^{\frac{3}{2}}(10t-x)}{\sqrt{t}(x+2t)}\right)-\frac{1}{6}\ln\left(\frac{(x+2t)^{2}}{t}\right)\\
       &+C+O(t^{\frac{1}{2}}(t-x)^{-\frac{3}{2}}),
   \end{aligned}
   \end{equation}
   where
   \begin{equation}\label{C}\begin{aligned} 
    C=    \left(\frac{l^{2}}{2}+\frac{7}{24}\right)\ln3+2\zeta'(-1)+\ln (G(1+il)G(1-il)).
\end{aligned}\end{equation}

\item \textup{(Asymptotics in the transition region)}
For any large fixed constant $M_{1}>0$, as $t\to+\infty$, the asymptotic behavior of $D$ in the region  $ -\frac{x}{2t}-1\in[- M_{1}t^{-\frac{1}{2}},t^{-\frac{1}{6}}]$ is given in \eqref{th3D'}.

 \item \textup{(Asymptotics in the space-like region)} 
As $x\to-\infty$, the asymptotic behavior of $D$ in the region $0\le2t(1+t^{-\frac{1}{6}})\le-x$ is given in \eqref{th1D'}.

\end{itemize}
    \end{theorem}

\begin{remark}
   The results in \eqref{th1D_1}, \eqref{th3D_1} and \eqref{th2D_1} are obtained by extending the corresponding results in \cite{MXZ2026}, following an approach similar to that used in Section \ref{sec.3} to derive \eqref{th1D} and \eqref{th3D}, where the constant $C$ \eqref{C} can be determined by the connection formulae in \cite{ILP2018}.
    Moreover, the asymptotics of $D$ for $\gamma=-1$ can be obtained by substituting the results for $\gamma=1$ into the symmetry relation in \eqref{sym}.
\end{remark}
\begin{remark}
As $t\to+\infty$, for $\gamma=1$, with $m=\frac{x}{t}$, it follows from \eqref{th1D_1} and \eqref{th2D_1} that
\begin{equation}
    D(x,t)=\left\{\begin{aligned}
    &-\frac{(2m^{2}+1)t^{2}}{4}+O(\ln t), &\quad m>1,\\
       & -\frac{(m+2)^{4}t^{2}}{108}+\frac{8lt(1-m)^{\frac{3}{2}}}{3\sqrt{3}}+O(\ln t), &\quad -2<m<1,\\
       & -4mlt+O(\ln t), &\quad m<-2.
    \end{aligned}\right.
\end{equation}
    As $m\to1$, we observe a third-order phase transition, which can be characterized by a special solution to the Jimbo-Miwa-Okamoto $\sigma$-form of the Painlev\'e II equation; see \cite{MXZ2026}. As $m\to-2$, there is a fourth‑order phase transition, which can be characterized by the solution to the Jimbo-Miwa-Okamoto $\sigma$-form of the Painlev\'e IV equation in Proposition \ref{thP4}.
\end{remark}

\begin{theorem}[Asymptotics of $q$ for $\gamma\in(-1,1)$]\label{thq}
 Let $q(x,t)$ be the solution to the defocusing NLS equation in \eqref{eq:dNLS} associated to the Fredholm determinant \eqref{D}  and the relation \eqref{D_xx}. For $\gamma\in(-1,1)$, let $k=\frac{1}{2\pi}\ln(1-\gamma)$ and $l=\frac{1}{2\pi}\ln(1+\gamma)$, then we have the asymptotics of $q$:
    \begin{itemize}
    \item \textup{(Asymptotics in the space-like region)} 
   As $x\to\pm\infty$, we have uniformly for $0\le2t(1+t^{-\frac{1}{6}})\le|x|$ that
 \begin{equation}\label{th1q}\begin{aligned}
    q(x,t)=&\frac{4ik\Gamma(1-ik)}{\Gamma(1+ik)}\left[4(x-2t)\right]^{2ik-1}e^{2i(x-t)}-\frac{4ik\Gamma(1+ik)}{\Gamma(1-ik)}\left[4(x+2t)\right]^{-2ik-1}e^{-2i(x+t)}\\&+O((x-2t)^{-2}), \quad x\to+\infty,
 \end{aligned}\end{equation}
  \begin{equation}\label{th1q'}\begin{aligned}
    q(x,t)=&\frac{4il\Gamma(1+il)}{\Gamma(1-il)}\left[4(-x+2t)\right]^{-2il-1}e^{2i(x-t)}-\frac{4il\Gamma(1-il)}{\Gamma(1+il)}\left[4(-x-2t)\right]^{2il-1}e^{-2i(x+t)}
    \\&+O((|x|-2t)^{-2}), \quad x\to -\infty.
 \end{aligned}\end{equation}

  \item \textup{(Asymptotics in the transition region)}
   For any large fixed constant $M_{1}>0$, as $t\to+\infty$, we have uniformly for $\frac{|x|}{2t}-1\in[-M_{1}t^{-\frac{1}{2}},t^{-\frac{1}{6}}] $ that
    \begin{equation}\label{th3q}
    q(x,t)=\frac{e^{-\frac{\pi i}{4}}y(s;\gamma)(8t)^{ik}e^{2i(x-t)}}{\sqrt{2t}(1-\gamma)^{\frac{3}{4}}}+O(t^{-1}), \quad x>0,
\end{equation}
\begin{equation}\label{th3q'}
   q(x,t)=\frac{e^{\frac{3\pi i}{4}}y(s;-\gamma)(8t)^{il}e^{-2i(x+t)}}{\sqrt{2t}(1+\gamma)^{\frac{3}{4}}}+O(t^{-1}), \quad x<0,
\end{equation}
where $s$ is given in Theorem \ref{th_gamma}, $y$ is given in \eqref{p4_y} and $t^{ik}$, $t^{il}$ are taken on the principal branch.

    \item \textup{(Asymptotics in the time-like region)}
    For any sufficiently small fixed constant $0<\delta<1$, as $t\to+\infty$,  we have uniformly for $\frac{x}{2t}\in[-1+\delta,1-\delta]$ that
\begin{small}\begin{equation}\label{th2q}\begin{aligned}
    q(x,t)
    = & e^{\frac{ix^{2}}{2t}+\frac{3\pi i}{4}}\frac{\sqrt{2\pi}(k+l)(1-\gamma^{2})^{\frac{1}{4}}(2t+x)^{2ik}(2t-x)^{2il}}{\gamma\sqrt{t}\Gamma(1+i(k+l))t^{i(k+l)}}+e^{2i(x-t)}\frac{il\Gamma(1+il)2^{4ik}t^{2i(k+l)}}{\Gamma(1-il)(2t-x)^{1+2ik+4il}} \\ &-e^{-2i(x+t)}\frac{ik\Gamma(1+ik)2^{4il}t^{2i(k+l)}}{\Gamma(1-ik)(2t+x)^{1+4ik+2il}}+O\left(t^{-\frac{3}{2}}\right).
\end{aligned}\end{equation}
\end{small}

\end{itemize}

\end{theorem}

For $\gamma=0$, since $k=l=0$ and $y(s;0)\equiv0$ for $e^{\frac{\pi i}{4}}s\in\mathbb{R}$, the explicit terms of the asymptotics of $q$ in \eqref{th1q}--\eqref{th2q} vanish. Noting that \eqref{th1q'} and \eqref{th3q'} remain valid for $\gamma=1$, and combining them with \cite{MXZ2026}, we obtain the following asymptotics for $\gamma=1$.

\begin{theorem}[Asymptotics of $q$ for $\gamma=1$]\label{thq_1}
 Let $q(x,t)$ be the solution to the defocusing NLS equation in \eqref{eq:dNLS} associated to the Fredholm determinant \eqref{D}  and the relation \eqref{D_xx}. 
For $\gamma=1$, let $l=\frac{1}{2\pi}\ln2$, then we have the asymptotics of $q$:
\begin{itemize}
    \item \textup{(Asymptotics in the space-like region)}
    As $x\to+\infty$, we have uniformly for $0\le (1+t^{-\frac{5}{12}})t\le x$ that
  \begin{equation}\label{th1q_1}
    q(x,t)=e^{-it}+\frac{ie^{-it}}{8(x-t)}-\frac{ie^{-it}}{8(x+t)}+O((x-t)^{-2}).
\end{equation}

 \item \textup{(Asymptotics in the transition region)}
   For any large fixed constant $M_{1}>0$, as $t\to+\infty$,  we have uniformly for $\frac{x}{t}-1 \in [-t^{-\frac{3}{5}},t^{-\frac{5}{12}}]$  that
    \begin{equation}\label{th3q_1}
    q(x,t)=e^{-it}-i\left(\frac{4}{3t}\right)^{\frac{1}{3}}e^{-it}\left[\sigma_{II}(s)-\frac{s^{2}}{4}\right]+O\left(t^{-\frac{2}{3}}\right),
    \end{equation}
where $s$ and $\sigma_{II}$ are given in Theorem \ref{th_1}.

    \item \textup{(Asymptotics in the time-like region)}
        For any sufficiently small fixed constant $0<\delta<1$, as $t\to+\infty$, we have uniformly for $\frac{x}{t}\in[-2(1-\delta),1-t^{-\frac{3}{5}}]$ that
        \begin{equation}\label{th2q_1}
    \begin{aligned}
       q(x,t)=&e^{\frac{i}{3}\left(\frac{x^{2}}{t}-2t-2x\right)}\left(\frac{4t-x+2\sqrt{3t(t-x)}}{x+2t}\right)^{2il}
       \\&\times\left[\frac{x+2t}{3t}-\frac{i}{3(x+2t)}-\frac{l\sqrt{3t}}{(x+2t)\sqrt{t-x}}+\frac{3itl^{2}}{(t-x)(x+2t)}+\frac{3il^{2}(x+2t)}{2(t-x)(10t-x)}\right.
      \\&\left.-\frac{3il(4t-x)}{2(t-x)(10t-x)}\cos(\theta_{1}(x,t))-\frac{3l\sqrt{3t}}{(10t-x)\sqrt{t-x}}\sin\left(\theta_{1}(x,t)\right)\right]+O(t^{\frac{1}{2}}(t-x)^{-\frac{5}{2}}),
    \end{aligned}
\end{equation}
where 
\begin{equation}\label{th2theta}
   \theta_{1}(x,t)=t^{-\frac{1}{2}}\left[\frac{4}{3}(t-x)\right]^{\frac{3}{2}}-l\ln t+3l\ln\left(\frac{t-x}{3}\right)+2l\ln\left(\frac{10t-x}{x+2t}\right)+8l\ln2-2\arg\Gamma(il).
\end{equation}

 \item \textup{(Asymptotics in the transition region)}
  For any large fixed constant $M_{1}>0$, as $t\to+\infty$, the asymptotics of $q$ in the region $-\frac{x}{2t}-1\in[-M_{1}t^{-\frac{1}{2}},t^{-\frac{1}{6}}]$  is given in \eqref{th3q'}.
  \item \textup{(Asymptotics in the space-like region)}
    As $x\to-\infty$, the asymptotics of $q$ in the region  $0\le2t(1+t^{-\frac{1}{6}})\le-x$ is given in \eqref{th1q'}.
\end{itemize}
\end{theorem}

The rest of the present paper is organized as follows. In Section \ref{mRHP}, we present the RH problem associated with the Fredholm determinant in \eqref{D}, express the logarithmic derivatives of the determinant and the function $q$ in terms of its solution, and prove the symmetry relations \eqref{sym}. In Sections \ref{sec.s}--\ref{sec.3}, we apply the Deift-Zhou nonlinear steepest descent method \cite{DZ1993,DMVZ19991,DMVZ19992} to analyze the RH problem in the space-like, time-like and transition regions, respectively. By the symmetry relations and the results of \cite{MXZ2026}, it suffices to carry out the RH analysis for $x,t\ge0$ and $\gamma\in[-1,1)$. The asymptotics of $D$ and $q$ are then derived from this analysis, proving Theorems \ref{th_gamma}, \ref{th_1}, \ref{thq} and \ref{thq_1}. Finally, in Section \ref{sec.p4}, we establish the existence and derive the asymptotics of the special Painlev\'e IV solution, proving Proposition \ref{thP4}.

\section{RH problem for the determinant}\label{mRHP}
 In this section, we introduce the RH problem representation of the determinant in \eqref{D} and $q(x,t)$ in \eqref{eq:dNLS}; see \cite{AKNS,IIKS1990,MXZ2026,ZS1972}. We then prove the symmetry relations in \eqref{sym}.

For the constant $\gamma\in[-1,1]$, the matrix-valued function $Y(\lambda)=Y(\lambda;x,t,\gamma)$ solves the following RH problem: 
\subsubsection*{RH problem for $Y$}
\begin{description}
\item(1)
$Y(\lambda)$ is analytic for $\lambda\in\mathbb{C}\setminus[-1,1]$. 
\item(2)
$Y(\lambda)$ has continuous boundary values $Y_{\pm}(\lambda)$ as $\lambda$ approaches the real axis from the upper and lower half-planes, respectively. Then $Y
_{\pm}(\lambda)$ satisfy the relation:
\begin{equation}\label{J_Y}
    Y_{+}(\lambda)= Y_{-}(\lambda)\begin{pmatrix}
        1-\gamma & \gamma e^{2i\theta(\lambda)}\\
        -\gamma e^{-2i\theta(\lambda)} & 1+\gamma
    \end{pmatrix}, \quad\lambda\in (-1,1),
\end{equation} 
where $\theta(\lambda)=\theta(\lambda;x,t)=t\lambda^{2}+x\lambda$.
\item(3)
 As $\lambda\to\infty$, 
 \begin{equation}\label{Y00_lambda}
	Y(\lambda )=I+\frac{Y_{1}}{\lambda}+\frac{Y_{2}}{\lambda^{2}}+O\left(\lambda^{-3}\right). 
\end{equation}
\item(4)
As $\lambda\to\pm1$, $Y(\lambda)=O(\ln(\lambda\mp1))$.
\end{description}

Then from \cite{IIKS1990} and \cite[(2.9),(2.20)]{MXZ2026}, we have the following RH representation.
\begin{proposition}\label{IIKS}
    The logarithmic derivatives of the Fredholm determinant in \eqref{D}  and the solution to the defocusing NLS equation in \eqref{eq:dNLS} can be expressed as 
 \begin{equation}\label{iiks}
        \partial_{x}D=-2i(Y_{1})_{11},\quad \partial_{t}D=2i[(Y_{2})_{22}-(Y_{2})_{11}].
    \end{equation}
\begin{equation}\label{expression_q}
    q(x,t)=2i (Y_{1})_{21}.
\end{equation}

\end{proposition}

Moreover, $D$ and $q$ are symmetric with respect to $x$ and $\gamma$, as stated below.
\begin{proposition}\label{SYM}
     $D$ and $q$ satisfy the symmetry relations
     \begin{equation}\label{sym1}
         D(-x,t;\gamma)=D(x,t;-\gamma),
     \end{equation}
     \begin{equation}\label{sym2}
         q(-x,t;\gamma)=-q(x,t;-\gamma).
     \end{equation}
\end{proposition}

\begin{proof}
By the definition of the kernel $K_{x,t}$ in \eqref{kernel}, we have
 \begin{equation}
     K_{x,t}(\lambda,\mu)=-K_{-x,t}(-\lambda,-\mu).
 \end{equation}
Then by the definition in \eqref{D}, we obtain the symmetry relation of $D$ given in \eqref{sym1}. We then prove the symmetry of $q$. Let 
\begin{equation}
    Z(\lambda)=Y(-\lambda;-x,t,\gamma),
\end{equation}
and as $\lambda\to\infty$,
\begin{equation}\label{Z00}
    Z(\lambda)=I+\frac{Z_{1}}{\lambda}+O(\lambda^{-2}).
\end{equation}
Since the boundary values $Z_{\pm}(\lambda)=Y_{\mp}(-\lambda;-x,t,\gamma)$, then the jump condition of $Z(\lambda)$  for $\lambda\in(-1,1)$,
\begin{small}  \begin{equation} 
  Z_{-}(\lambda)^{-1}Z_{+}(\lambda)= Y_{-}(\lambda;x,t,-\gamma)^{-1} Y_{+}(\lambda;x,t,-\gamma)=\begin{pmatrix}
        1+\gamma & -\gamma e^{2i\theta(\lambda)} \\ 
        \gamma e^{-2i\theta(\lambda)} & 1-\gamma
    \end{pmatrix}.\end{equation} \end{small}
Since $Z(\lambda)$ and $Y(\lambda;x,t,-\gamma)$ are both analytic in $\mathbb{C}\setminus[-1,1]$, satisfy the same jump condition on $(-1,1)$ and have the same behavior at infinity and at $\lambda=\pm1$, they solve the same Riemann-Hilbert problem. By the uniqueness of its solution,
\begin{equation}\label{eq:Y}
   Z(\lambda)=  Y(\lambda;x,t,-\gamma).
\end{equation}
It follows from \eqref{Y00_lambda}, \eqref{Z00} and \eqref{eq:Y} that
\begin{equation}
    (Y_{1}(x,t,-\gamma))_{21}=(Z_{1})_{21}=-(Y_{1}(-x,t,\gamma))_{21}.
\end{equation}
Combining with \eqref{expression_q}, we have the symmetry relation of $q$ in  \eqref{sym2}.

\end{proof}

By Proposition \ref{SYM}, the asymptotics for $x\le0$, $t\ge0$ and $\gamma\in(-1,1]$ follow from those for $x,t\ge0$ and $\gamma\in[-1,1)$ under the transformation $(x,\gamma)\mapsto(-x,-\gamma)$. Since the case $x,t\ge 0$ and $\gamma=1$ has already been studied in \cite{MXZ2026}, we restrict the Riemann–Hilbert analysis below to $x,t\ge0$ and $\gamma\in[-1,1)$.

\section{Asymptotic analysis in the space-like region }\label{sec.s}
In this section, we derive the large $x$ asymptotics of $D$ in \eqref{D} and the corresponding solution to the defocusing NLS equation \eqref{eq:dNLS} in the space-like region, where $\frac{x}{2t}-1\in[\delta,+\infty)$ for $\gamma\in[-1,1)$ and any sufficiently small fixed constant $\delta\in(0,1)$.

\subsection{Deformation of the jump contour}
\begin{figure}
    \centering
    \includegraphics[width=0.5\linewidth]{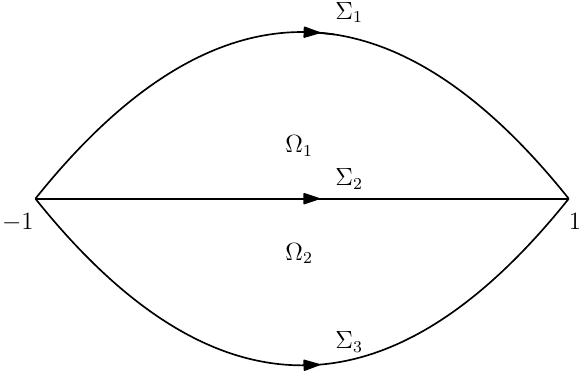}
    \caption{Deformation of the jump contour}
    \label{f_s}
\end{figure}
Define
\begin{equation}\label{1YtoT}
    T(\lambda)=\left\{\begin{aligned}
        &Y(\lambda)\begin{pmatrix}
            1 & -\frac{\gamma}{1-\gamma}e^{2i\theta(\lambda)}\\
            0 & 1
        \end{pmatrix}, &\quad \lambda\in\Omega_{1},\\
        & Y(\lambda)\begin{pmatrix}
            1 & 0\\
            -\frac{\gamma}{1-\gamma}e^{-2i\theta(\lambda)} & 1
        \end{pmatrix}, &\quad \lambda\in\Omega_{2},\\
        &Y(\lambda)  &\quad elsewhere,
    \end{aligned}\right.
\end{equation}
where $\Omega_{1}$ and $\Omega_{2}$ are illustrated in Figure \ref{f_s}. Then $T$ solves the following RH problem.
\subsubsection*{RH problem for $T$}
\begin{description}
	\item(1)
    $T(\lambda)$ is analytic for $\lambda\in\mathbb{C}\setminus\Sigma_{T}$, where $\Sigma_{T}$ is shown in Figure \ref{f_s}.
    
\item(2)
 $T_{+}(\lambda)=T_{-}(\lambda)J_{T}(\lambda)$, for $\lambda\in\Sigma_{T}$, where
\begin{equation}\label{1JT}
	J_{T}(\lambda)=\left\{\begin{aligned}
	   & \begin{pmatrix}
	        1 & \frac{\gamma}{1-\gamma}e^{2i\theta(\lambda)} \\ 0 & 1
	    \end{pmatrix}, &\quad \lambda\in\Sigma_{1},\\
       & (1-\gamma)^{\sigma_{3}}, &\quad \lambda\in \Sigma_{2},\\
      &  \begin{pmatrix}
            1 & 0 \\ 
        -\frac{\gamma}{1-\gamma}e^{-2i\theta(\lambda)} & 1
        \end{pmatrix}, & \quad \lambda\in\Sigma_{3}.
	\end{aligned}\right.
\end{equation}
\item(3)
As $\lambda\to\infty$, $T(\lambda )=I+O\left(\lambda^{-1}\right)$.

\item(4)
As $\lambda\to\pm1$, $T(\lambda)=O(\ln(\lambda\mp1))$.
\end{description}

\subsection{Global parametrix}
From the jump condition of the RH problem for $T$ in \eqref{1JT}, as $x\to+\infty$, it is expected that $T$ can be approximated by a solution to the following RH problem.
\subsubsection*{RH problem for $P^{(\infty)}$}
\begin{description}
	\item(1)
    $P^{(\infty)}(\lambda)$ is analytic for $\lambda\in\mathbb{C}\setminus [-1,1]$.

\item(2)
For $\lambda\in(-1,1)$, $P^{(\infty)}_{+}(\lambda)=P^{(\infty)}_{-}(\lambda)(1-\gamma)^{\sigma_{3}}$.

\item(3)
$P^{(\infty)}(\lambda )=I+O\left(\lambda^{-1}\right)$, as $\lambda\to\infty$.
\end{description}

The solution to the RH problem for $P^{(\infty)}$ can be constructed as follows
\begin{equation}\label{N}
	P^{(\infty)}(\lambda)=\left(\frac{\lambda-1}{\lambda+1}\right)^{-ik\sigma_{3}},
\end{equation}
where $k=\frac{1}{2\pi}\ln(1-\gamma)$, $\arg(\lambda\pm1)\in(-\pi,\pi)$ and $\left(\frac{\lambda-1}{\lambda+1}\right)^{ik}$ behaves like $1$ as $\lambda\to\infty$.

\subsection{Local parametrix near $\lambda=-1$}
The local parametrix $P^{(-1)}$ satisfies the following RH problem.
\subsubsection*{RH problem for $P^{(-1)}$}
\begin{description}
	\item(1)
    $P^{(-1)}(\lambda)$ is analytic for $\lambda\in U(-1,\delta)\setminus \Sigma_{T}$.

\item(2)
$P^{(-1)}(\lambda)$ has the same jumps as $T(\lambda)$ on $U(-1,\delta)\cap \Sigma_{T}$.

\item(3)
On the boundary $\partial U(-1,\delta)$, $P^{(-1)}(\lambda)$ satisfies 
\begin{equation}\label{1P-1N-1}
	P^{(-1)}(\lambda)\{P^{(\infty)}(\lambda)\}^{-1}=I+O(x^{-1}), \quad x \to +\infty.
\end{equation}
\end{description}

To solve the above RH problem, we define the following conformal mapping
\begin{equation}\label{1cm-1}
	\xi(\lambda)=2(x-2t)(\lambda+1)+2t(\lambda+1)^{2}.
\end{equation}
Let $\Phi^{(\mathrm{CHF})}$ be the confluent hypergeometric parametrix with the parameter $\beta=ik$, as given in Appendix \ref{CHF}. The solution to the above RH problem can be constructed as follows:
\begin{equation}\label{1P-1}
	P^{(-1)}(\lambda)=E^{(-1)}(\lambda)P^{(-1)}_{0}(\xi(\lambda))e^{-i\theta(\lambda)\sigma_{3}}, \quad \lambda\in U(-1,\delta),
\end{equation}
where
\begin{equation}\label{1P0-1}
	P^{(-1)}_{0}(z)=
	\left\{\begin{aligned}
    &\Phi^{(\mathrm{CHF})}(z)\begin{pmatrix}
        0 & -e^{-k\pi} \\ e^{k\pi} & 0
    \end{pmatrix}e^{-\frac{\pi}{2}\left(k+i\right)\sigma_{3}},&\quad \arg z\in\left(0,\frac{\pi}{3}\right)\cup\left(\frac{2\pi}{3},\pi\right), \\
   & \Phi^{(\mathrm{CHF})} (z)\begin{pmatrix}
       0 & -e^{-k\pi}\\ e^{k\pi} & e^{-2k\pi}
   \end{pmatrix}e^{-\frac{\pi}{2}\left(k+i\right)\sigma_{3}}, & \quad \arg z\in\left(\frac{\pi}{3},\frac{\pi}{2}\right),\\
    &\Phi^{(\mathrm{CHF})}(z)\begin{pmatrix}
		    0 & -e^{-k\pi} \\ e^{k\pi} & 1
		\end{pmatrix}e^{-\frac{\pi}{2}\left(k+i\right)\sigma_{3}}, &\quad \arg z\in\left(\frac{\pi}{2},\frac{2\pi}{3}\right),  \\&\Phi^{(\mathrm{CHF})}(z)e^{-\frac{\pi}{2}\left(k+i\right)\sigma_{3}}, &\quad\arg z \in\left(\pi,\frac{4\pi}{3}\right)\cup\left(-\frac{\pi}{3},0\right),\\
	&\Phi^{(\mathrm{CHF})}(z)\begin{pmatrix}
	    1 & 0 \\ e^{k\pi} & 1
	\end{pmatrix}e^{-\frac{\pi}{2}\left(k+i\right)\sigma_{3}},&\quad \arg z \in\left(\frac{4\pi}{3},\frac{3\pi}{2}\right), \\
		&\Phi^{(\mathrm{CHF})}(z)\begin{pmatrix} 1 & 0 \\ e^{-k\pi} & 1 \end{pmatrix}e^{-\frac{\pi}{2}\left(k+i\right)\sigma_{3}}, &\quad \arg z\in\left(-\frac{\pi}{2},-\frac{\pi}{3}\right),
	\end{aligned}\right.
\end{equation}
and
\begin{equation}\label{1E-1}
	E^{(-1)}(\lambda)=P^{(\infty)}(\lambda)e^{i(t-x)\sigma_{3}}e^{-\frac{\pi}{2}\left(k-i\right)\sigma_{3}}\begin{pmatrix}
	    0 & 1 \\ -1 & 0
	\end{pmatrix}\xi(\lambda)^{ik\sigma_{3}},\quad \arg (\lambda+1)\in\left(0,2\pi\right).
\end{equation}
It follows from \eqref{N} and \eqref{1cm-1} that $E^{(-1)}(\lambda)$ is analytic for $\lambda\in U(-1,\delta)$. From \eqref{N}, \eqref{1P-1}-\eqref{1E-1} and \eqref{CHF00}, as $x\to+\infty$, we have \eqref{1P-1N-1}.

\subsection{Local parametrix near $\lambda=1$}\label{1.3.2}
The local parametrix $P^{(1)}$ satisfies the following RH problem.

\subsubsection*{RH problem for $P^{(1)}$}
\begin{description}
	\item(1)
    $P^{(1)}(\lambda)$ is analytic for $\lambda\in U(1,\delta)\setminus \Sigma_{T}$.

\item(2)
$P^{(1)}(\lambda)$ has the same jumps as $T(\lambda)$ on $U(1,\delta)\cap\Sigma_{T}$.

\item(3)
On the boundary $\partial U(1,\delta)$, $P^{(1)}(\lambda)$ satisfies 
\begin{equation}\label{1P1N-1}
	P^{(1)}(\lambda)\{P^{(\infty)}(\lambda)\}^{-1}=I+O(x^{-1}), \quad x \to +\infty.
\end{equation}
\end{description}

To solve the above RH problem, we define a conformal mapping
\begin{equation}\label{1cm1}
	\xi(\lambda)=2(x+2t)(\lambda-1)+2t(\lambda-1)^{2}.
\end{equation}
Let $\Phi^{(\mathrm{CHF})}$ be the confluent hypergeometric parametrix with the parameter $\beta=-ik$, as given in Appendix \ref{CHF}. The solution to the above RH problem can be constructed as follows:
\begin{equation}\label{1P1}
	P^{(1)}(\lambda)=E^{(1)}(\lambda)P^{(1)}_{0}(\xi(\lambda))e^{-i\theta(\lambda)\sigma_{3}}, \quad \lambda\in U(1,\delta),
\end{equation}
where
\begin{equation}\label{1P01}
	P^{(1)}_{0}(z)=
	\left\{\begin{aligned}
    &\Phi^{(\mathrm{CHF})}(z)\begin{pmatrix}
        0 & -e^{-k\pi} \\ e^{k\pi} & 0
    \end{pmatrix}e^{-\frac{\pi}{2}\left(k+i\right)\sigma_{3}},&\quad \arg z\in\left(0,\frac{\pi}{3}\right)\cup\left(\frac{2\pi}{3},\pi\right), \\
   & \Phi^{(\mathrm{CHF})} (z)\begin{pmatrix}
       0 & -e^{-k\pi}\\ e^{k\pi} & 1
   \end{pmatrix}e^{-\frac{\pi}{2}\left(k+i\right)\sigma_{3}}, & \quad \arg z\in\left(\frac{\pi}{3},\frac{\pi}{2}\right),\\
    &\Phi^{(\mathrm{CHF})}(z)\begin{pmatrix}
		    0 & -e^{-k\pi} \\ e^{k\pi} & e^{-2k\pi}
		\end{pmatrix}e^{-\frac{\pi}{2}\left(k+i\right)\sigma_{3}}, &\quad \arg z\in\left(\frac{\pi}{2},\frac{2\pi}{3}\right),  \\&\Phi^{(\mathrm{CHF})}(z)e^{-\frac{\pi}{2}\left(k+i\right)\sigma_{3}}, &\quad\arg z \in\left(\pi,\frac{4\pi}{3}\right)\cup\left(-\frac{\pi}{3},0\right),\\
	&\Phi^{(\mathrm{CHF})}(z)\begin{pmatrix}
	    1 & 0 \\ e^{-k\pi} & 1
	\end{pmatrix}e^{-\frac{\pi}{2}\left(k+i\right)\sigma_{3}},&\quad \arg z \in\left(\frac{4\pi}{3},\frac{3\pi}{2}\right), \\
		&\Phi^{(\mathrm{CHF})}(z)\begin{pmatrix} 1 & 0 \\ e^{k\pi} & 1 \end{pmatrix}e^{-\frac{\pi}{2}\left(k+i\right)\sigma_{3}}, &\quad \arg z\in\left(-\frac{\pi}{2},-\frac{\pi}{3}\right),
	\end{aligned}\right.
\end{equation}
and
\begin{equation}\label{1E1}
	E^{(1)}(\lambda)=P^{(\infty)}(\lambda)e^{i(x+t)\sigma_{3}}e^{-\frac{\pi}{2}\left(k-i\right)\sigma_{3}}\begin{pmatrix}
	    0 & 1 \\ -1 & 0
	\end{pmatrix}\xi(\lambda)^{-ik\sigma_{3}},\quad \arg (\lambda-1)\in\left(-\pi,\pi\right).
\end{equation}
It follows from \eqref{N} and \eqref{1cm1} that $E^{(1)}(\lambda)$ is analytic for $\lambda\in U(1,\delta)$. From \eqref{N}, \eqref{1P1}-\eqref{1E1} and \eqref{CHF00}, as $x\to+\infty$, we have \eqref{1P1N-1}.

\subsection{Final transformation}\label{1.6}
The final transformation is defined as
\begin{equation}\label{1R}
   R(\lambda)=
	\left\{\begin{aligned}
		&T(\lambda)P^{(-1)}(\lambda)^{-1}, &\quad\lambda\in U(-1,\delta)\setminus\Sigma_{T},\\
       & T(\lambda)P^{(1)}(\lambda)^{-1}, &\quad\lambda\in U(1,\delta)\setminus\Sigma_{T},\\
       & T(\lambda)P^{(\infty)}(\lambda)^{-1} 
        &\quad 
        elsewhere,
	\end{aligned}\right.
\end{equation}
where $T$ is defined in \eqref{1YtoT}. Then $R$ fulfills the following RH problem.
\begin{figure}
    \centering
    \includegraphics[width=0.6\linewidth]{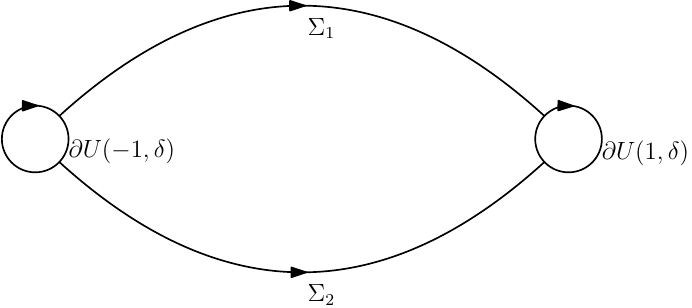}
    \caption{The jump contour of the RH problem for $R$}
    \label{f_sR}
\end{figure}

\subsubsection*{RH problem for $R$}
\begin{description}
	\item(1)
    $R(\lambda)$ is analytic for $\lambda\in\mathbb{C}\setminus \Sigma_{R}$, where $\Sigma_{R}$ is shown in Figure \ref{f_sR}.

\item(2)
$R_{+}(\lambda)= R_{-}(\lambda)J_{R}(\lambda)$, for $ \lambda\in  \Sigma_{R} $, where
\begin{equation}\label{1JR}
	J_{R}(\lambda)=\left\{\begin{aligned}
			&P^{(-1)}(\lambda)P^{(\infty)}(\lambda)^{-1}, &\quad \lambda\in \partial U(-1,\delta),\\
            & P^{(1)}(\lambda)P^{(\infty)}(\lambda)^{-1}, &\quad \lambda\in \partial U(1,\delta),\\
		&P^{(\infty)}(\lambda)\begin{pmatrix}
	        1 & \frac{\gamma}{1-\gamma}e^{2i\theta(\lambda)} \\ 0 & 1
	    \end{pmatrix}P^{(\infty)}(\lambda)^{-1}, &\quad \lambda\in \Sigma_{1}, \\
     &P^{(\infty)}(\lambda)\begin{pmatrix}
            1 & 0 \\ 
        -\frac{\gamma}{1-\gamma}e^{-2i\theta(\lambda)} & 1
        \end{pmatrix}P^{(\infty)}(\lambda)^{-1},   &\quad \lambda\in\Sigma_{2}.
	\end{aligned}\right.		
\end{equation}

\item(3)
$R(\lambda )=I+O\left(\lambda^{-1}\right)$, as $\lambda\to\infty$.
\end{description}

From the matching conditions \eqref{1P-1N-1} and \eqref{1P1N-1}, we have as $x\to+\infty$,
\begin{equation}
	J_{R}(\lambda)=\left\{\begin{aligned}
   & I+O(x^{-1}),&\quad \lambda\in\partial U(-1,\delta)\cup\partial U(1,\delta),\\
	&I+O(e^{-cx}),&\quad \lambda\in \Sigma_{1}\cup\Sigma_{2},
	\end{aligned}\right.
\end{equation}
where $c$ is some positive constant. Then we have as $ x \to+ \infty$,
\begin{equation}
	R(\lambda)=I+O(x^{-1}),
\end{equation}
where the error term is uniform for $\lambda$ bounded away from the jump contour for $R$.

\subsection{Proof of \eqref{th1D}, \eqref{th1D'}, \eqref{th1q} and \eqref{th1q'} for $0\le 2t(1+\delta)\le|x|$}\label{1.7}
By tracing back the series of invertible transformations
\begin{equation}
	Y \mapsto T \mapsto R,
\end{equation}
we obtain that as $x\to+\infty$, 
\begin{equation}\label{1transform}
	Y(\lambda)=R(\lambda)P^{(\infty)}(\lambda), \quad \lambda\in\mathbb{C}\setminus(\Omega_{1}\cup\Omega_{2}\cup U(-1,\delta)\cup U(1,\delta)),
\end{equation}
where $P^{(\infty)}$ is defined in \eqref{N}. From \eqref{N}, we have
\begin{equation}\label{1P00}
	P^{(\infty)}(\lambda)=I+\frac{P^{(\infty)}_{1}}{\lambda}+\frac{P^{(\infty)}_{2}}{\lambda^{2}}+O\left(\lambda^{-3}\right), \quad \lambda\to \infty,
\end{equation}
where
\begin{equation}\label{1P1P2}
    P^{(\infty)}_{1}=2ik\sigma_{3}, \quad P^{(\infty)}_{2}=-2k^{2}I,
\end{equation}
with the constant $k=\frac{1}{2\pi}\ln(1-\gamma)$. We have the asymptotic expansion
\begin{equation}\label{1R00_lambda}
R(\lambda)=I+\frac{R_{1}}{\lambda}+\frac{R_{2}}{\lambda^{2}}+O\left(\lambda^{-3}\right),\quad \lambda\to\infty.
\end{equation}
As $x\to+\infty$, we have
\begin{equation}
	R(\lambda)=I+\frac{R^{(1)}(\lambda)}{x}+O\left(x^{-2}\right),
\end{equation}
where the error term is uniform for $\lambda$ bounded away from the jump contour for $R$. 
As $x\to+\infty$, from the jump condition \eqref{1JR}, we have
\begin{equation}
    J_{R}(\lambda)=I+\frac{J_{R}^{(1)}(\lambda)}{x}+O(x^{-2}),
\end{equation}
where for $\lambda\in \partial U(-1,\delta)$,
\begin{small}
\begin{equation}\begin{aligned}
    J_{R}^{(1)}(\lambda)=&\frac{x}{2\left(x-t+t\lambda\right)(\lambda+1)}P^{(\infty)}(\lambda)e^{i(t-x)\sigma_{3}}e^{-\frac{\pi}{2}\left(k-i\right)\sigma_{3}}\xi(\lambda)^{-ik\sigma_{3}}
   \begin{pmatrix}
    ik^{2} & -ie^{-k\pi}\frac{\Gamma(1+ik)}{\Gamma(-ik)} \\
    ie^{k\pi}\frac{\Gamma(1-ik)}{\Gamma(ik)} & -ik^{2}
\end{pmatrix} \\ &\times\xi(\lambda)^{ik\sigma_{3}}e^{\frac{\pi}{2}\left(k-i\right)\sigma_{3}}e^{i(x-t)\sigma_{3}}P^{(\infty)}(\lambda)^{-1}.
\end{aligned}\end{equation}    
\end{small}
and for $\lambda\in \partial U(1,\delta)$,
\begin{small}
\begin{equation}\label{1J_R1}\begin{aligned}
    J_{R}^{(1)}(\lambda)=&\frac{x}{2(x+t+t\lambda)(\lambda-1)}P^{(\infty)}(\lambda)e^{i(x+t)\sigma_{3}}e^{-\frac{\pi}{2}\left(k-i\right)\sigma_{3}}\xi(\lambda)^{ik\sigma_{3}}\begin{pmatrix}
	    ik^{2} & -ie^{k\pi}\frac{\Gamma(1-ik)}{\Gamma(ik)}\\ ie^{-k\pi}\frac{\Gamma(1+ik)}{\Gamma(-ik)} & -ik^{2} 
	\end{pmatrix}
    \\&\times \xi(\lambda)^{-ik\sigma_{3}}e^{\frac{\pi}{2}\left(k-i\right)\sigma_{3}}e^{-i(x+t)\sigma_{3}}P^{(\infty)}(\lambda)^{-1}.
\end{aligned}\end{equation}   
\end{small}
Then $R^{(1)}$ satisfies the jump condition
\begin{equation}
	R^{(1)}_{+}(\lambda)-R^{(1)}_{-}(\lambda)=J_{R}^{(1)}(\lambda),\quad \lambda\in\partial U(\pm1,\delta).
\end{equation}
We obtain that
\begin{equation}
	R^{(1)}(\lambda)=	\left\{\begin{aligned}
&	\frac{A}{\lambda+1}+\frac{B}{\lambda-1},&\quad\lambda\notin \overline{U(-1,\delta)\cup U(1,\delta)}	, \\	&\frac{A}{\lambda+1}+\frac{B}{\lambda-1}-J_{R}^{(1)}(\lambda),&\quad\lambda\in U(-1,\delta)\cup U(1,\delta),	
	\end{aligned}\right.
\end{equation}
where 
\begin{equation}\begin{aligned}
	 A&=\frac{x}{2(x-2t)}\begin{pmatrix}
	     ik^{2} & ie^{2i(t-x)}\frac{\Gamma(1+ik)}{\Gamma(-ik)}\left[4(x-2t)\right]^{-2ik} \\
         -ie^{2i(x-t)}\frac{\Gamma(1-ik)}{\Gamma(ik)}\left[4(x-2t)\right]^{2ik} & -ik^{2}
	 \end{pmatrix},\\
     B&=\frac{x}{2(x+2t)}\begin{pmatrix}
	    ik^{2} & ie^{2i(x+t)}\frac{\Gamma(1-ik)}{\Gamma(ik)}\left[4(x+2t)\right]^{2ik} \\
         -ie^{-2i(x+t)}\frac{\Gamma(1+ik)}{\Gamma(-ik)}\left[4(x+2t)\right]^{-2ik} & -ik^{2}
	 \end{pmatrix}.
\end{aligned}\end{equation}
Expanding $R^{(1)}$ into the Laurent expansion at infinity, as $x\to+\infty$, we obtain the asymptotics of $R_{1}$ and $R_{2}$:
\begin{equation}\label{1R1R2}
	R_{1}=\frac{A+B}{x}+O(x^{-2}),  \quad R_{2}=\frac{-A+B}{x}+O(x^{-2}).
\end{equation}

From \eqref{1transform}, \eqref{1P00} and \eqref{1R00_lambda}, the asymptotics of $Y$ can be expressed in the following form
\begin{equation}
    Y(\lambda)=I+\frac{Y_{1}}{\lambda}+\frac{Y_{2}}{\lambda^{2}}+O(\lambda^{-3}),\quad \lambda\to\infty,
\end{equation}
where the coefficients are defined by
\begin{equation}\label{1Y1Y2}
    Y_{1}=R_{1}+P^{(\infty)}_{1},\quad Y_{2}=R_{1}P^{(\infty)}_{1}+R_{2}+P^{(\infty)}_{2},
\end{equation}
with $P^{(\infty)}_{1}$, $P^{(\infty)}_{2}$, $R_{1}$ and $R_{2}$ given in \eqref{1P1P2} and \eqref{1R1R2}.

From \eqref{iiks}, \eqref{expression_q}, \eqref{1transform}, \eqref{1P1P2} and \eqref{1Y1Y2}, as $x\to+\infty$, we obtain the following asymptotics
\begin{equation}\label{th1dx}
\begin{aligned}
    \partial_{x} D(x,t)=4k+\frac{2k^{2}x}{x^{2}-4t^{2}}+O(x^{-2}),
\end{aligned}\end{equation}
\begin{equation}\label{th1dt}
\begin{aligned}
    \partial_{t} D(x,t)=-\frac{8k^{2}t}{x^{2}-4t^{2}}+O(x^{-2}),
\end{aligned}\end{equation}
and the asymptotics of $q$ given in \eqref{th1q},
where the error terms are uniform for $\frac{x}{2t}-1\in[\delta,+\infty)$ and any sufficiently small $\delta>0$. Integrating \eqref{th1dt} along $(x,0)$ to $(x,t)$ and combining the asymptotic expansion of the Fredholm determinant of classical sine kernel, given in \eqref{asym_sine_gamma}, we obtain the large $x$ asymptotics of the function $D$, as given in \eqref{th1D}. Moreover, by the symmetry in  Proposition \ref{SYM}, we obtain the asymptotics of $D$ and $q$ for $\gamma\in(-1,1]$, $-\frac{x}{2t}-1\in[\delta,+\infty)$, which are given in \eqref{th1D'} and \eqref{th1q'}, respectively. 
In Section \eqref{3.4}, we will prove that the asymptotics of $D$ and $q$ in \eqref{th1D}, \eqref{th1D'}, \eqref{th1q} and \eqref{th1q'} hold for $\frac{|x|}{2t}-1\in[t^{-\frac{1}{6}},\delta]$.

\section{Asymptotic analysis in the time-like region }\label{sec.t}
In this section, we derive the large $t$ asymptotics of the derivatives of $D$ in \eqref{D} and the corresponding solution to the defocusing NLS equation \eqref{eq:dNLS} in the time-like region, where  $\frac{x}{2t}\in[0,1-\delta]$ for any sufficiently small fixed constant $0<\delta<1$ and $\gamma\in[-1,1)$.

\subsection{Asymptotic analysis for $\gamma\in(-1,1)$}
In this section, we consider the case $\gamma\in(-1,1)$. Let $\lambda_{0}$ be the saddle point of the phase function $\theta(\lambda)$, defined by
\begin{equation}\label{lambda_0}
    \lambda_{0}=-\frac{x}{2t},
\end{equation}
where $\lambda_{0}\in(-1,0]$ for $x\ge0$ and $t>0$.

\subsubsection{Deformation of the jump contour}\label{2.1}
Define 
\begin{figure}
    \centering
    \includegraphics[width=0.6\linewidth]{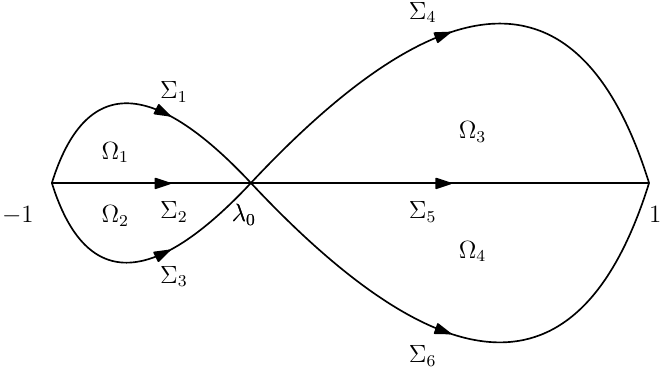}
    \caption{Deformation of the jump contour}
    \label{f_t}
\end{figure}
\begin{equation}
	T(\lambda)=
	\left\{\begin{aligned}
		&Y(\lambda)\begin{pmatrix}
			1& 0\\
			\frac{\gamma}{1+\gamma}e^{-2i\theta(\lambda)}&1
		\end{pmatrix},&\quad \lambda\in \Omega_{1},\\
      & Y(\lambda)\begin{pmatrix}
			1& \frac{\gamma}{1+\gamma}e^{2i\theta(\lambda)}\\
			0&1
		\end{pmatrix},&\quad \lambda\in \Omega_{2} ,\\
        &Y(\lambda)\begin{pmatrix}
			1& -\frac{\gamma}{1-\gamma}e^{2i\theta(\lambda)}\\
			0&1
		\end{pmatrix},&\quad \lambda\in \Omega_{3},\\
      & Y(\lambda)\begin{pmatrix}
			1& 0\\
			-\frac{\gamma}{1-\gamma}e^{-2i\theta(\lambda)}&1
		\end{pmatrix},&\quad \lambda\in \Omega_{4} ,\\
       & Y(\lambda) &\quad elsewhere,
	\end{aligned}\right.
\end{equation}
where the regions $\Omega_{i}$, for $i=1,\dots,4$, are illustrated in Figure \ref{f_t}. Then $T$ solves the following RH problem.

\subsubsection*{RH problem for $T$}
\begin{description}
	\item(1)
    $T(\lambda)$ is analytic for $\lambda\in\mathbb{C}\setminus \Sigma_{T}$, where $\Sigma_{T}$ is shown in Fig \ref{f_t}.

\item(2)
$T_{+}(\lambda)=T_{-}(\lambda)J_{T}(\lambda)$, for $\lambda\in\Sigma_{T}$, where
\begin{equation}\label{2JT}
	J_{T}(\lambda)=\left\{\begin{aligned}
	&	\begin{pmatrix}
			1	& 0\\
			-\frac{\gamma}{1+\gamma}e^{-2i\theta(\lambda)}&1
		\end{pmatrix}, &\quad \lambda\in\Sigma_{1},	\\
      & (1+\gamma)^{-\sigma_{3}},& \quad \lambda\in\Sigma_{2},\\
   & \begin{pmatrix}
        1 & \frac{\gamma}{1+\gamma}e^{2i\theta(\lambda)}\\
         0 & 1
    \end{pmatrix}, & \quad \lambda\in\Sigma_{3},\\
   &    \begin{pmatrix}
		1 & \frac{\gamma}{1-\gamma}e^{2i\theta(\lambda)} \\
        0 & 1
		\end{pmatrix}, &\quad\lambda\in\Sigma_{4},\\
    & (1-\gamma)^{\sigma_{3}}, & \quad \lambda\in\Sigma_{5},\\
        & \begin{pmatrix}
        1 & 0\\
         -\frac{\gamma}{1-\gamma}e^{-2i\theta(\lambda)} & 1
    \end{pmatrix}, & \quad \lambda\in\Sigma_{6}.
	\end{aligned}\right.
\end{equation}

\item(3)
  As $\lambda\to\infty$, $T(\lambda )= I+O\left(\lambda^{-1}\right)$.

 \item(4)
As $\lambda\to\pm1$, $T(\lambda)=O(\ln(\lambda\mp1))$.

\end{description}

\subsubsection{Global parametrix}
From \eqref{2JT}, we have $J_{T}(\lambda)\to I$, as $t\to+\infty$ for $\lambda\in\Sigma_{T}\setminus(\Sigma_{2}\cup\Sigma_{5})$. As $t\to+\infty$, it is expected that $T$ can be approximated by a solution to the following RH problem with the jump matrix along the line segment $(-1,1)$. 

\subsubsection*{RH problem for $P^{(\infty)}$}
\begin{description}
	\item(1)
    $P^{(\infty)}(\lambda)$ is analytic for $\lambda\in \mathbb{C}\setminus [-1,1]$.
   
\item(2)
$P^{(\infty)}(\lambda)$ has the jump condition
\begin{equation}
        P^{(\infty)}_{+}(\lambda)=P^{(\infty)}_{-}(\lambda)\left\{\begin{aligned}
          & (1+\gamma)^{-\sigma_{3}},  &\quad \lambda\in (-1,\lambda_{0}),  \\
      &    (1-\gamma)^{\sigma_{3}},   & \quad \lambda\in (\lambda_{0},1).
        \end{aligned}\right.
    \end{equation}
    
\item(3)
 As $\lambda\to\infty$, $P^{(\infty)}(\lambda)=I+O(\lambda^{-1})$. 
\end{description}

Then the solution to the above RH problem can be constructed as follows
\begin{equation}\label{2N}
    P^{(\infty)}(\lambda)=\left(\frac{\lambda-\lambda_{0}}{\lambda+1}\right)^{il\sigma_{3}}\left(\frac{\lambda-\lambda_{0}}{\lambda-1}\right)^{ik\sigma_{3}},
\end{equation}
where the constants $k=\frac{1}{2\pi}\ln(1-\gamma)$, $l=\frac{1}{2\pi}\ln(1+\gamma)$ and the branches are chosen by
\begin{equation}
    \arg (\lambda\pm1)\in(-\pi,\pi), \quad \arg(\lambda-\lambda_{0})\in (-\pi,\pi).
\end{equation}

\subsubsection{Local parametrix near $\lambda=-1$}\label{2.2}
The local parametrix $P^{(-1)}$ satisfies the following RH problem.

\subsubsection*{RH problem for $P^{(-1)}$}
\begin{description}
	\item(1)
    $P^{(-1)}(\lambda)$ is analytic for $\lambda\in U(-1,\delta)\setminus \Sigma_{T}$.
   
\item(2)
$P^{(-1)}(\lambda)$ has the same jumps as $T(\lambda)$ on $U(-1,\delta)\cap\Sigma_{T}$.

\item(3)
 On the boundary $\partial U(-1,\delta)$, $P^{(-1)}(\lambda)$ satisfies 
\begin{equation}\label{2P-1N-1}
	P^{(-1)}(\lambda)\{P^{(\infty)}(\lambda)\}^{-1}=I+O\left(t^{-1}\right), \quad t \to +\infty.
\end{equation}
\end{description}

We define the conformal mapping
\begin{equation}\label{2cm-1}\begin{aligned}
    \xi(\lambda)=2(2t-x)(\lambda+1)-2t(\lambda+1)^{2}.
\end{aligned}\end{equation}
Let $\Phi^{(\mathrm{CHF})}$ be the confluent hypergeometric parametrix with the parameter $\beta=il$, as given in Appendix \ref{CHF}. Then the solution to the above RH problem can be constructed as follows:
\begin{equation}\label{2P-1}
	P^{(-1)}(\lambda)=E^{(-1)}(\lambda)P^{(-1)}_{0}(\xi(\lambda))e^{-i\theta(\lambda)\sigma_{3}},\quad \lambda\in U(-1,\delta),
\end{equation}
where 
\begin{equation}
    P^{(-1)}_{0}(z)=\left\{\begin{aligned}
       & \Phi^{(\mathrm{CHF})}(z)e^{-\frac{l\pi}{2}\sigma_{3}},  &\quad \arg z\in\left(0,\frac{\pi}{3}\right)\cup\left(\frac{2\pi}{3},\pi\right),  \\
      &  \Phi^{(\mathrm{CHF})}(z)\begin{pmatrix}
            1 & 0 \\-e^{-l\pi} & 1
        \end{pmatrix}e^{-\frac{l\pi}{2}\sigma_{3}}, &\quad \arg z\in\left(\frac{\pi}{3},\frac{\pi}{2}\right), \\
         &  \Phi^{(\mathrm{CHF})}(z)\begin{pmatrix}
            1 & 0 \\-e^{l\pi} & 1
        \end{pmatrix}e^{-\frac{l\pi}{2}\sigma_{3}}, &\quad \arg z\in\left(\frac{\pi}{2},\frac{2\pi}{3}\right), \\
     &   \Phi^{(\mathrm{CHF})}(z)\begin{pmatrix}
            0 & e^{-l\pi} \\-e^{l\pi} & 0
        \end{pmatrix}e^{-\frac{l\pi}{2}\sigma_{3}}, &\quad \arg z\in\left(\pi,\frac{4\pi}{3}\right)\cup\left(-\frac{\pi}{3},0\right),\\
      &  \Phi^{(\mathrm{CHF})}(z)\begin{pmatrix}
            0 & e^{-l\pi} \\ -e^{l\pi} & 1
        \end{pmatrix}e^{-\frac{l\pi}{2}\sigma_{3}}, &\quad \arg z\in\left(\frac{4\pi}{3},\frac{3\pi}{2}\right),\\
      &  \Phi^{(\mathrm{CHF})}(z)\begin{pmatrix}
            0 & e^{-l\pi} \\ -e^{l\pi} & e^{-2l\pi}
        \end{pmatrix}e^{-\frac{l\pi}{2}\sigma_{3}}, &\quad \arg z\in\left(-\frac{\pi}{2},-\frac{\pi}{3}\right),
    \end{aligned}\right.
\end{equation}
and 
\begin{equation}\label{2E-1}
	E^{(-1)}(\lambda)=P^{(\infty)}(\lambda)e^{i(t-x)\sigma_{3}}e^{\frac{l\pi}{2}\sigma_{3}}\xi(\lambda)^{il\sigma_{3}},\quad \arg (\lambda+1)\in\left(0,2\pi\right).
\end{equation}

It follows from \eqref{2N} and \eqref{2cm-1} that $E^{(-1)}(\lambda)$ is analytic for $\lambda\in U(-1,\delta)$. From \eqref{2N}, \eqref{2P-1}-\eqref{2E-1} and \eqref{CHF00}, as $t\to+\infty$, we have \eqref{2P-1N-1}.

As $\lambda\to 1$, $T$ has the same jumps as \eqref{1JT}. So for $\lambda\in U(1,\delta)$, we can construct the same local parametrix $P^{(1)}$ in \eqref{1P1} with the new global parametrix given in \eqref{2N}. Then as $t\to+\infty$ and for $\lambda\in\partial U(1,\delta)$, $P^{(1)}$ satisfies the matching condition
\begin{equation}\label{2P1N-1}
    P^{(1)}(\lambda)\{P^{(\infty)}(\lambda)\}^{-1}=I+O(t^{-1}).
\end{equation}

\subsubsection{Local parametrix near $\lambda_0$}\label{2.3}
The local parametrix $P^{(0)}$ satisfies the following RH problem.

\subsubsection*{RH problem for $P^{(0)}$}
\begin{description}
	\item(1)
    $P^{(0)}(\lambda)$ is analytic for $\lambda\in U(\lambda_{0},\delta)\setminus \Sigma_{T}$.

\item(2)
 $P^{(0)}(\lambda)$ has the same jumps as $T(\lambda)$ on $U(\lambda_{0},\delta)\cap\Sigma_{T}$.
 
\item(3)
 On the boundary $\partial U(\lambda_{0},\delta)$, $P^{(0)}(\lambda)$ satisfies 
\begin{equation}\label{2P0N-1}
	P^{(0)}(\lambda)\{P^{(\infty)}(\lambda)\}^{-1}=I+O\left(t^{-\frac{1}{2}}\right), \quad t \to +\infty.
\end{equation}

\end{description}

We define the conformal mapping
\begin{equation}\label{2cm0}
    \xi(\lambda)=2e^{\frac{\pi i}{4}}\sqrt{t}(\lambda-\lambda_{0}).
\end{equation}
Let $\Phi^{(\mathrm{PC})}$ be the parabolic cylinder parametrix with the parameter $\nu=-i(k+l)$, as given in Appendix \ref{PC}. Then the solution to the above RH problem can be constructed as follows:
\begin{equation}\label{2P0}
    P^{(0)}(\lambda)=E^{(0)}(\lambda)P^{(0)}_{0}(\xi(\lambda))e^{-i\theta(\lambda)\sigma_{3}},
\end{equation}
where
    \begin{equation}
   P^{(0)}_{0}(z)=\left\{\begin{aligned}
   &  \Phi^{(\mathrm{PC})}(z)\left(\frac{\gamma\Gamma(i(k+l))}{\sqrt{2\pi}(1-\gamma)^{\frac{3}{2}}(1+\gamma)^{\frac{1}{2}}}\right)^{-\frac{\sigma_{3}}{2}},   &\quad \arg z\in\left(\frac{\pi}{4}, \frac{5\pi}{4}\right),  \\
   &   \Phi^{(\mathrm{PC})}(z)\left(\frac{\gamma\Gamma(i(k+l))}{\sqrt{2\pi}(1-\gamma)^{\frac{3}{2}}(1+\gamma)^{\frac{5}{2}}}\right)^{-\frac{\sigma_{3}}{2}},  &\quad \arg z\in\left(\frac{5\pi}{4},\frac{7\pi}{4}\right),\\
   &  \Phi^{(\mathrm{PC})}(z)\left(\frac{\gamma\Gamma(i(k+l))(1-\gamma)^{\frac{1}{2}}}{\sqrt{2\pi}(1+\gamma)^{\frac{1}{2}}}\right)^{-\frac{\sigma_{3}}{2}},  &\quad \arg z\in\left(-\frac{\pi}{4},\frac{\pi}{4}\right),
   \end{aligned}\right.
\end{equation}
and
\begin{small}
    \begin{equation}\label{2E0}
 \begin{aligned}
       &E^{(0)}(\lambda)=\\ & 
    \left\{\begin{aligned}
      &  P^{(\infty)}(\lambda)e^{-\frac{ix^{2}}{4t}\sigma_{3}}\left(\frac{\gamma\Gamma(i(k+l))}{\sqrt{2\pi}(1-\gamma)^{\frac{3}{2}}(1+\gamma)^{\frac{1}{2}}}\right)^{\frac{\sigma_{3}}{2}}\xi(\lambda)^{-i(k+l)\sigma_{3}}2^{-\frac{\sigma_{3}}{2}}\begin{pmatrix}
        \xi(\lambda) & 1 \\ 1 & 0
    \end{pmatrix}, &\quad  \arg(\lambda-\lambda_{0})\in(0,\pi)  ,\\
   & P^{(\infty)}(\lambda)e^{-\frac{ix^{2}}{4t}\sigma_{3}}\left(\frac{\gamma\Gamma(i(k+l))}{\sqrt{2\pi}(1-\gamma)^{\frac{3}{2}}(1+\gamma)^{\frac{5}{2}}}\right)^{\frac{\sigma_{3}}{2}}\xi(\lambda)^{-i(k+l)\sigma_{3}}2^{-\frac{\sigma_{3}}{2}}\begin{pmatrix}
        \xi(\lambda) & 1 \\ 1 & 0
    \end{pmatrix}, &\quad \arg(\lambda-\lambda_{0})\in(\pi,2\pi)   .
    \end{aligned}\right. 
 \end{aligned} \end{equation}
\end{small}
It follows from \eqref{2N} and \eqref{2cm0} that $E^{(0)}(\lambda)$ is analytic for $\lambda\in U(\lambda_{0},\delta)$. From \eqref{2N}, \eqref{2P0}-\eqref{2E0} and \eqref{PC00}, as $t\to+\infty$, we have \eqref{2P0N-1}.

\subsubsection{Final transformation}\label{2.5}
The final transformation is defined as
\begin{equation}
	R(\lambda)=
	\left\{\begin{aligned}
	&	T(\lambda)P^{(-1)}(\lambda)^{-1}, &\quad\lambda\in U(-1,\delta)\setminus\Sigma_{T},\\
   &     T(\lambda)P^{(1)}(\lambda)^{-1}, &\quad\lambda\in U(1,\delta)\setminus\Sigma_{T},\\
   &     T(\lambda)P^{(0)}(\lambda)^{-1}, &\quad\lambda\in U(\lambda_{0},\delta)\setminus\Sigma_{T},\\
   &     T(\lambda)P^{(\infty)}(\lambda)^{-1}  &\quad elsewhere,
	\end{aligned}\right.
\end{equation}
where $P^{(\infty)}$ is defined in \eqref{2N} and $\lambda_{0}=-\frac{x}{2t}$. Then $R$ fulfills the following RH problem.

\subsubsection*{RH problem for $R$}
\begin{description}
	\item(1)
     $R(\lambda)$ is analytic for $\lambda\in\mathbb{C}\setminus \Sigma_{R}$, where the contour is shown in Figure \ref{f2R}.
\begin{figure}
    \centering
    \includegraphics[width=0.65\linewidth]{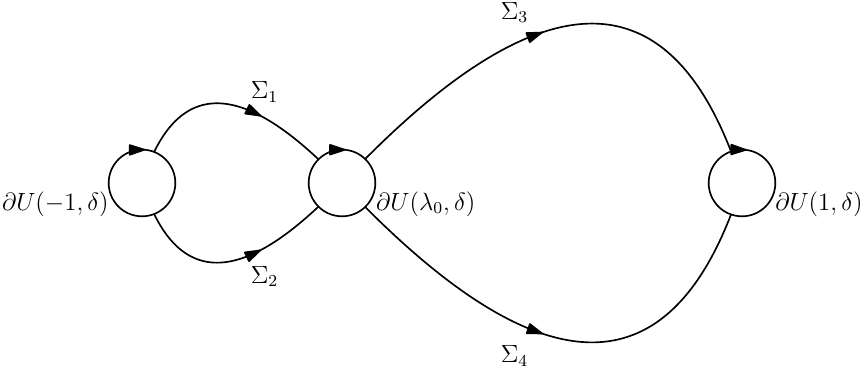}
    \caption{The jump contour of the RH problem for $R$}
    \label{f2R}
\end{figure}

\item(2)
$R_{+}(\lambda)= R_{-}(\lambda)J_{R}(\lambda)$, for $\lambda\in  \Sigma_{R} $, where
\begin{equation}
	J_{R}(\lambda)=\left\{\begin{aligned}
		&P^{(-1)}(\lambda)P^{(\infty)}(\lambda)^{-1}, &\quad \lambda\in \partial U(-1,\delta),\\
        &P^{(1)}(\lambda)P^{(\infty)}(\lambda)^{-1}, &\quad \lambda\in \partial U(1,\delta),\\
       & P^{(0)}(\lambda)P^{(\infty)}(\lambda)^{-1}, &\quad \lambda\in \partial U(\lambda_{0},\delta),\\
      &  P^{(\infty)}(\lambda) \begin{pmatrix} 1 & 0 \\ -\frac{\gamma}{1+\gamma}e^{-2i\theta(\lambda)} &1 \end{pmatrix}P^{(\infty)}(\lambda)^{-1}, &\quad \lambda\in \Sigma_{1},\\
		&P^{(\infty)}(\lambda) \begin{pmatrix} 1 & \frac{\gamma}{1+\gamma}e^{2i\theta(\lambda)} \\0 &1 \end{pmatrix}P^{(\infty)}(\lambda)^{-1}, &\quad \lambda\in \Sigma_{2},\\
       & P^{(\infty)}(\lambda) \begin{pmatrix} 1 & \frac{\gamma}{1-\gamma}e^{2i\theta(\lambda)}\\ 0 & 1 \end{pmatrix}P^{(\infty)}(\lambda)^{-1}, &\quad \lambda\in \Sigma_{3},\\
       & P^{(\infty)}(\lambda) \begin{pmatrix} 1 & 0 \\ -\frac{\gamma}{1-\gamma}e^{-2i\theta(\lambda)} & 1 \end{pmatrix}P^{(\infty)}(\lambda)^{-1}, &\quad \lambda\in \Sigma_{4},
	\end{aligned}\right.		
\end{equation}

\item(3)
$R(\lambda )=I+O\left(\lambda^{-1}\right)$, as $\lambda\to\infty$.
\end{description}

From the matching conditions \eqref{2P-1N-1}, \eqref{2P1N-1} and \eqref{2P0N-1}, we have as $t\to+\infty$,
\begin{equation}\label{2JR}
	J_{R}(\lambda)=\left\{\begin{aligned}
   & I+O\left(t^{-\frac{1}{2}}\right),&\quad \lambda\in\partial U(\lambda_{0},\delta),\\& I+O(t^{-1}),&\quad \lambda\in\partial U(-1,\delta)\cup\partial U(1,\delta),\\
	&I+O(e^{-ct}),&\quad \lambda\in\Sigma_{1}\cup\Sigma_{2}\cup\Sigma_{3}\cup\Sigma_{4},
	\end{aligned}\right.
\end{equation}
where $c$ is some positive constant. Then we have as $ t\to+ \infty$,
\begin{equation}
	R(\lambda)=I+O\left(t^{-\frac{1}{2}}\right),
\end{equation}
where the error term is uniform for $\lambda$ bounded away from the jump contour for $R$.

\subsubsection{Proof of \eqref{th2D} and \eqref{th2q}}\label{2.6}
By tracing back the series of invertible transformations
\begin{equation}
	Y\mapsto T \mapsto R,
\end{equation}
we obtain that as $t\to+\infty$,
\begin{equation}\label{2transform}
	Y(\lambda)=R(\lambda)P^{(\infty)}(\lambda),\quad \quad \lambda\in\mathbb{C}\setminus(\cup_{i=1}^{4}\Omega_{i}\cup U(-1,\delta)\cup U(1,\delta)\cup U(\lambda_{0},\delta)), 
\end{equation}
where $P^{(\infty)}$ is defined in \eqref{2N} and the regions $\Omega_{i}$, for $i=1,\dots,4$, are shown in Figure \ref{f_t}. As $\lambda\to\infty$, $P^{(\infty)}$ has the asymptotic expansion
\begin{equation}\label{2P00}
    P^{(\infty)}(\lambda)=I+\frac{P^{(\infty)}_{1}}{\lambda}+\frac{P_{2}^{(\infty)}}{\lambda^{2}}+O(\lambda^{-3}),
\end{equation}
where the coefficients are given by
\begin{equation}\label{2P1}
    P^{(\infty)}_{1}=\left[-il\left(1-\frac{x}{2t}\right)+ik\left(1+\frac{x}{2t}\right)\right]\sigma_{3},
\end{equation}
and 
\begin{small}\begin{equation}\label{2P2}\begin{aligned}
    P^{(\infty)}_{2}=\left[\frac{4t^{2}-x^{2}}{4t^{2}}kl-\frac{(2t-x)^{2}}{8t^{2}}l^{2}-\frac{(2t+x)^{2}}{8t^{2}}k^{2}\right]I+i\frac{4t^{2}-x^{2}}{8t^{2}}(k+l)\sigma_{3}.
\end{aligned}
\end{equation}
\end{small}
 We expand $R$ as $\lambda\to\infty$,
\begin{equation}\label{2R00_lambda}
R(\lambda)=I+\frac{R_{1}}{\lambda}+\frac{R_{2}}{\lambda^{2}}+O\left(\lambda^{-3}\right).
\end{equation}
As $t\to+\infty$, we have
\begin{equation}\label{2R00t}
	R(\lambda)=I+\frac{R^{(1)}(\lambda)}{t
    ^{\frac{1}{2}}}+\frac{R^{(2)}(\lambda)}{t}+O\left(t^{-\frac{3}{2}}\right),
\end{equation}
where the error term is uniform for $\lambda$ bounded away from the jump contour for $R$. As $t\to+\infty$, from the jump condition \eqref{2JR}, we have
\begin{equation}
    J_{R}(\lambda)=I+\frac{J_{R}^{(1)}(\lambda)}{t^{\frac{1}{2}}}+\frac{J^{(2)}(\lambda)}{t}+O\left(t^{-\frac{3}{2}}\right).
\end{equation}
Here $J^{(1)}_{R}$ is given by
\begin{small}
   \begin{equation}\label{2J_R0}\begin{aligned}
J_{R}^{(1)}(\lambda)=& \frac{e^{-\frac{\pi i}{4}}}{2(\lambda-\lambda_{0})}P^{(\infty)}(\lambda)e^{-\frac{ix^{2}}{4t}\sigma_{3}}\left(\frac{\gamma\Gamma(i(k+l))}{\sqrt{2\pi}(1-\gamma)^{\frac{3}{2}}(1+\gamma)^{\frac{1}{2}}}\right)^{\frac{\sigma_{3}}{2}}\xi(\lambda)^{-i(k+l)\sigma_{3}}\begin{pmatrix}
    0 &  -i(k+l)\\ 1 & 0
\end{pmatrix}
\\&\xi(\lambda)^{i(k+l)\sigma_{3}}\left(\frac{\gamma\Gamma(i(k+l))}{\sqrt{2\pi}(1-\gamma)^{\frac{3}{2}}(1+\gamma)^{\frac{1}{2}}}\right)^{-\frac{\sigma_{3}}{2}}e^{\frac{ix^{2}}{4t}\sigma_{3}}P^{(\infty)}(\lambda)^{-1}, \quad \lambda\in \partial U(\lambda_{0},\delta),
\end{aligned} \end{equation} 
\end{small}
where the constants $k=\frac{1}{2\pi}\ln(1-\gamma)$, $l=\frac{1}{2\pi}\ln(1+\gamma)$ and $\xi(\lambda)$ is given in \eqref{2cm0}. Moreover, $J_{R}^{(2)}$ is given as follows, for $\lambda\in\partial U(-1,\delta)$,
\begin{small}
    \begin{equation}\label{2J_R-1}\begin{aligned}
    J_{R}^{(2)}(\lambda)=&\frac{t}{2(t-x-t\lambda)(\lambda+1)}P^{(\infty)}(\lambda)e^{i(t-x)\sigma_{3}}e^{\frac{l\pi}{2}\sigma_{3}}\xi(\lambda)^{il\sigma_{3}}
     \begin{pmatrix}
          -il^{2}  & -ie^{l\pi}\frac{\Gamma(1-il)}{\Gamma(il)}\\
          ie^{-l\pi}\frac{\Gamma(1+il)}{\Gamma(-il)}  & il^{2}
      \end{pmatrix}
      \\ & \times \xi(\lambda)^{-il\sigma_{3}}e^{-\frac{l\pi}{2}\sigma_{3}}e^{-i(t-x)\sigma_{3}}P^{(\infty)}(\lambda)^{-1},
\end{aligned}\end{equation}
\end{small}
with $\xi(\lambda)$ given in \eqref{2cm-1}, for $\lambda\in\partial U(1,\delta)$,
\begin{small}
    \begin{equation}\label{2J_R1}\begin{aligned}
    J_{R}^{(2)}(\lambda)=&\frac{t}{2(x+t+t\lambda)(\lambda-1)}P^{(\infty)}(\lambda)e^{i(x+t)\sigma_{3}}e^{-\frac{\pi}{2}\left(k-i\right)\sigma_{3}}\xi(\lambda)^{ik\sigma_{3}}\begin{pmatrix}
	    ik^{2} & -ie^{k\pi}\frac{\Gamma(1-ik)}{\Gamma(ik)}\\ ie^{-k\pi}\frac{\Gamma(1+ik)}{\Gamma(-ik)} & -ik^{2} 
	\end{pmatrix}
    \\&\times \xi(\lambda)^{-ik\sigma_{3}}e^{\frac{\pi}{2}\left(k-i\right)\sigma_{3}}e^{-i(x+t)\sigma_{3}}P^{(\infty)}(\lambda)^{-1}, 
\end{aligned}\end{equation}
\end{small}
with $\xi(\lambda)$ given in \eqref{1cm1} and for $\lambda\in\partial U(\lambda_{0},\delta) $,
\begin{small}
  \begin{equation}\label{2J_R00}\begin{aligned}
      J_{R}^{(2)}(\lambda)=& \frac{i}{4(\lambda-\lambda_{0})^{2}}\begin{pmatrix}
          \frac{1}{2}(k+l)(k+l+i) & 0 \\ 0 & -\frac{1}{2}(k+l)(k+l-i)
      \end{pmatrix}.
  \end{aligned}\end{equation}  
\end{small}
Then the coefficients $R^{(1)}$ and $R^{(2)}$ in \eqref{2R00t} satisfy the jump conditions
\begin{equation}
	R^{(1)}_{+}(\lambda)-R^{(1)}_{-}(\lambda)=J_{R}^{(1)}(\lambda),\quad \lambda\in\partial U(\lambda_{0},\delta),
\end{equation}
\begin{equation}
    R^{(2)}_{+}(\lambda)=R^{(2)}_{-}(\lambda)+R^{(1)}_{-}(\lambda)J^{(1)}_{R}(\lambda)+J^{(2)}_{R}(\lambda),\quad \lambda\in\partial U(\lambda_{0},\delta)\cup\partial U(-1,\delta)\cup\partial U(1,\delta).
\end{equation}
We obtain that
\begin{small}\begin{equation}\begin{aligned}
    R^{(1)}(\lambda)=	\left\{\begin{aligned}
	&\frac{C}{\lambda-\lambda_{0}},&\quad\lambda\notin \overline{ U(\lambda_{0},\delta)}	, \\	&\frac{C}{\lambda-\lambda_{0}}-J_{R}^{(1)}(\lambda),&\quad\lambda\in U(\lambda_{0},\delta),	
	\end{aligned}\right.
 \end{aligned} \end{equation}\end{small}
 where
 \begin{equation}
    C=\frac{e^{-\frac{\pi i}{4}}}{2}\begin{pmatrix}
        0 & -\frac{i\gamma(k+l) \Gamma(i(k+l))t^{i(l+k)}e^{-\frac{ix^{2}}{2t}}}{\sqrt{2\pi}(1-\gamma^{2})^{\frac{1}{4}}\left(2t+x\right)^{2ik}\left(2t-x\right)^{2il}} \\ \frac{\sqrt{2\pi}(1-\gamma^{2})^{\frac{1}{4}}(2t+x)^{2ik}(2t-x)^{2il}e^{\frac{ix^{2}}{2t}}}{\gamma\Gamma(i(k+l))t^{i(k+l)}} & 0
    \end{pmatrix},
\end{equation}
and
\begin{small}
    \begin{equation}
	R^{(2)}(\lambda)=	\left\{\begin{aligned}
	&\frac{A}{\lambda+1}+\frac{B}{\lambda-1}+\frac{C_{1}}{\lambda-\lambda_{0}}+\frac{C_{2}}{(\lambda-\lambda_{0})^{2}}, \quad\lambda\notin \overline{U(-1,\delta)\cup U(1,\delta)\cup U(\lambda_{0},\delta)}	, \\	&\frac{A}{\lambda+1}+\frac{B}{\lambda-1}+\frac{C_{1}}{\lambda-\lambda_{0}}+\frac{C_{2}}{(\lambda-\lambda_{0})^{2}}-R^{(1)}(\lambda)J_{R}^{(1)}(\lambda)-J_{R}^{(2)}(\lambda), \\ & ~~~~~~~~~~~~~~~~~~~~~~~~~~~~~~~~~~~~~~~~~~~~~~~~~\quad\lambda\in U(-1,\delta)\cup U(1,\delta)\cup U(\lambda_{0},\delta),	
	\end{aligned}\right.
\end{equation}\end{small}
where
\begin{small}\begin{equation}\begin{aligned}
    A=&\frac{t}{4t-2x}\begin{pmatrix}
        -il^{2} & -ie^{2i(t-x)}\frac{\Gamma(1-il)(2t-x)^{2ik+4il}}{\Gamma(il)2^{4ik}t^{2i(k+l)}}\\ ie^{2i(x-t)}\frac{\Gamma(1+il)2^{4ik}t^{2i(k+l)}}{\Gamma(-il)(2t-x)^{2ik+4il}} & il^{2}
    \end{pmatrix},
\end{aligned}\end{equation}
\end{small}
 \begin{small}\begin{equation}\begin{aligned}
    B=&\frac{t}{4t+2x}\begin{pmatrix}
        ik^{2} & ie^{2i(x+t)}\frac{\Gamma(1-ik)(x+2t)^{4ik+2il}}{\Gamma(ik)2^{4il}t^{2i(k+l)}}\\ -ie^{-2i(x+t)}\frac{\Gamma(1+ik)2^{4il}t^{2i(k+l)}}{\Gamma(-ik)(2t+x)^{4ik+2il}} & -ik^{2}
    \end{pmatrix},
\end{aligned}\end{equation}
\end{small}
     \begin{equation}
        C_{1}=\begin{pmatrix}
            i(k+l)\left(\frac{kt}{2t+x}-\frac{lt}{2t-x}\right) & 0 \\ 0 & i(k+l)\left(\frac{lt}{2t-x}-\frac{kt}{2t+x}\right)
        \end{pmatrix},
    \end{equation}   
   and
     \begin{equation}
       C_{2}=\begin{pmatrix}
           \frac{i}{8}(k+l)(k+l+i) & 0 \\ 0 & -\frac{i}{8}(k+l)(k+l-i)
       \end{pmatrix}.
    \end{equation}

Expanding $R^{(1)}$ and $R^{(2)}$ into the Laurent expansion at infinity, as $t\to+\infty$, we obtain the asymptotics for $R_{1}$ and $R_{2}$:
\begin{equation}\label{2R1}
	R_{1}=\frac{C}{t^{\frac{1}{2}}}+\frac{1}{t}(A+B+C_{1})+O\left(t^{-\frac{3}{2}}\right),  
\end{equation}
\begin{equation}\label{2R2}
    R_{2}=\frac{\lambda_{0}C}{t^{\frac{1}{2}}}+\frac{1}{t}(-A+B+\lambda_{0}C_{1}+C_{2})+O\left(t^{-\frac{3}{2}}\right).
\end{equation}
From \eqref{2transform}, \eqref{2P00} and \eqref{2R00_lambda}, the asymptotics of $Y$ can be expressed in the following form
\begin{equation}
    Y(\lambda)=I+\frac{Y_{1}}{\lambda}+\frac{Y_{2}}{\lambda^{2}}+O(\lambda^{-3}),\quad \lambda\to\infty,
\end{equation}
where the coefficients are defined by
\begin{equation}\label{2Y1Y2}
    Y_{1}=R_{1}+P^{(\infty)}_{1},\quad Y_{2}=R_{1}P^{(\infty)}_{1}+R_{2}+P^{(\infty)}_{2},
\end{equation}
with $P^{(\infty)}_{1}$, $P^{(\infty)}_{2}$, $R_{1}$ and $R_{2}$ given in \eqref{2P1}, \eqref{2P2}, \eqref{2R1} and \eqref{2R2}.
From \eqref{iiks}, \eqref{expression_q}, \eqref{2transform} and \eqref{2Y1Y2}, as $t\to+\infty$, we obtain the following asymptotics 
\begin{equation}\label{th2dx}\begin{aligned}
    \partial_{x} D(x,t)=& 2(k-l)+\frac{x}{t}(k+l)-\frac{3l^{2}+2kl}{2t-x}+\frac{3k^{2}+2kl}{2t+x}+O\left(t^{-\frac{3}{2}}\right), 
\end{aligned}\end{equation}
\begin{equation}\label{th2dt}\begin{aligned}
    \partial_{t} D(x,t)=&  \frac{4t^{2}-x^{2}}{2t^{2}}(k+l)+\frac{2l^{2}}{2t-x}+\frac{2k^{2}}{2t+x}+\frac{x}{t}(k+l)\left(\frac{2l}{2t-x}-\frac{2k}{2t+x}\right)+\frac{(k+l)^{2}}{2t}\\ &+O\left(t^{-\frac{3}{2}}\right).
\end{aligned}\end{equation}
 and the asymptotics of $q$ in \eqref{th2q} for $\gamma\in(-1,1)$. Integrating \eqref{th2dt} from $(0,T)$ to $(0,t)$ and integrating \eqref{th2dx} from $(0,t)$ to $(x,t)$ with $T$ sufficiently large, we obtain the asymptotics of $D$ in \eqref{th2D}. Moreover, by the symmetry stated in Proposition \ref{SYM}, the asymptotics still hold for $x<0$.

\subsection{Asymptotic analysis for $\gamma=-1$}\label{sec.t_1}
In this section, we consider the case $\gamma=-1$. 
Introduce the $g$-function
\begin{equation}\label{2g_1}
    g(\lambda)=(\lambda+1)^{\frac{1}{2}}(\lambda+a)^{\frac{3}{2}},
\end{equation}
where $\arg (\lambda+1)\in(-\pi, \pi)$, $\arg(\lambda+a)\in(-\pi,\pi)$ and  the constant $a$ is given by
\begin{equation}\label{2a_1}
     a=\frac{2x}{3t}-\frac{1}{3}.
\end{equation}
Then the $g$-function is analytic on $\mathbb{C}\setminus[-1,-a]$ and has the asymptotic expansion for $\lambda\to\infty$,
\begin{equation}
    g(\lambda)=\lambda^{2}+\frac{x}{t}\lambda+\frac{1}{8}\left(3a^{2}+6a-1\right)+\frac{1}{16\lambda}(1-a)^{3}+\frac{(a-1)^{3}(3a+5)}{128\lambda^{2}}+O(\lambda^{-3}).
\end{equation}
Define
\begin{equation}
    U(\lambda)=e^{\frac{it}{8}\left(3a^{2}+6a-1\right)\sigma_{3}}Y(\lambda)e^{i[\theta(\lambda)-tg(\lambda)]\sigma_{3}},
\end{equation}
and $U$ solves the following RH problem.

\subsubsection*{RH problem for $U$}
\begin{description}
	\item(1)
    $U(\lambda)$ is analytic for $\lambda\in\mathbb{C}\setminus [-1,1]$.
    
\item(2)
 $U(\lambda)$ satisfies the following jump condition
\begin{equation}\label{2U_J_1}
	U_{+}(\lambda)=U_{-}(\lambda)\left\{\begin{aligned}
	   & \begin{pmatrix}
	    2e^{2itg_{-}(\lambda)} & -1 \\ 1 & 0
	\end{pmatrix}, &\quad \lambda\in(-1,-a),  \\
	  & \begin{pmatrix}
	        2 & -e^{2itg(\lambda)} \\ e^{-2itg(\lambda)} & 0
	    \end{pmatrix}, &\quad \lambda\in(-a,1).
	\end{aligned}\right.
\end{equation}
\item(3)
As $\lambda\to\infty$, $U(\lambda )=I+O\left(\lambda^{-1}\right)$.

\item(4)
As $\lambda\to\pm1$, $U(\lambda)=O(\ln(\lambda\mp1))$.
\end{description}

\subsubsection{Deformation of the jump contour}
Define 
\begin{figure}
    \centering
    \includegraphics[width=0.55\linewidth]{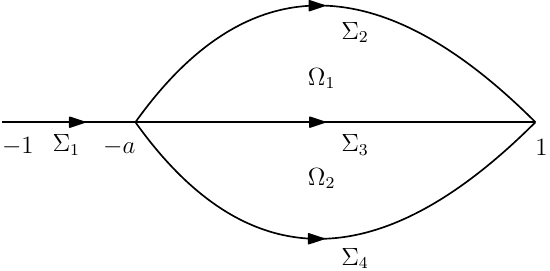}
    \caption{Deformation of the jump contour}
    \label{f2_1}
\end{figure}
\begin{equation}
	T(\lambda)=
	\left\{\begin{aligned}
		&U(\lambda)\begin{pmatrix}
			1& \frac{1}{2}e^{2itg(\lambda)}\\
			0 &1
		\end{pmatrix},&\quad \lambda\in \Omega_{1},\\
      & U(\lambda)\begin{pmatrix}
			1& 0\\   \frac{1}{2}e^{-2itg(\lambda)}& 1
		\end{pmatrix},&\quad \lambda\in \Omega_{2} ,\\
       & U(\lambda) &\quad elsewhere,
	\end{aligned}\right.
\end{equation}
where the regions $\Omega_{1}$ and $\Omega_{2}$ are illustrated in Figure \ref{f2_1}. Then $T$ solves the following RH problem.

\subsubsection*{RH problem for $T$}
\begin{description}
	\item(1)
    $T(\lambda)$ is analytic for $\lambda\in\mathbb{C}\setminus \Sigma_{T}$, where $\Sigma_{T}$ is shown in Fig \ref{f2_1}.

\item(2)
$T_{+}(\lambda)=T_{-}(\lambda)J_{T}(\lambda)$, for $\lambda\in\Sigma_{T}$, where
\begin{equation}\label{2JT_1}
	J_{T}(\lambda)=\left\{\begin{aligned}
	  &    \begin{pmatrix}
		2e^{2itg_{-}(\lambda)} & -1\\
		1	& 0
		\end{pmatrix}, &\quad\lambda\in\Sigma_{1},   \\
    &	\begin{pmatrix}
			1	& -\frac{1}{2}e^{2itg(\lambda)}\\
			0 &1
		\end{pmatrix}, &\quad \lambda\in\Sigma_{2},	\\
      &  2^{\sigma_{3}},& \quad \lambda\in\Sigma_{3},\\
   & \begin{pmatrix}
        1 & 0 \\
        \frac{1}{2}e^{-2itg(\lambda)} & 1
    \end{pmatrix}, & \quad \lambda\in\Sigma_{4}.
	\end{aligned}\right.
\end{equation}

\item(3)
  As $\lambda\to\infty$, $T(\lambda )= I+O\left(\lambda^{-1}\right)$.

 \item(4)
As $\lambda\to\pm1$, $T(\lambda)=O(\ln(\lambda\mp1))$.

\end{description}

\subsubsection{Global parametrix}
From \eqref{2JT_1}, we have $J_{T}(\lambda)\to I$, as $t\to+\infty$ for $\lambda\in\Sigma_{T}\setminus(\Sigma_{1}\cup\Sigma_{3})$. As $t\to+\infty$, it is expected that $T$ can be approximated by a solution to the following RH problem with constant jump matrices along the line segment $(-1,1)$. 

\subsubsection*{RH problem for $P^{(\infty)}$}
\begin{description}
	\item(1)
    $P^{(\infty)}(\lambda)$ is analytic for $\lambda\in \mathbb{C}\setminus [-1,1]$.
   
\item(2)
$P^{(\infty)}(\lambda)$ has the jump condition
\begin{equation}
        P^{(\infty)}_{+}(\lambda)=P^{(\infty)}_{-}(\lambda)\left\{\begin{aligned}
          & \begin{pmatrix}
			0	& -1 \\
			1 & 0
		\end{pmatrix},  &\quad \lambda\in (-1,-a),  \\
      &     \begin{pmatrix}
            2 & 0 \\ 0 & \frac{1}{2}
        \end{pmatrix},   & \quad \lambda\in (-a,1).
        \end{aligned}\right.
    \end{equation}
    
\item(3)
 As $\lambda\to\infty$, $P^{(\infty)}(\lambda)=I+O(\lambda^{-1})$. 
\end{description}

Then the solution to the above RH problem can be constructed as follows:
\begin{equation}\label{2N_1} 
    P^{(\infty)}(\lambda)=d_{\infty}^{-\sigma_{3}}P_{0}^{(\infty)}(\lambda)d^{\sigma_{3}}(\lambda),
\end{equation}
where 
\begin{equation}\label{2P_0infty_1}
    P_{0}^{(\infty)}(\lambda)=\frac{1}{\sqrt{2}}\begin{pmatrix}
        1 & i \\ i & 1 
    \end{pmatrix}\left(\frac{\lambda+1}{\lambda+a}\right)^{\frac{\sigma_{3}}{4}}\frac{1}{\sqrt{2}}\begin{pmatrix}
        1 & -i \\ -i & 1
    \end{pmatrix},
\end{equation}
and $d(\lambda)$ is the Szeg\H{o} function
\begin{equation}\label{2D_1}
d(\lambda)=\left(\frac{\sqrt{\frac{\lambda+a}{\lambda+1}}-\sqrt{\frac{1+a}{2}}}{\sqrt{\frac{\lambda+a}{\lambda+1}}+\sqrt{\frac{1+a}{2}}}\right)^{-ik},
\end{equation}
with the constant $k=\frac{\ln2}{2\pi}$; see \cite{KMAV2004,Szego1975}. The constant $d_{\infty}$ is defined by
\begin{equation}\label{2D_infty_1}
    d_{\infty}=\lim_{\lambda\to\infty}d(\lambda)=\left(\frac{1-a}{3+a+2\sqrt{2+2a}}\right)^{-ik}.
\end{equation}
The branches of the functions are chosen by specifying
\begin{equation}
    \arg (\lambda+1)\in(-\pi,\pi), \quad \arg(\lambda+a)\in (-\pi,\pi),
\end{equation}
and 
\begin{equation}
\arg\left(\frac{\sqrt{\frac{\lambda+a}{\lambda+1}}-\sqrt{\frac{1+a}{2}}}{\sqrt{\frac{\lambda+a}{\lambda+1}}+\sqrt{\frac{1+a}{2}}}\right)\in(-\pi,\pi).
\end{equation}

\subsubsection{Local parametrix near $\lambda=-1$}
The local parametrix $P^{(-1)}$ satisfies the following RH problem.

\subsubsection*{RH problem for $P^{(-1)}$}
\begin{description}
	\item(1)
    $P^{(-1)}(\lambda)$ is analytic for $\lambda\in U(-1,\delta)\setminus \Sigma_{T}$.
   
\item(2)
$P^{(-1)}(\lambda)$ has the same jumps as $T(\lambda)$ on $U(-1,\delta)\cap\Sigma_{T}$.

\item(3)
 On the boundary $\partial U(-1,\delta)$, we have 
\begin{equation}\label{2P-1N-1_1}
	P^{(-1)}(\lambda) P^{(\infty)}(\lambda)^{-1}=I+O\left(t^{-1}\right), \quad t \to +\infty,
\end{equation}
\end{description}

We define the conformal mapping
\begin{equation}\label{2cm-1_1}\begin{aligned}
    \xi(\lambda)=-\frac{1}{4}t^{2}g^{2}(\lambda)=-\frac{1}{4}t^{2}(\lambda+1)(\lambda+a)^{3}.
\end{aligned}\end{equation}
Then as $\lambda\to-1$, we have
\begin{equation}\label{2Cm-1_1}
    \xi(\lambda)=\frac{t^{2}}{4}(1-a)^{3}(\lambda+1)+O((\lambda+1)^{2}).
\end{equation}
Let $\Phi^{(\Bes)}$ be the Bessel parametrix with the parameter $\alpha=0$, as given in Appendix \ref{Bes}. Then the solution to the above RH problem can be constructed as follows:
\begin{equation}\label{2P-1_1}
	P^{(-1)}(\lambda)=E^{(-1)}(\lambda)P^{(-1)}_{0}(\xi(\lambda))e^{-itg(\lambda)\sigma_{3}},\quad \lambda\in U(-1,\delta),
\end{equation}
where 
\begin{equation}\label{2P0-1_1}
    P^{(-1)}_{0}(z)=\left\{\begin{aligned}
       & \Phi^{(\Bes)}(z)\begin{pmatrix}
           1 & 0 \\ -1 & 1
       \end{pmatrix}, &\quad \arg z\in\left(0,\frac{2\pi}{3}\right),  \\
      &  \Phi^{(\Bes)}(z), &\quad \arg z\in\left(\frac{2\pi}{3},\pi\right), \\
          &  \Phi^{(\Bes)}(z)\begin{pmatrix}
            0 & 1 \\-1 & 0
        \end{pmatrix}, &\quad \arg z\in\left(-\pi,-\frac{2\pi}{3}\right), \\
     &   \Phi^{(\Bes)}(z)\begin{pmatrix}
           0 & 1 \\ -1 & 1
        \end{pmatrix}, &\quad \arg z\in\left(-\frac{2\pi}{3},0 \right),
    \end{aligned}\right.
\end{equation}
and 
\begin{equation}\label{2E-1_1}
	E^{(-1)}(\lambda)=\left\{\begin{aligned}
	    &P^{(\infty)}(\lambda)\frac{1}{\sqrt{2}}\begin{pmatrix}
	    1 & -i \\ -i & 1 
	\end{pmatrix}\xi(\lambda)^{\frac{\sigma_{3}}{4}}(2\pi)^{\frac{\sigma_{3}}{2}}, & \quad \arg(\lambda+1)\in(0,\pi),\\ 
    &P^{(\infty)}(\lambda)\begin{pmatrix}
        0 & -1 \\ 1 & 0
    \end{pmatrix}\frac{1}{\sqrt{2}}\begin{pmatrix}
	    1 & -i \\ -i & 1 
\end{pmatrix}\xi(\lambda)^{\frac{\sigma_{3}}{4}}(2\pi)^{\frac{\sigma_{3}}{2}}, & \quad \arg(\lambda+1)\in(-\pi,0).
	\end{aligned}\right.
\end{equation}
It follows from \eqref{2N_1} and \eqref{2Cm-1_1} that $E^{(-1)}(\lambda)$ is analytic for $\lambda\in U(-1,\delta)$. From \eqref{2N_1}, \eqref{2P-1_1}-\eqref{2E-1_1} and \eqref{Bes00}, as $t\to+\infty$, we have \eqref{2P-1N-1_1}.

\subsubsection{Local parametrix near $\lambda=-a$}
The local parametrix $P^{(-a)}$ satisfies the following RH problem, where $a$ is defined in \eqref{2a_1}.

\subsubsection*{RH problem for $P^{(-a)}$}
\begin{description}
	\item(1)
    $P^{(-a)}(\lambda)$ is analytic for $\lambda\in U(-a,\delta)\setminus \Sigma_{T}$.

\item(2)
 $P^{(-a)}(\lambda)$ has the same jumps as $T(\lambda)$ on $U(-a,\delta)\cap\Sigma_{T}$.
 
\item(3)
 On the boundary $\partial U(-a,\delta)$,  we have 
\begin{equation}\label{2PaN-1_1}
	P^{(-a)}(\lambda)P^{(\infty)}(\lambda)^{-1}=I+O\left(t^{-1}\right), \quad t \to +\infty.
\end{equation}

\end{description}

We define the conformal mapping
\begin{equation}\label{2cma_1}
    \xi(\lambda)=-\left(\frac{3t}{2}\right)^{\frac{2}{3}}(\lambda+1)^{\frac{1}{3}}(\lambda+a).
\end{equation}
Then as $\lambda\to-a$, we have
\begin{equation}\label{2Cma_1}
    \xi(\lambda)=-\left(\frac{3t}{2}\right)^{\frac{2}{3}}(1-a)^{\frac{1}{3}}(\lambda+a)+O((\lambda+a)^{2}).
\end{equation}
Let $\Phi^{(\Ai)}$ be the Airy parametrix, as given in Appendix \ref{Airy}. Then the solution to the above RH problem can be constructed as follows:
\begin{equation}\label{2Pa_1}
    P^{(-a)}(\lambda)=E^{(-a)}(\lambda)P^{(-a)}_{0}(\xi(\lambda))e^{-itg(\lambda)\sigma_{3}}, \quad \lambda\in U(-a,\delta),
\end{equation}
where
\begin{equation}
   P^{(-a)}_{0}(z)=\left\{\begin{aligned}
   &  \Phi^{(\Ai)}(z)(-\sigma_{3})2^{-\frac{\sigma_{3}}{2}},   &\quad \Im z>0,  \\
    &  \Phi^{(\Ai)}(z)\sigma_{1}2^{\frac{\sigma_{3}}{2}},  &\quad \Im z<0 ,
   \end{aligned}\right.
\end{equation}
and
\begin{equation}\label{2Ea_1}
    E^{(-a)}(\lambda)=\left\{\begin{aligned}
    &   P^{(\infty)}(\lambda)(-\sigma_{3})2^{\frac{\sigma_{3}}{2}}\frac{1}{\sqrt{2}}\begin{pmatrix}
        1 & -i \\ -i & 1
    \end{pmatrix}\xi(\lambda)^{\frac{\sigma_{3}}{4}},  &\quad \arg(\lambda+a)\in(-\pi,0),  \\
    &  P^{(\infty)}(\lambda)\sigma_{1}2^{\frac{\sigma_{3}}{2}}\frac{1}{\sqrt{2}}\begin{pmatrix}
        1 & -i \\ -i & 1
    \end{pmatrix}\xi(\lambda)^{\frac{\sigma_{3}}{4}},  &\quad\arg(\lambda+a)\in(0,\pi).
    \end{aligned}\right.
\end{equation}
It follows from \eqref{2N_1} and \eqref{2Cma_1} that $E^{(-a)}(\lambda)$ is analytic for $\lambda\in U(-a,\delta)$. From \eqref{2N_1}, \eqref{2Pa_1}-\eqref{2Ea_1} and \eqref{Ai00}, as $t\to+\infty$, we have \eqref{2PaN-1_1}.

\subsubsection{Local parametrix near $\lambda=1$}

The local parametrix $P^{(1)}$ satisfies the following RH problem.

\subsubsection*{RH problem for $P^{(1)}$}
\begin{description}
	\item(1)
    $P^{(1)}(\lambda)$ is analytic for $\lambda\in U(1,\delta)\setminus \Sigma_{T}$.
   
\item(2)
$P^{(1)}(\lambda)$ has the same jumps as $T(\lambda)$ on $U(1,\delta)\cap\Sigma_{T}$.

\item(3)
 On the boundary $\partial U(1,\delta)$, we have
\begin{equation}\label{2P1N-1_1}
	P^{(1)}(\lambda) P^{(\infty)}(\lambda)^{-1}=I+O\left(t^{-1}\right), \quad t \to +\infty,
\end{equation}
\end{description}

We define the conformal mapping
\begin{equation}\label{2cm1_1}\begin{aligned}
    \xi(\lambda)
    =&2t\left[\sqrt{2}(1+a)^{\frac{3}{2}}-(\lambda+1)^{\frac{1}{2}}(\lambda+a)^{\frac{3}{2}}\right].
\end{aligned}\end{equation}
Then as $\lambda\to1$, we have
\begin{equation}\label{2Cm1_1}
    \xi(\lambda)=-\frac{\sqrt{2+2a}}{2}t(7+a)(\lambda-1)+O((\lambda-1)^{2}).
\end{equation}
Let $\Phi^{(\mathrm{CHF})}$ be the confluent hypergeometric parametrix with the parameter $\beta=ik$, as given in Appendix \ref{CHF}. Then the solution to the above RH problem can be constructed as follows:
\begin{equation}\label{2P1_1}
	P^{(1)}(\lambda)=E^{(1)}(\lambda)P^{(1)}_{0}(\xi(\lambda))e^{-itg(\lambda)\sigma_{3}},\quad \lambda\in U(1,\delta),
\end{equation}
where 
\begin{equation}
    P^{(1)}_{0}(z)=\left\{\begin{aligned}
       & \Phi^{(\mathrm{CHF})}(z)2^{-\frac{\sigma_{3}}{4}}, &\quad \arg z\in\left(0,\frac{\pi}{3}\right)\cup\left(\frac{2\pi}{3},\pi\right),  \\
      &  \Phi^{(\mathrm{CHF})}(z)\begin{pmatrix}
            1 & 0 \\-\frac{1}{\sqrt{2}} & 1
        \end{pmatrix}2^{-\frac{\sigma_{3}}{4}}, &\quad \arg z\in\left(\frac{\pi}{3},\frac{\pi}{2}\right), \\
          &  \Phi^{(\mathrm{CHF})}(z)\begin{pmatrix}
            1 & 0 \\-\sqrt{2} & 1
        \end{pmatrix}2^{-\frac{\sigma_{3}}{4}}, &\quad \arg z\in\left(\frac{\pi}{2},\frac{2\pi}{3}\right), \\
     &   \Phi^{(\mathrm{CHF})}(z)\begin{pmatrix}
            0 & \frac{1}{\sqrt{2}} \\-\sqrt{2} & 0
        \end{pmatrix}2^{-\frac{\sigma_{3}}{4}}, &\quad \arg z\in\left(\pi,\frac{4\pi}{3}\right)\cup\left(-\frac{\pi}{3},0\right),\\
      &  \Phi^{(\mathrm{CHF})}(z)
        \begin{pmatrix}
            0 & \frac{1}{\sqrt{2}} \\ -\sqrt{2} & 1
        \end{pmatrix}
        2^{-\frac{\sigma_{3}}{4}}, &\quad \arg z\in\left(\frac{4\pi}{3},\frac{3\pi}{2}\right),\\
        &  \Phi^{(\mathrm{CHF})}(z)
        \begin{pmatrix}
            0 & \frac{1}{\sqrt{2}} \\ -\sqrt{2} & \frac{1}{2}
        \end{pmatrix}
        2^{-\frac{\sigma_{3}}{4}}, &\quad \arg z\in\left(-\frac{\pi}{2},-\frac{\pi}{3}\right),
    \end{aligned}\right.
\end{equation}
and 
\begin{equation}\label{2E1_1}
	E^{(1)}(\lambda)=P^{(\infty)}(\lambda)e^{it\sqrt{2}(1+a)^{\frac{3}{2}}\sigma_{3}}2^{\frac{\sigma_{3}}{4}}\xi(\lambda)^{ik\sigma_{3}},\quad \arg(\lambda-1)\in(-\pi,\pi).
\end{equation}
It follows from \eqref{2N_1} and \eqref{2Cm1_1} that $E^{(1)}(\lambda)$ is analytic for $\lambda\in U(1,\delta)$. From \eqref{2N_1}, \eqref{2P1_1}-\eqref{2E1_1} and \eqref{CHF00}, as $t\to+\infty$, we have \eqref{2P1N-1_1}.

\subsubsection{Final transformation}
The final transformation is defined as
\begin{equation}
	R(\lambda)=
	\left\{\begin{aligned}
	&	T(\lambda)P^{(-1)}(\lambda)^{-1}, &\quad\lambda\in U(-1,\delta)\setminus\Sigma_{T},\\
   &     T(\lambda)P^{(1)}(\lambda)^{-1}, &\quad\lambda\in U(1,\delta)\setminus\Sigma_{T},\\
   &     T(\lambda)P^{(-a)}(\lambda)^{-1}, &\quad\lambda\in U(-a,\delta)\setminus\Sigma_{T},\\
   &     T(\lambda)P^{(\infty)}(\lambda)^{-1}  &\quad elsewhere,
	\end{aligned}\right.
\end{equation}
where $P^{(\infty)}$ is defined in \eqref{2N_1} and $a$ is given in \eqref{2a_1}. Then $R$ fulfills the following RH problem.

\subsubsection*{RH problem for $R$}
\begin{description}
	\item(1)
     $R(\lambda)$ is analytic for $\lambda\in\mathbb{C}\setminus \Sigma_{R}$, where the contour is shown in Figure \ref{f2R_1}.
\begin{figure}
    \centering
    \includegraphics[width=0.55\linewidth]{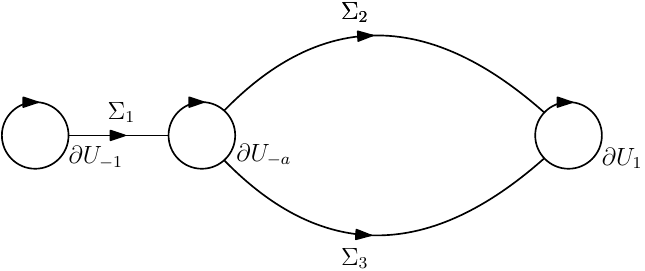}
    \caption{The jump contour of the RH problem for $R$}
    \label{f2R_1}
\end{figure}

\item(2)
$R_{+}(\lambda)= R_{-}(\lambda)J_{R}(\lambda)$, for $\lambda\in \Sigma_{R} $, where
\begin{equation}
	J_{R}(\lambda)=\left\{\begin{aligned}
		&P^{(-1)}(\lambda)P^{(\infty)}(\lambda)^{-1}, &\quad \lambda\in \partial U(-1,\delta),\\
        &P^{(1)}(\lambda)P^{(\infty)}(\lambda)^{-1}, &\quad \lambda\in \partial U(1,\delta),\\
       & P^{(-a)}(\lambda)P^{(\infty)}(\lambda)^{-1}, &\quad \lambda\in \partial U(-a,\delta),\\
      &  P^{(\infty)}_{-}(\lambda) \begin{pmatrix} 
      1 & 2e^{2itg_{-}(\lambda)} \\ 0 & 1
      \end{pmatrix}P^{(\infty)}_{-}(\lambda)^{-1}, &\quad \lambda\in \Sigma_{1},\\
		&P^{(\infty)}(\lambda) \begin{pmatrix} 1 & -\frac{1}{2}e^{2itg(\lambda)}\\0 &1 \end{pmatrix}P^{(\infty)}(\lambda)^{-1}, &\quad \lambda\in \Sigma_{2},\\
       & P^{(\infty)}(\lambda) \begin{pmatrix} 1 & 0 \\ \frac{1}{2}e^{-2itg(\lambda)}& 1 \end{pmatrix}P^{(\infty)}(\lambda)^{-1}, &\quad \lambda\in \Sigma_{3}.
	\end{aligned}\right.		
\end{equation}

\item(3)
 As $\lambda\to\infty$, $R(\lambda )=I+O\left(\lambda^{-1}\right)$.
\end{description}

From the matching conditions \eqref{2P-1N-1_1}, \eqref{2P1N-1_1} and \eqref{2PaN-1_1}, we have as $t\to+\infty$,
\begin{equation}\label{2JR_1}
	J_{R}(\lambda)=\left\{\begin{aligned}
  & I+O(t^{-1}),&\quad \lambda\in\partial U(-1,\delta)\cup\partial U(1,\delta)\cup\partial U(-a,\delta),\\
	&I+O(e^{-ct}),&\quad \lambda\in\Sigma_{1}\cup\Sigma_{2}\cup\Sigma_{3},
	\end{aligned}\right.
\end{equation}
where $c$ is some positive constant. Then we have as $ t\to+ \infty$,
\begin{equation}
	R(\lambda)=I+O\left(t^{-1}\right),
\end{equation}
where the error term is uniform for $\lambda$ bounded away from the jump contour for $R$.

\subsubsection{Proof of \eqref{th2D_1} and \eqref{th2q_1}}
By tracing back the series of invertible transformations
\begin{equation}
	Y\mapsto U \mapsto T \mapsto R,
\end{equation}
we obtain that as $t\to+\infty$, for $\lambda\in\mathbb{C}\setminus(\Omega_{1}\cup\Omega_{2}\cup U(-1,\delta)\cup U(1,\delta)\cup U(-a,\delta))$,
\begin{equation}\label{2transform_1}
	Y(\lambda)=e^{-\frac{it}{8}\left(3a^{2}+6a-1\right)\sigma_{3}}U(\lambda)e^{i[tg(\lambda)-\theta(\lambda)]\sigma_{3}}, 
\end{equation}
where
\begin{equation}\label{2transform_U}
   U(\lambda)=R(\lambda)P^{(\infty)}(\lambda),
\end{equation}
with $P^{(\infty)}$ defined in \eqref{2N_1}. As $\lambda\to\infty$, we have the asymptotics of $P^{(\infty)}(\lambda)$,
\begin{equation}\label{2P00_1}
    P^{(\infty)}(\lambda)=I+\frac{P_{1}^{(\infty)}}{\lambda}+\frac{P^{(\infty)}_{2}}{\lambda^{2}}+O(\lambda^{-3}),
\end{equation}
where 
\begin{equation}\label{2Pinfty1_1}
    P_{1}^{(\infty)}=\begin{pmatrix}
        ik\sqrt{2+2a} & -\frac{i}{4}(1-a)d^{-2}_{\infty} \\
        \frac{i}{4}(1-a)d_{\infty}^{2} & -ik\sqrt{2+2a}
    \end{pmatrix},
\end{equation}
and 
\begin{equation}\label{2Pinfty2_1}
    P_{2}^{(\infty)}=\begin{pmatrix}
        \frac{ik}{4}(1-a)\sqrt{2+2a}-k^{2}(1+a)+\frac{(1-a)^{2}}{32} & \left[\frac{i(1+a)}{8}-\frac{k}{4}\sqrt{2+2a}\right](1-a)d^{-2}_{\infty}\\
        -\left[\frac{i(1+a)}{8}+\frac{k}{4}\sqrt{2+2a}\right](1-a)d^{2}_{\infty} & -\frac{ik}{4}(1-a)\sqrt{2+2a}-k^{2}(1+a)+\frac{(1-a)^{2}}{32}
    \end{pmatrix},
\end{equation}
with $d_{\infty}$ given in \eqref{2D_infty_1}. Then we expand $R$ as $\lambda\to\infty$,
\begin{equation}\label{2R00_lambda_1}
R(\lambda)=I+\frac{R_{1}}{\lambda}+\frac{R_{2}}{\lambda^{2}}+O\left(\lambda^{-3}\right).
\end{equation}
 As $t\to+\infty$, from the jump condition \eqref{2JR_1}, we have
\begin{equation}
    J_{R}(\lambda)=I+\frac{J_{R}^{(1)}(\lambda)}{t}+O\left(t^{-2}\right),
\end{equation}
where for $\lambda\in\partial U(-1,\delta)$,
\begin{equation}\label{2J_R-1_1}
    J_{R}^{(1)}(\lambda)=\frac{1}{8i(\lambda+1)^{\frac{1}{2}}(\lambda+a)^{\frac{3}{2}}}P^{(\infty)}(\lambda)\begin{pmatrix}
        -1 & -2i \\ -2i & 1
    \end{pmatrix} P^{(\infty)}(\lambda)^{-1},
\end{equation}
 for $\lambda\in\partial U(1,\delta)$,
\begin{small}
    \begin{equation}\label{2J_1_1}
\begin{aligned}   
   J_{R}^{(1)}(\lambda)=&\frac{t}{\xi(\lambda)}P^{(\infty)}(\lambda)\begin{pmatrix}
        -ik^{2} & -\frac{2i\Gamma(1-ik)}{\Gamma(ik)}e^{2\sqrt{2}it(1+a)^{\frac{3}{2}}}\xi(\lambda)^{2ik}\\
        \frac{i\Gamma(1+ik)}{2\Gamma(-ik)}e^{-2\sqrt{2}it(1+a)^{\frac{3}{2}}}\xi(\lambda)^{-2ik} &ik^{2}
    \end{pmatrix}P^{(\infty)}(\lambda)^{-1},
\end{aligned}\end{equation}
\end{small}
with $\xi(\lambda)$ given in \eqref{2cm1_1}, and for $\lambda\in\partial U(-a,\delta)$,
\begin{equation}\label{2J_1_a}
    J_{R}^{(1)}(\lambda)=\left\{\begin{aligned}
        &\frac{i}{72(\lambda+1)^{\frac{1}{2}}(\lambda+a)^{\frac{3}{2}}}P^{(\infty)}(\lambda)\begin{pmatrix}
        1 & -3i \\ -12i & -1
    \end{pmatrix}P^{(\infty)}(\lambda)^{-1}, &\quad \Im \lambda>0,\\
&\frac{i}{72(\lambda+1)^{\frac{1}{2}}(\lambda+a)^{\frac{3}{2}}}P^{(\infty)}(\lambda)\begin{pmatrix}
        1 & -12i \\ -3i & -1
    \end{pmatrix}P^{(\infty)}(\lambda)^{-1}, &\quad\Im \lambda<0.
    \end{aligned}\right.\end{equation}
Here $P^{(\infty)}$ is given in \eqref{2N_1}. 
Thus, as $t\to+\infty$, we have
\begin{equation}\label{2R00t_1}
	R(\lambda)=I+\frac{R^{(1)}(\lambda)}{t}+O\left(t^{-2}\right),
\end{equation}
where the error term is uniform for $\lambda$ bounded away from the jump contour for $R$. 
Moreover, since the coefficient $R^{(1)}$ in \eqref{2R00t_1} satisfies the jump condition 
\begin{equation}
	R^{(1)}_{+}(\lambda)-R^{(1)}_{-}(\lambda)=J_{R}^{(1)}(\lambda),\quad \lambda\in\partial U(-1,\delta)\cup\partial U(1,\delta)\cup\partial U(-a,\delta),
\end{equation}
we obtain that
\begin{small}
    \begin{equation}
	R^{(1)}(\lambda)=	\left\{\begin{aligned}
	&\frac{A}{\lambda+1}+\frac{B}{\lambda-1}+\frac{C_{1}}{\lambda+a}+\frac{C_{2}}{(\lambda+a)^{2}},&\quad\lambda\notin \overline{U(-1,\delta)\cup U(1,\delta)\cup U(-a,\delta)}	, \\	&\frac{A}{\lambda+1}+\frac{B}{\lambda-1}+\frac{C_{1}}{\lambda+a}+\frac{C_{2}}{(\lambda+a)^{2}}-J_{R}^{(1)}(\lambda),&\quad\lambda\in U(-1,\delta)\cup U(1,\delta)\cup U(-a,\delta),	
	\end{aligned}\right.
\end{equation}
\end{small}
where $a$ is given in \eqref{2a_1} and the coefficients $A$, $B$, $C_{1}$ and $C_{2}$ are given by
 \begin{equation}
       A=\frac{1}{16(1-a)}\begin{pmatrix}
           i & d_{\infty}^{-2}\\
           d_{\infty}^{2} & -i
       \end{pmatrix},
    \end{equation}
   \begin{small}
   \begin{equation}\begin{aligned}
    B=\frac{1}{2\sqrt{2+2a}(7+a)}(\alpha_{ij})_{i,j=1}^{2},
\end{aligned}\end{equation}
     \begin{equation}
        C_{1}=\frac{1}{144}
            \begin{pmatrix}
      \frac{7i}{1-a}+\frac{96ik^{2}}{1-a^{2}} &d_{\infty}^{-2}\left[\frac{48\sqrt{2}ik}{(1-a)\sqrt{1+a}}-\frac{96k^{2}}{1-a^{2}}+\frac{7}{1-a}\right]\\
       d_{\infty}^{2}\left[-\frac{48\sqrt{2}ik}{(1-a)\sqrt{1+a}}-\frac{96k^{2}}{1-a^{2}}+\frac{7}{1-a}\right] & -\frac{7i}{1-a}-\frac{96ik^{2}}{1-a^{2}}
    \end{pmatrix},
    \end{equation}   
   \end{small}
   and
     \begin{equation}
       C_{2}=\frac{1}{144}\begin{pmatrix}
           -5i & 5d_{\infty}^{-2}\\
            5d_{\infty}^{2} & 5i
       \end{pmatrix}.
    \end{equation}
Here $d_{\infty}$ is given in \eqref{2D_infty_1} 
and $\alpha_{ij}$, for $i,j=1,2$, are given by
\begin{small}
   \begin{equation}
    \alpha_{11}=-(f_{1}-f_{2})\left(\sqrt{\frac{2}{1+a}}-\sqrt{\frac{1+a}{2}}\right)+2ik^{2}\left(\sqrt{\frac{2}{1+a}}+\sqrt{\frac{1+a}{2}}\right),
\end{equation}
\begin{equation}
\alpha_{12}=d_{\infty}^{-2}\left[-2k^{2}\left(\sqrt{\frac{2}{1+a}}-\sqrt{\frac{1+a}{2}}\right)-i(f_{1}-f_{2})\left(\sqrt{\frac{2}{1+a}}+\sqrt{\frac{1+a}{2}}\right)+2i(f_{1}+f_{2})\right],
\end{equation}
\begin{equation}
\alpha_{21}=d_{\infty}^{2}\left[-2k^{2}\left(\sqrt{\frac{2}{1+a}}-\sqrt{\frac{1+a}{2}}\right)-i(f_{1}-f_{2})\left(\sqrt{\frac{2}{1+a}}+\sqrt{\frac{1+a}{2}}\right) -2i(f_{1}+f_{2})\right],
\end{equation}
\begin{equation}
    \alpha_{22}=(f_{1}-f_{2})\left(\sqrt{\frac{2}{1+a}}-\sqrt{\frac{1+a}{2}}\right)-2ik^{2}\left(\sqrt{\frac{2}{1+a}}+\sqrt{\frac{1+a}{2}}\right),
\end{equation} 
\end{small}
where $f_{1}$ and $f_{2}$ are given by
\begin{equation}\label{f_1}
    f_{1}=\frac{\Gamma(1+ik)}{\Gamma(-ik)}e^{-2\sqrt{2}it(1+a)^{\frac{3}{2}}}2^{-5ik}(1+a)^{-3ik}\left(\frac{(7+a)t}{1-a}\right)^{-2ik},\end{equation}
\begin{equation}\label{f_2}
f_{2}=\frac{\Gamma(1-ik)}{\Gamma(ik)}e^{2\sqrt{2}it(1+a)^{\frac{3}{2}}}2^{5ik}(1+a)^{3ik}\left(\frac{(7+a)t}{1-a}\right)^{2ik}.
\end{equation}
Expanding $R^{(1)}$ into the Laurent expansion at infinity, as $t\to+\infty$, we obtain the asymptotics of $R_{1}$ and $R_{2}$:
\begin{equation}\label{2R1_1}
	R_{1}=\frac{1}{t}(A+B+C_{1})+O(t^{-2}),  
\end{equation}
\begin{equation}\label{2R2_1}
    R_{2}=\frac{1}{t}(-A+B-aC_{1}+C_{2})+O(t^{-2}).
\end{equation}
From \eqref{2transform_U}, \eqref{2P00_1} and \eqref{2R00_lambda_1}, the asymptotics of $U$ can be expressed in the following form
\begin{equation}
    U(\lambda)=I+\frac{U_{1}}{\lambda}+\frac{U_{2}}{\lambda^{2}}+O(\lambda^{-3}),\quad \lambda\to\infty,
\end{equation}
where the coefficients are defined by
\begin{equation}\label{2Y1_1}
U_{1}=R_{1}+P^{(\infty)}_{1},
\end{equation}
\begin{equation}\label{2Y2_1}
U_{2}=R_{1}P^{(\infty)}_{1}+R_{2}+P^{(\infty)}_{2},
\end{equation}
with $P^{(\infty)}_{1}$, $P^{(\infty)}_{2}$, $R_{1}$ and $R_{2}$ given in \eqref{2Pinfty1_1}, \eqref{2Pinfty2_1}, \eqref{2R1_1} and \eqref{2R2_1}. From \eqref{iiks}, \eqref{expression_q}, \eqref{2transform_1}, \eqref{2Y1_1} and \eqref{2Y2_1}, as $t\to+\infty$, we obtain the large $t$ asymptotics of $\partial_{x}D$, $\partial_{t}D$ and $q$ for $\gamma=-1$ and $x>0$ in the time-like region, 
\begin{equation}
\begin{aligned}
    \partial_{x}D(x,t)
    =&\frac{t(1-a)^{3}}{8}+2k\sqrt{2+2a}+\frac{4k^{2}}{3t(1-a^{2})}+\frac{2}{9t(1-a)}+\frac{i(1-a)}{2t(1+a)(7+a)}(f_{1}-f_{2})
    \\ &+\frac{k^{2}(a+3)}{t(1+a)(7+a)}+O(t^{-2}),
\end{aligned}
\end{equation}
\begin{small}\begin{equation}
    \begin{aligned}
      \partial_{t}D(x,t)=&-\frac{t(1-a)^{3}(5+3a)}{32}+k(1-a)\sqrt{2+2a}+\frac{k^{2}(-a^{2}+6a+11)}{2t(1+a)(7+a)}+\frac{i(f_{1}-f_{2})(1-a)^{2}}{4t(1+a)(7+a)}\\ &-\frac{(6a+2)k^{2}}{3t(1-a^{2})}+\frac{-6a-10}{36t(1-a)}+O(t^{-2}),
    \end{aligned}
\end{equation}
\end{small}
\begin{small}
    \begin{equation}
    \begin{aligned}
        q(x,t)=& e^{\frac{it}{4}(3a^{2}+6a-1)}d_{\infty}^{2}\Bigg[-\frac{1-a}{2}+\frac{i}{8t(1-a)}+\frac{2\sqrt{2}k}{3t(1-a)\sqrt{1+a}}-\frac{4ik^{2}}{3t(1-a^{2})}+\frac{7i}{72t(1-a)}
        \\&-\frac{ik^{2}(1-a)}{t(1+a)(7+a)}+\frac{(f_{1}-f_{2})(3+a)}{2t(1+a)(7+a)}+\frac{2(f_{1}+f_{2})}{t\sqrt{2+2a}(7+a)}+O(t^{-2})\Bigg],
    \end{aligned}
\end{equation}
\end{small}
where $f_{1}$, $f_{2}$ are given in \eqref{f_1} and \eqref{f_2} and the error terms are uniform for $(x, t)$ in the time-like region. Substituting \eqref{2a_1} into the above asymptotic expansions, integrating $\partial_x D$ and $\partial_t D$ and using the symmetry in Proposition \ref{SYM}, we obtain the asymptotics for $\gamma=1$ and $-2(1-\delta)t\le x\le0$ with any sufficiently small fixed constant $0<\delta<1$, as given in \eqref{th2D_1} and \eqref{th2q_1}.

\section{Asymptotic analysis in the transition region }\label{sec.3}
In this section, we derive the large $t$ asymptotics of $D$ in \eqref{D} and the corresponding solution to the defocusing NLS equation \eqref{eq:dNLS} in the transition region, where $\frac{x}{2t}-1\in[-M_{1}t^{-\frac{1}{2}},t^{-\frac{1}{6}}]$ and $\gamma\in[-1,1)$ with $M_{1}$ a large constant. Moreover, in Section \ref{3.4}, we derive the asymptotics of $D$ and $q$ in the region $ \frac{x}{2t}-1\in[t^{-\frac{1}{6}}, M_{2}]$ with $M_{2}$ a small fixed constant, which completes the proof of \eqref{th1D} and \eqref{th1q}.

Reviewing the transformation $Y\mapsto T$ in \eqref{1YtoT}, we can construct the same global parametrix $P^{(\infty)}$ given in \eqref{N} and the same parametrix $P^{(1)}$ in $U(1,\delta)$ given in \eqref{1P1}-\eqref{1E1}. As $t\to+\infty$, for $\lambda\in\partial U(1,\delta)$, $P^{(1)}$ satisfies the matching condition
\begin{equation}\label{3P1N-1}
    P^{(1)}(\lambda)\{P^{(\infty)}(\lambda)\}^{-1}=I+O(t^{-1}).
\end{equation}

\subsection{Local parametrix near $\lambda=-1$}\label{3.2}

The parametrix $P^{(-1)}$ solves the following RH problem.

\subsubsection*{RH problem for $P^{(-1)}$}
\begin{description}
	\item(1)
    $P^{(-1)}(\lambda)$ is analytic for $\lambda\in U(-1,\delta)\setminus \Sigma_{T}$, where $\Sigma_{T}$ is given in Figure \ref{f_s}.

\item(2)
$P^{(-1)}(\lambda)$ has the same jumps as $T(\lambda)$ on $U(-1,\delta)\cap\Sigma_{T}$.
   
\item(3)
On the boundary $\partial  U(-1,\delta)$, $P^{(-1)}(\lambda)$ satisfies 
\begin{equation}\label{3P-1N-1}
	P^{(-1)}(\lambda)\{P^{(\infty)}(\lambda)\}^{-1}=I+O\left(t^{-\frac{1}{2}}\right), \quad  t \to +\infty.
\end{equation}
\end{description}

We define the conformal mapping
\begin{equation}\label{3CM}
	\xi(\lambda)=e^{-\frac{\pi i}{4}}\sqrt{2t}(\lambda+1),
\end{equation}
and the variable $s$
\begin{equation}\label{P4s}
	s=e^{-\frac{\pi i}{4}}\sqrt{2t}\left(\frac{x}{2t}-1\right).
\end{equation}
Then for $\frac{x}{2t}-1\in[-M_{1}t^{-\frac{1}{2}},t^{-\frac{1}{6}}]$, $e^{\frac{\pi i}{4}}s(x,t)\in[-\sqrt{2}M_{1},\sqrt{2}t^{\frac{1}{3}}]$.

Let $\Phi$ be the solution to the RH problem associated with Painlev\'e IV equation with the parameters $\Theta=0$, $\Theta_{\infty}=ik$ and the four Stokes multipliers $s_{1}=\frac{\gamma}{1-\gamma}$, $s_{2}=s_{3}=0$ and $s_{4}=-\frac{\gamma}{1-\gamma}$; see Appendix \ref{PainleveIV}. 
The solution to the above RH problem can be constructed as follows:
\begin{equation}\label{3P-1}
	P^{(-1)}(\lambda)=E^{(-1)}(\lambda)P^{(-1)}_{0}(\xi(\lambda))e^{-i\theta(\lambda)\sigma_{3}}, \quad \lambda\in U(-1,\delta),
\end{equation}
where
\begin{equation}\label{3P0-1}
    P_{0}^{(-1)}(z)=\left\{\begin{aligned}
    	&\Phi(z;s)\sigma_{1}, &\quad \arg z\in \left(-\frac{\pi}{4}, \frac{3\pi}{2}\right),\\
    	&\Phi(z;s)(1-\gamma)^{\sigma_{3}}\sigma_{1}, &\quad \arg z \in\left(-\frac{\pi}{2},-\frac{\pi}{4}\right),
    		\end{aligned}\right.
\end{equation}
and 
\begin{equation}\label{3E-1}
	E^{(-1)}(\lambda)=P^{(\infty)}(\lambda)\sigma_{1}e^{i(x-t)\sigma_{3}}\xi(\lambda)^{ik\sigma_{3}},\quad \arg(\lambda+1)\in(0,2\pi).
\end{equation}
It follows from \eqref{N} and \eqref{3CM} that $E^{(-1)}(\lambda)$ is analytic for $\lambda\in U(-1,\delta)$. From \eqref{N} , \eqref{3P-1}-\eqref{3E-1}, \eqref{Psiinfty} and \eqref{Psi1Psi2}, for $\lambda\in\partial U(-1,\delta)$ and $\frac{x}{2t}-1\in[-M_{1}t^{-\frac{1}{2}},t^{-\frac{1}{6}}]$, we have
   \begin{equation} \begin{aligned}
    P^{(-1)}(\lambda)P^{(\infty)}(\lambda)^{-1}=& E^{(-1)}(\lambda)\left(I+\frac{\Phi_{1}(s(x,t))}{\xi(\lambda)}+O(\xi^{-2}(\lambda))\right)E^{(-1)}(\lambda)^{-1}
    \\=&I+O(t^{-\frac{1}{2}}(1+|s(x,t)|)^{-1})=I+O(t^{-\frac{1}{2}}),
 \end{aligned}\end{equation}
then $P^{(-1)}(\lambda)$ satisfies the matching condition.

\subsection{Final transformation}
The final transformation is defined as given in \eqref{1R} with the local parametrices $P^{(1)}$ and $P^{(-1)}$ given in \eqref{1P1} and $\eqref{3P-1}$. Then $R(\lambda)$ satisfies the same RH problem in Section \ref{1.6}. From the matching conditions \eqref{3P1N-1} and \eqref{3P-1N-1}, for $\frac{x}{2t}-1\in[-M_{1}t^{-\frac{1}{2}},t^{-\frac{1}{6}}]$ as $t\to+\infty$, we have
\begin{equation}
	J_{R}(\lambda)=\left\{\begin{aligned}
	&I+O\left(t^{-\frac{1}{2}}\right),&\quad \lambda\in\partial U(-1,\delta),\\
   & I+O\left(t^{-1}\right),&\quad \lambda\in\partial U(1,\delta),\\
	&I+O\left(e^{-ct}\right),&\quad \lambda\in\Sigma_{1}\cup\Sigma_{2},
	\end{aligned}\right.
\end{equation}
where $c$ is some positive constant and $\Sigma_{1}$ and $\Sigma_{2}$ are shown in Figure \ref{f_sR}. Then we have as $ t \to+ \infty$,
\begin{equation}
	R(\lambda)=I+O\left(t^{-\frac{1}{2}}\right),
\end{equation}
where the error term is uniform for $\lambda$ bounded away from the jump contour for $R$.

\subsection{Proof of \eqref{th3q} and \eqref{th3q'}}
By tracing back the series of invertible transformations
\begin{equation}
	Y \mapsto T \mapsto R,
\end{equation}
we obtain that as $t\to+\infty$,
\begin{equation}\label{3transform}
	Y(\lambda)=R(\lambda)P^{(\infty)}(\lambda),\quad \quad\lambda\in\mathbb{C}\setminus\left(\Omega_{1}\cup\Omega_{2}\cup U(-1,\delta)\cup U(1,\delta)\right),
\end{equation}
where $P^{(\infty)}$ is defined in \eqref{N}. As $\lambda\to\infty$, the asymptotic expansion for $P^{(\infty)}$ is given in \eqref{1P1P2}. 

We expand $R$ as $\lambda\to\infty$,
\begin{equation}\label{3R00_lambda}
R(\lambda)=I+\frac{R_{1}}{\lambda}+O\left(\lambda^{-2}\right).
\end{equation}
 As $t\to+\infty$, we have
\begin{equation}
	R(\lambda)=I+\frac{R^{(1)}(\lambda)}{t^{\frac{1}{2}}}+\frac{R^{(2)}(\lambda)}{t}+O\left(t^{-\frac{3}{2}}\right),
\end{equation}
where the error term is uniform for $\lambda$ bounded away from the jump contour for $R$. As $t\to+\infty$, from the jump condition \eqref{1JR}, we have
\begin{equation}
    J_{R}(\lambda)=I+\frac{J_{R}^{(1)}(\lambda)}{t^{\frac{1}{2}}}+\frac{J^{(2)}_{R}(\lambda)}{t}+O\left(t^{-\frac{3}{2}}\right),
\end{equation}
where for $\lambda\in\partial U(-1,\delta)$,
\begin{small}
    \begin{equation}\label{3J_R1}
        \begin{aligned}
           J_{R}^{(1)}(\lambda)=& \frac{e^{\frac{\pi i}{4}}}{\sqrt{2}(\lambda+1)}P^{(\infty)}(\lambda)e^{i(t-x)\sigma_{3}}\xi(\lambda)^{-ik\sigma_{3}}
        \sigma_{1} \Phi_{1}\sigma_{1}  
\xi(\lambda)^{ik\sigma_{3}}e^{i(x-t)\sigma_{3}}P^{(\infty)}(\lambda)^{-1},
        \end{aligned}
    \end{equation}
\end{small}
\begin{equation}
    J_{R}^{(2)}(\lambda)=\frac{i}{2(\lambda+1)^{2}}P^{(\infty)}(\lambda)e^{i(t-x)\sigma_{3}}\xi(\lambda)^{-ik\sigma_{3}}
        \sigma_{1} \Phi_{2}\sigma_{1}  
\xi(\lambda)^{ik\sigma_{3}}e^{i(x-t)\sigma_{3}}P^{(\infty)}(\lambda)^{-1},
\end{equation}
where $\Phi_{1}$ and $\Phi_{2}$ are defined in \eqref{Psiinfty} and $\xi$ is given in \eqref{3CM}, and for $\lambda\in\partial U(1,\delta)$,
\begin{equation}
    J_{R}^{(1)}(\lambda)=0,
\end{equation}
\begin{equation}\begin{aligned}
     J_{R}^{(2)}(\lambda)=&\frac{t}{2(x+t+t\lambda)(\lambda-1)}P^{(\infty)}(\lambda)e^{i(x+t)\sigma_{3}}e^{-\frac{\pi}{2}\left(k-i\right)\sigma_{3}}\xi(\lambda)^{ik\sigma_{3}}\begin{pmatrix}
	    ik^{2} & -ie^{k\pi}\frac{\Gamma(1-ik)}{\Gamma(ik)}\\ ie^{-k\pi}\frac{\Gamma(1+ik)}{\Gamma(-ik)} & -ik^{2} 
	\end{pmatrix}
    \\&\times \xi(\lambda)^{-ik\sigma_{3}}e^{\frac{\pi}{2}\left(k-i\right)\sigma_{3}}e^{-i(x+t)\sigma_{3}}P^{(\infty)}(\lambda)^{-1}, 
\end{aligned}\end{equation}
where $\xi$ is given in \eqref{1cm1}. Since $R^{(1)}$ and $R^{(2)}$ satisfy the jump conditions
\begin{equation}
	R^{(1)}_{+}(\lambda)-R^{(1)}_{-}(\lambda)=J_{R}^{(1)}(\lambda),\quad \lambda\in\partial U(\pm1,\delta),
\end{equation}
\begin{equation}
    R^{(2)}_{+}(\lambda)-R^{(2)}_{-}(\lambda)=R_{-}^{(1)}(\lambda)J_{R}^{(1)}(\lambda)+J_{R}^{(2)}(\lambda), \quad \lambda\in\partial U(\pm 1,\delta),
\end{equation}
we obtain that
\begin{equation}
	R^{(1)}(\lambda)=	\left\{\begin{aligned}
&	\frac{C}{\lambda+1},&\quad\lambda\notin \overline{U(-1,\delta)}	, \\	&\frac{C}{\lambda+1}-J_{R}^{(1)}(\lambda),&\quad\lambda\in U(-1,\delta),	
	\end{aligned}\right.
\end{equation}
and 
\begin{equation}
    R^{(2)}(\lambda)=\left\{\begin{aligned}
       & \frac{C_{1}}{\lambda+1}+\frac{C_{2}}{(\lambda+1)^{2}}+\frac{A}{\lambda-1}, &\quad \lambda\notin\overline{U(-1,\delta)\cup U(1,\delta)}, \\
       & \frac{C_{1}}{\lambda+1}+\frac{C_{2}}{(\lambda+1)^{2}}+\frac{A}{\lambda-1}-R^{(1)}(\lambda)J^{(1)}_{R}(\lambda)-J_{R}^{(2)}(\lambda), &\quad \lambda\in U(-1,\delta)\cup U(1,\delta).
    \end{aligned}\right.
\end{equation}
 Expanding $R^{(1)}$ and $R^{(2)}$ into the Laurent expansion at infinity, we obtain the asymptotics for $R_{1}$:
 \begin{equation}\label{3R1R2}
	R_{1}=\frac{C}{t^{\frac{1}{2}}}+\frac{A+C_{1}}{t}+O\left(t^{-\frac{3}{2}}\right), 
\end{equation}
where
   \begin{equation}\begin{aligned}
    C=\frac{e^{\frac{\pi i}{4}}}{\sqrt{2}}\begin{pmatrix}
	   - (\Phi_{1})_{11} & 
        (\Phi_{1})_{21}(1-\gamma)^{\frac{3}{4}}(8t)^{-ik}e^{2i(t-x)}\\ (\Phi_{1})_{12}(1-\gamma)^{-\frac{3}{4}}(8t)^{ik}e^{2i(x-t)} 
        &  (\Phi_{1})_{11}
	\end{pmatrix},
\end{aligned}\end{equation}
\begin{equation}
A_{11}=\frac{itk^{2}}{2(x+2t)}, \quad A_{21}=-\frac{it\Gamma(1+ik)e^{-2i(x+t)}}{2\Gamma(-ik)(x+2t)}[4(x+2t)]^{-2ik}, \end{equation}
\begin{equation}
(C_{1})_{11}=\frac{k}{2}(\Phi_{1})_{12}(\Phi_{1})_{21}=\frac{k}{4}H'(s;\gamma).
\end{equation}
From \eqref{1P00}, \eqref{3transform} and \eqref{3R00_lambda}, the asymptotics of $Y$ can be expressed in the following form
\begin{equation}
    Y=I+\frac{Y_{1}}{\lambda}+O(\lambda^{-2}),\quad \lambda\to\infty,
\end{equation}
where the coefficients are defined by
\begin{equation}\label{3Y1Y2}
Y_{1}=R_{1}+P^{(\infty)}_{1},
\end{equation}
with $P^{(\infty)}_{1}$ and $R_{1}$ given in \eqref{1P1P2} and \eqref{3R1R2}.

From \eqref{def_H}, \eqref{iiks}, \eqref{expression_q}, \eqref{3transform}, \eqref{3R1R2} and \eqref{3Y1Y2},  as $t\to+\infty$ for $\gamma\in[-1,1)$, we obtain the asymptotics of $q$ given in \eqref{th3q} and the asymptotics of $\partial_{x} D$
\begin{equation}\label{th3dx}
\partial_{x}D(x,t)=4k+\frac{e^{-\frac{\pi i}{4}}}{\sqrt{2t}}[\sigma_{IV}(s;\gamma)+2iks]+\frac{k^{2}}{2t+x}-\frac{ik}{4t}\left(\sigma_{IV}'(s;\gamma)+2ik\right)+O(t^{-\frac{3}{2}}),
\end{equation}
where the error term is uniform for $\frac{x}{2t}-1\in[-M_{1}t^{-\frac{1}{2}},t^{-\frac{1}{6}}]$. By Proposition \ref{SYM}, we obtain the asymptotics of $q$ in \eqref{th3q'} for $-\frac{x}{2t}-1\in[-M_{1}t^{-\frac{1}{2}},t^{-\frac{1}{6}}]$

\subsection{Proof of \eqref{th1D}, \eqref{th1D'}, \eqref{th1q} and \eqref{th1q'} for $\frac{x}{2t}-1\in[t^{-\frac{1}{6}},M_{2}]$}\label{3.4}
 Let $\delta>0$ be an arbitrarily small constant. From \eqref{3CM}, \eqref{P4s} and Lemma \ref{smallnorm}, there exists a small constant $M_{2}>\delta$ such that for $\frac{x}{2t}-1\in[t^{-\frac{1}{6}},M_{2}]$ , as $t\to+\infty$, we have uniformly that for $\lambda\in\partial U(-1,\delta)$,
\begin{small}
\begin{equation}\begin{aligned}
&J_{R}(\lambda)=I+\frac{i}{(x-2t)(\lambda+1)}\\ &\times\begin{pmatrix}
        \frac{k^{2}}{2} & 
        \frac{e^{2i(t-x)}\Gamma(1+ik)}{2(1-\gamma)\Gamma(-ik)}[2(\lambda-1)(x-2t)]^{-2ik} \\-\frac{(1-\gamma)e^{2i(x-t)}\Gamma(1-ik)}{2\Gamma(ik)}[2(\lambda-1)(x-2t)]^{2ik} & -\frac{k^{2}}{2}
    \end{pmatrix} +O((x-2t)^{-2}).
\end{aligned}\end{equation}
\end{small}
Moreover, the space-like region $0\le2(1+\delta)t\le x$ and the region $\frac{x}{2t}-1\in[t^{-\frac{1}{6}},M_{2}]$ overlap. Then a calculation similar to the one leading to \eqref{3R1R2} gives that as $t\to+\infty$,
\begin{equation}
    (R_{1})_{11}=\frac{ik^{2}}{2(x-2t)}+\frac{ik^{2}}{2(x+2t)}+O((x-2t)^{-2}),
\end{equation}
\begin{equation}
    (R_{1})_{21}=-\frac{ie^{2i(x-t)}\Gamma(1-ik)}{2\Gamma(ik)(x-2t)}[4(x-2t)]^{2ik}-\frac{ie^{-2i(x+t)}\Gamma(1+ik)}{2\Gamma(-ik)(x+2t)}[4(x+2t)]^{-2ik}+O((x-2t)^{-2}),
\end{equation}
uniformly for $\frac{x}{2t}-1\in[t^{-\frac{1}{6}},M_{2}]$.
From \eqref{iiks}, as $x,t\to+\infty$, we have the asymptotics of $q$ in the region $\frac{x}{2t}-1\in[t^{-\frac{1}{6}},M_{2}]$ given in \eqref{th1q} and
\begin{equation}\label{th3dx1}
    \partial_{x}D(x,t)=4k+\frac{k^{2}}{x-2t}+\frac{k^{2}}{x+2t}+O((x-2t)^{-2}),
\end{equation}
where the error term is uniform in the region $\frac{x}{2t}-1\in[t^{-\frac{1}{6}},M_{2}]$ with a small constant $M_{2}>\delta>0$. By Proposition \ref{SYM}, we obtain the asymptotics of $q$ in \eqref{th1q'} for $-\frac{x}{2t}-1\in[t^{-\frac{1}{6}},M_{2}]$ and $\gamma\in(-1,1]$ as $x\to-\infty$ and $t\to+\infty$.

Let $(x_{0},t)$ lie in the region $\frac{x}{2t}-1\in(\delta,M_{2})$. For $(x,t)$ in the region $\frac{x}{2t}-1\in[t^{-\frac{1}{6}},M_{2}]$, integrating $\partial_{x}D$ in \eqref{th3dx1} from $(x_{0},t)$ to $(x,t)$, then we have the asymptotics of $D$ in \eqref{th1D} holds in the region $\frac{x}{2t}-1\in[t^{-\frac{1}{6}},M_{2}]$ for $\gamma\in[-1,1)$, as $x,t\to+\infty$. By Proposition \ref{SYM}, we have the asymptotics of $D$ in \eqref{th1D'} in the region $-\frac{x}{2t}-1\in[t^{-\frac{1}{6}},M_{2}]$ for $\gamma\in(-1,1]$, as $x\to-\infty$ and $t\to+\infty$.

\subsection{Proof of \eqref{th3D} and \eqref{th3D'}}
For $(x,t)$ in the region $\frac{x}{2t}-1\in[-M_{1}t^{-\frac{1}{2}},t^{-\frac{1}{6}}]$, we integrate $\partial_{x}D$ in \eqref{th3dx1} from $(x_{0},t)$ to $(2t(1+t^{-\frac{1}{6}}),t)$ and integrate $\partial_{x}D$ in \eqref{th3dx} from $(2t(1+t^{-\frac{1}{6}}),t)$ to $(x,t)$
\begin{small}
    \begin{equation}
\begin{aligned}\label{pfD}
    D(x,t)=&D(x_{0},t)+\int^{x}_{2t(1+t^{-\frac{1}{6}})}\partial_{w}D(w,t)\mathrm{d}w+\int_{x_{0}}^{2t(1+t^{-\frac{1}{6}})}\partial_{w}D(w,t)\mathrm{d}w
    \\=&D(x_{0},t)+\int^{x}_{2t(1+t^{-\frac{1}{6}})}\left[4k+\frac{e^{-\frac{\pi i}{4}}}{\sqrt{2t}}[\sigma_{IV}(s;\gamma)+2iks]+\frac{k^{2}}{w+2t}-\frac{ik}{4t}\left(\sigma_{IV}'(s;\gamma)+2ik\right)+O(t^{-\frac{3}{2}})\right]\mathrm{d}w
    \\ &+\int_{x_{0}}^{2t(1+t^{-\frac{1}{6}})}\left[4k+\frac{k^{2}}{w-2t}+\frac{k^{2}}{w+2t}+O((w-2t)^{-2})\right]\mathrm{d}w\\
    =&D(x_{0},t)+4k(x-x_{0})+k^{2}\ln(w+2t)\bigg|_{x_{0}}^{x}-\int_{e^{\frac{\pi i}{4}}s(x,t)}^{+\infty}\left[e^{-\frac{\pi i}{4}}\sigma_{IV}(e^{-\frac{\pi i}{4}}\tau;\gamma)+2k\tau-\frac{k^{2}\tau}{\tau^{2}+1}\right]\mathrm{d}\tau \\
     &-k^{2}\ln(\sqrt{2}t^{\frac{1}{3}})+\frac{k^{2}}{2}\ln (1+|s(x,t)|^{2})+k^{2}\ln(w-2t)\bigg|^{2t(1+t^{-\frac{1}{6}})}_{x_{0}}+\mathcal{E}(x,t),
\end{aligned}\end{equation}
\end{small}
where
\begin{small}
    \begin{equation}\label{pfE}
    \begin{aligned}
        \mathcal{E}(x,t)=&\int_{\sqrt{2}t^{\frac{1}{3}}}^{+\infty}\left[e^{-\frac{\pi i}{4}}\sigma_{IV}(e^{-\frac{\pi i}{4}}\tau;\gamma)+2k\tau-\frac{k^{2}\tau}{\tau^{2}+1}\right]\mathrm{d}\tau
        -\frac{k^{2}}{2}\ln(1+2^{-1}t^{-\frac{2}{3}})
        \\&-\int^{x}_{2t(1+t^{-\frac{1}{6}})}\left[\frac{ik}{4t}\left(\sigma_{IV}'(s;\gamma)+2ik\right)+O(t^{-\frac{3}{2}})\right]\mathrm{d}w.
    \end{aligned}
\end{equation}
\end{small}
Since $\sigma_{IV}(s;\gamma)$ is pole-free with the asymptotics in \eqref{th4H}, as $t\to+\infty$, we have
\begin{small}\begin{equation}\label{pf2}
    \int_{\sqrt{2}t^{\frac{1}{3}}}^{+\infty}\left[e^{-\frac{\pi i}{4}}\sigma_{IV}(e^{-\frac{\pi i}{4}}\tau;\gamma)+2k\tau-\frac{k^{2}\tau}{\tau^{2}+1}\right]\mathrm{d}\tau=O(t^{-\frac{2}{3}}),
\end{equation}
\end{small}
\begin{small}
    \begin{equation}\label{pf3}
    \ln(1+2^{-1}t^{-\frac{2}{3}})=O(t^{-\frac{2}{3}}),
\end{equation}
\end{small}
\begin{small}
    \begin{equation}\label{pf4}\begin{aligned}
  &\int^{x}_{2t(1+t^{-\frac{1}{6}})}\left[\frac{ik}{4t}\left(\sigma_{IV}'(s;\gamma)+2ik\right)+O(t^{-\frac{3}{2}})\right]\mathrm{d}w\\
  =&-\frac{k}{2\sqrt{2t}}\left[e^{-\frac{\pi i}{4}}\sigma_{IV}(e^{-\frac{\pi i}{4}}\tau;\gamma)+2k\tau\right]\bigg|_{\sqrt{2}t^{\frac{1}{3}}}^{e^{\frac{\pi i}{4}}s(x,t)}+O(t^{-\frac{3}{2}}[2t(1+t^{-\frac{1}{6}})-x])
 =O(t^{-\frac{1}{2}}).
\end{aligned}\end{equation}
\end{small}
Combining \eqref{pf2}--\eqref{pf4}, we obtain that
\begin{equation}\label{pfE1}
    \mathcal{E}(x,t)=O(t^{-\frac{1}{2}}),
\end{equation}
which is uniform for $\frac{x}{2t}-1\in[-M_{1}t^{-\frac{1}{2}},t^{-\frac{1}{6}}]$ with $M_{1}>0$ any large fixed constant.
Then from \eqref{pfD}, \eqref{pfE} and \eqref{pfE1}, we obtain the asymptotics of $D$ in the region $\frac{x}{2t}-1\in[-M_{1}t^{-\frac{1}{2}},t^{-\frac{1}{6}}]$ with $M_{1}>0$ a large fixed constant for $\gamma\in[-1,1)$, as given in \eqref{th3D}. By Proposition \ref{SYM}, the asymptotics of $D$ in the region $-\frac{x}{2t}-1\in[-M_{1}t^{-\frac{1}{2}},t^{-\frac{1}{6}}]$ for $\gamma\in(-1,1]$ is given in \eqref{th3D'}.  Moreover, for $\frac{x}{2t}-1\in [t^{-\frac{1}{6}},M_{2}]$, the large $t$ asymptotics of $D$ in \eqref{th3D} reduces to \eqref{th1D}.

\section{Asymptotic analysis of the Painlev\'e IV equation }\label{sec.p4}
In this section, we derive the asymptotics of a special solution to the Jimbo-Miwa-Okamoto $\sigma$-form of the Painlev\'e IV equation \eqref{eq:sigmaPIV} with the parameters $\Theta=0$ and $\Theta_{\infty}=ik$, which corresponds to the special Stokes multipliers $s_{1}=\frac{\gamma}{1-\gamma}$, $s_{2}=s_{3}=0$ and $s_{4}=-\frac{\gamma}{1-\gamma}$. This is accomplished by using the RH problem for $\Phi$, as outlined in Appendix \ref{PainleveIV}. 

\subsection{Vanishing lemma and the existence of solution to the model RH problem}\label{sec.vanish}

In this section, we will prove the existence of a solution to the RH problem for $\Phi$ in Appendix \ref{PainleveIV} with the parameters $\Theta=0$ and $\Theta_{\infty}=ik$ with the Stokes multipliers $s_{1}=\frac{\gamma}{1-\gamma}$, $s_{2}=s_{3}=0$ and $s_{4}=-\frac{\gamma}{1-\gamma}$.

\begin{lemma}\label{lemma_vanish}
    For $e^{\frac{\pi i}{4}}s\in\mathbb{R}$, we suppose that $\hat{\Phi}(\xi)$ satisfies the same jump conditions in \eqref{j_P4} with the parameters $\Theta=0$ and $\Theta_{\infty}=ik$ with the Stokes multipliers $s_{1}=\frac{\gamma}{1-\gamma}$, $s_{2}=s_{3}=0$ and $s_{4}=-\frac{\gamma}{1-\gamma}$ and at most logarithmic singularity at $\xi=0$. Further assume the behavior at infinity to be
    \begin{equation}
        \hat{\Phi}(\xi;s)=O(\xi^{-1})e^{\left(\frac{\xi^{2}}{2}+s\xi\right)\sigma_{3}}\xi^{-\Theta_{\infty}\sigma_{3}}, \quad \xi\to\infty.
    \end{equation}
    Then we have $\hat{\Phi}(\xi)\equiv0$ for $\xi\in\mathbb{C}$.
\end{lemma}
\begin{proof}

 First we normalize the behavior at infinity and deform the jump contours to $(0,+\infty)$ by defining
\begin{small}\begin{equation}
    \hat{\Phi}^{(1)}(\zeta;\tau)=\left\{\begin{aligned}
       & \hat{\Phi}(e^{-\frac{\pi i}{4}}\zeta;e^{-\frac{\pi i}{4}}\tau)e^{\frac{i}{2}(\zeta^{2}+2\tau\zeta)\sigma_{3}}\begin{pmatrix}
            1 & 0 \\ \frac{\gamma}{1-\gamma}e^{i(\zeta^{2}+2\tau\zeta)} & 1
        \end{pmatrix},&\quad \arg  \zeta\in\left(0,\frac{\pi}{4}\right),\\
      &   \hat{\Phi}(e^{-\frac{\pi i}{4}}\zeta;e^{-\frac{\pi i}{4}}\tau)e^{\frac{i}{2}(\zeta^{2}+2\tau\zeta)\sigma_{3}}(1-\gamma)^{\sigma_{3}}\begin{pmatrix}
             1 & \frac{\gamma}{1-\gamma}e^{-i(\zeta^{2}+2\tau\zeta)} \\ 0 & 1
         \end{pmatrix}, &\quad \arg \zeta\in\left(-\frac{\pi}{4},0\right), \\
         &   \hat{\Phi}(e^{-\frac{\pi i}{4}}\zeta;e^{-\frac{\pi i}{4}}\tau)e^{\frac{i}{2}(\zeta^{2}+2\tau\zeta)\sigma_{3}}, &\quad \arg \zeta\in\left(\frac{\pi}{4},\frac{7\pi}{4}\right)  .
    \end{aligned}\right.
    \end{equation}
\end{small}
    Then $\hat{\Phi}^{(1)}(\zeta)$ is analytic for $\zeta\in\mathbb{C}\setminus[0,+\infty)$ and  $\hat{\Phi}^{(1)}(\zeta)=O\left(\zeta^{-1}\right)$ as $\zeta\to\infty$. Moreover, it fulfills the jump condition
    \begin{equation}\label{hat_J}
	\hat{\Phi}^{(1)}_{+}(\zeta)=\hat{\Phi}^{(1)}_{-}(\zeta)\begin{pmatrix}
	  1+\gamma & -\gamma e^{-i(\zeta^{2}+2\tau\zeta)} \\
      \gamma e^{i(\zeta^{2}+2\tau\zeta)} & 1-\gamma
	\end{pmatrix},\quad\zeta\in(0,+\infty).
\end{equation}

Next we consider an auxiliary function
\begin{equation}
    Q(\zeta)=\hat{\Phi}^{(1)}(\zeta)\left(\hat{\Phi}^{(1)}(\bar{\zeta})\right)^{*},\quad \zeta\notin\mathbb{R}.
\end{equation}
Since $Q(\zeta)=O\left(\zeta^{-2}\right)$ as $\zeta\to\infty$ and  $Q(\zeta)$ is analytic in the upper half plane, it follows by Cauchy's theorem that
\begin{equation}\label{int_Q}
    \int_{\mathbb{R}}Q_{+}(\zeta)\mathrm{d}\zeta=0.
\end{equation}
Similarly, the integral $\int_{\mathbb{R}}Q_{-}(\zeta)\mathrm{d}\zeta=0$. Adding \eqref{int_Q} to its Hermitian conjugate,  we have
\begin{equation}\begin{aligned}
   2 \int_{-\infty}^{0}\hat{\Phi}_{-}^{(1)}(\zeta)\left(\hat{\Phi}^{(1)}_{-}(\zeta)\right)^{*}\mathrm{d}\zeta+\int_{0}^{+\infty}\hat{\Phi}_{-}^{(1)}(\zeta)\left(\hat{J}^{*}(\zeta)+\hat{J}(\zeta)\right)\left(\hat{\Phi}^{(1)}_{-}(\zeta)\right)^{*}\mathrm{d}\zeta=0,
\end{aligned}\end{equation}
where
\begin{equation}
    \hat{J}(\zeta)+\hat{J}^{*}(\zeta)=\begin{pmatrix}
         2+2\gamma & 0 \\ 0 & 2-2\gamma
    \end{pmatrix}.
\end{equation}
For $\gamma\in(-1,1)$, $\hat{J}(\zeta)+\hat{J}^{*}(\zeta)$ is positive definite, which implies both columns of $\hat{\Phi}^{(1)}(\zeta)$ vanish in the lower half plane. Then \eqref{hat_J} gives that both columns of $\hat{\Phi}^{(1)}(\zeta)$ vanish in the upper half plane. For $\gamma=-1$, $\hat{J}(\zeta)+\hat{J}^{*}(\zeta)$  is positive semidefinite, which implies the second column of $\hat{\Phi}^{(1)}(\zeta)$ vanishes in the lower half plane. From the jump condition in \eqref{hat_J}, the first column of $\hat{\Phi}^{(1)}(\zeta)$ vanishes in the upper half plane. Since $\hat{\Phi}^{(1)}(\zeta)$ is analytic across the negative real axis, we have $\hat{\Phi}^{(1)}(\zeta)=0$ for $\zeta\in\mathbb{R}\setminus[0,+\infty)$, which implies $\hat{\Phi}(\xi)\equiv0$. Thus we complete the proof of the Lemma \ref{lemma_vanish}.
\end{proof}

By a standard analysis in \cite{CKV2008, FIK2006, IKO2009}, the vanishing lemma implies that $\Phi(\xi;s)$ is pole-free for $s\in e^{-\frac{\pi i}{4}}\mathbb{R}$. Then from \eqref{def_H} and \eqref{expression_yH}, we have that $\sigma_{IV}$ is a unique pole-free solution to the Jimbo-Miwa-Okamoto $\sigma$-form of Painlev\'e IV equation in \eqref{eq:sigmaPIV}.

To solve the RH problem for $\Phi$, we introduce the transformation $\Phi\mapsto\Psi$ as follows:
\begin{equation}\label{4PhitoPsi}
	\Psi(z)=\left(e^{-\frac{\pi i}{4}}|\tau|\right)^{ik\sigma_{3}}\Phi\left(e^{-\frac{\pi i}{4}}|\tau|z;e^{-\frac{\pi i}{4}}\tau\right)e^{\frac{i\tau^{2}}{2}\varphi(z)\sigma_{3}},
\end{equation}
where $\tau=e^{\frac{\pi i}{4}}s$ and
\begin{equation}
\varphi(z)=z^{2}+2\sgn(\tau) z.
\end{equation} 
 Under this transformation, $\Psi$ solves the following RH problem.

\subsubsection*{RH problem for $\Psi$}
\begin{description}
	\item(1)
    $\Psi(z)$ is analytic for $z\in\mathbb{C}\setminus( e^{\frac{\pi i}{4}}\mathbb{R_{+}}\cup e^{-\frac{\pi i}{4}}\mathbb{R_{+}})$.

\item(2)
$\Psi_{+}(z)=\Psi_{-}(z)J_{\Psi}(z)$, for $z\in\Sigma$, where
\begin{equation}\label{J_Phi}
	J_{\Psi}(z)=\left\{\begin{aligned}
	&	\begin{pmatrix}
			1	& 0 \\ \frac{\gamma}{1-\gamma}e^{i\tau^{2}\varphi(z)}	&1
		\end{pmatrix}, &\quad z\in e^{\frac{\pi i}{4}}\mathbb{R_{+}},\\
	&	\begin{pmatrix}
			1 & -\frac{\gamma}{1-\gamma}e^{-i\tau^{2}\varphi(z)}\\ 0 & 1
		\end{pmatrix}(1-\gamma)^{-\sigma_{3}}, &\quad z\in e^{-\frac{\pi i}{4}}\mathbb{R_{+}}.
	\end{aligned}\right.
\end{equation}

\item(3)
As $z\to\infty$,
\begin{equation}
\Psi(z)=\left[I+O\left(z^{-1}\right)\right]z^{-ik\sigma_{3}},
\end{equation}
where the branch for $z^{ik}$ is taken such that $\arg z\in\left(-\frac{\pi}{4},\frac{7\pi}{4}\right)$.

\item(4)
As $z\to0$, $\Psi(z)=O(\ln|z|)$.
\end{description}

\subsection{Asymptotic analysis of the Painlev\'e IV equation as $\tau\to+\infty$}\label{4.1}
In this section, we consider the case $\gamma\in[-1,1)$ and $\tau>0$.

As $\tau\to+\infty$, the off-diagonal entries of the jump matrices in \eqref{J_Phi} decay exponentially away from the origin. Therefore, the solution to the RH problem for $\Psi$ can be approximated by a global parametrix $P^{(\infty)}$, which is analytic in $\mathbb{C}\setminus e^{-\frac{\pi i}{4}}\mathbb{R_{+}}$, has the same asymptotics as $\Psi(z)$ as $z\to\infty$ and satisfies the jump condition
\begin{equation}
    P^{(\infty)}_{+}(z)=P^{(\infty)}_{-}(z)(1-\gamma)^{-\sigma_{3}}, \quad  z\in e^{-\frac{\pi i}{4}}\mathbb{R_{+}}.
\end{equation}
The global parametrix can be constructed as follows:
\begin{equation}\label{4N}
	P^{(\infty)}(z)=z^{-ik\sigma_{3}},
\end{equation}
where $k=\frac{1}{2\pi}\ln(1-\gamma)$ and the branch for $z^{ik}$ is taken such that $\arg z\in\left(-\frac{\pi}{4},\frac{7\pi}{4}\right)$.

\subsubsection{Local parametrix near $z=0$}\label{4.1.2}
 The local parametrix $P^{(0)}$ satisfies the following RH problem.

\subsubsection*{RH problem for $P^{(0)}$}
\begin{description}
	\item(1)
    $P^{(0)}(z)$ is analytic for $z\in U(0,\delta)\setminus (e^{\frac{\pi i}{4}}\mathbb{R}_{+}\cup e^{-\frac{\pi i}{4}}\mathbb{R}_{+})$.

\item(2)
$P^{(0)}(z)$ has the same jumps as $\Psi(z)$ on $U(0,\delta)\cap(e^{\frac{\pi i}{4}}\mathbb{R}_{+}\cup e^{-\frac{\pi i}{4}}\mathbb{R}_{+})$.

\item(3)
On the boundary $\partial U(0,\delta)$, $P^{(0)}(z)$ satisfies
\begin{equation}\label{4P0N-1}
 P^{(0)}(z)\{P^{(\infty)}(z)\}^{-1}=I+O\left(\tau^{-2}\right),\quad \tau\to+\infty.
\end{equation}
\end{description}

 We define the following conformal mapping 
\begin{equation}\label{4CM}
	\zeta(z)=\tau^{2}\left(2z+z^{2}\right).
\end{equation}

Let $\Phi^{(\mathrm{CHF})}$ be the confluent hypergeometric parametrix with the parameter $\beta=ik$, as given in Appendix \ref{CHF}. The solution to the above RH problem can be constructed as follows:
\begin{equation}\label{4P0z}
	P^{(0)}(z)=E^{(0)}(z)P^{(0)}_{0}(\zeta(z))e^{\frac{i\tau^{2}}{2}\varphi(z)\sigma_{3}},
\end{equation}
where
\begin{equation}\label{4P00z}
	P^{(0)}_{0}(z)=
	\left\{\begin{aligned}
	&	\Phi^{(\mathrm{CHF})}(z)e^{-\frac{k}{2}\pi\sigma_{3}}, &\quad \arg z\in\left(0,\frac{\pi}{4}\right)\cup\left(\frac{2\pi}{3},\pi\right),\\
     &	\Phi^{(\mathrm{CHF})}(z)\begin{pmatrix}
         1 & 0 \\ e^{-k\pi}-e^{k\pi}& 1
      \end{pmatrix}e^{-\frac{k}{2}\pi\sigma_{3}}, &\quad \arg z\in\left(\frac{\pi}{4},\frac{\pi}{3}\right),\\
      &	\Phi^{(\mathrm{CHF})}(z)\begin{pmatrix}
          1 & 0 \\ -e^{k\pi} & 1
      \end{pmatrix}e^{-\frac{k}{2}\pi\sigma_{3}}, &\quad \arg z\in\left(\frac{\pi}{3},\frac{2\pi}{3}\right),\\
      &	\Phi^{(\mathrm{CHF})}(z)\begin{pmatrix}
          0 & e^{-k\pi} \\ -e^{k\pi} & 0
      \end{pmatrix}e^{-\frac{k}{2}\pi\sigma_{3}}, &\quad \arg z\in\left(\pi,\frac{4\pi}{3}\right),\\
      &	\Phi^{(\mathrm{CHF})}(z)\begin{pmatrix}
          0 & e^{-k\pi}\\ -e^{k\pi} & 1
      \end{pmatrix}e^{-\frac{k}{2}\pi\sigma_{3}}, &\quad \arg z\in\left(\frac{4\pi}{3},\frac{3\pi}{2}\right)\cup\left(-\frac{\pi}{2},-\frac{\pi}{3}\right),\\
 &	\Phi^{(\mathrm{CHF})}(z)\begin{pmatrix}
     0 & e^{-k\pi } \\ -e^{k\pi } & 1-e^{-2k\pi} 
 \end{pmatrix}e^{-\frac{k}{2}\pi\sigma_{3}}, &\quad \arg z\in\left(-\frac{\pi}{3},-\frac{\pi}{4}\right),\\
 &	\Phi^{(\mathrm{CHF})}(z)\begin{pmatrix}
     0 & e^{k\pi} \\ -e^{-k\pi} & 0
 \end{pmatrix}e^{-\frac{k}{2}\pi\sigma_{3}}, &\quad \arg z\in\left(-\frac{\pi}{4},0\right),
	\end{aligned}\right.
\end{equation}
and
\begin{equation}\label{4E0z}
	E^{(0)}(z)=P^{(\infty)}(z)e^{\frac{k}{2}\pi \sigma_{3}}\zeta(z)^{ik\sigma_{3}},\quad \arg z\in\left(-\frac{\pi}{4},\frac{7\pi}{4}\right).
\end{equation}
It follows from \eqref{4N} and \eqref{4CM} that $E^{(0)}(z)$ is analytic for $z\in U(0,\delta)$. From \eqref{4N},  \eqref{4P0z}-\eqref{4E0z} and \eqref{CHF00}, the matching condition \eqref{4P0N-1} is fulfilled.

\subsubsection{Final transformation}\label{4.1.5}
The final transformation is defined as
\begin{equation}\label{4TR}
	R(z)=
	\left\{\begin{aligned}
&		\Psi(z)P^{(\infty)}(z)^{-1}, &\quad z\in\mathbb{C}\setminus U(0,\delta),\\
&		\Psi(z)P^{(0)}(z)^{-1}, &\quad z\in U(0,\delta)\setminus(e^{\frac{\pi i}{4}}\mathbb{R}_{+}\cup e^{-\frac{\pi i}{4}}\mathbb{R}_{+}).
	\end{aligned}\right.
\end{equation}
Then $R$ fulfills the following RH problem.

\subsubsection*{RH problem for $R$}
\begin{description}
	\item(1)
    $R(z)$ is analytic for $z\in\mathbb{C}\setminus \Sigma_{R}$, where $\Sigma_{R}=(\partial U(0,\delta)\cup e^{\frac{\pi i}{4}}\mathbb{R}_{+} \cup e^{-\frac{\pi i}{4}}\mathbb{R}_{+})\setminus U(0,\delta) $.

\item(2)
$R_{+}(z)= R_{-}(z)J_{R}(z)$, for $z\in  \Sigma_{R} $, where
\begin{equation}
	J_{R}(z)=\left\{\begin{aligned}
	&	P^{(0)}(z)P^{(\infty)}(z)^{-1}, &\quad z\in \partial U(0,\delta),\\
	&	P^{(\infty)}(z) \begin{pmatrix} 1 & 0\\ \frac{\gamma}{1-\gamma}e^{i\tau^{2}\varphi(z)} &1 \end{pmatrix}P^{(\infty)}(z)^{-1}, &\quad z\in e^{\frac{\pi i}{4}}\mathbb{R}_{+}\setminus U(0,\delta),\\
    &	P^{(\infty)}_{-}(z) \begin{pmatrix} 1 & -\frac{\gamma}{1-\gamma}e^{-i\tau^{2}\varphi(z)} \\ 0&1 \end{pmatrix}P^{(\infty)}_{-}(z)^{-1}, &\quad z\in e^{-\frac{\pi i}{4}}\mathbb{R}_{+}\setminus U(0,\delta).
	\end{aligned}\right.		
\end{equation}

\item(3)
$R(z)=I+O\left(z^{-1}\right)$, as $z\to\infty$.
\end{description}

From the matching condition \eqref{4P0N-1}, we have as $\tau\to+\infty$,
\begin{equation}\label{4J_R}
J_{R}(z)=\left\{\begin{aligned}
	& I+O(\tau^{-2}),&\quad z\in \partial U(0,\delta),\\
 &I+O(e^{-c\tau^{2}}), &\quad z\in  \Sigma_{R}\setminus U(0,\delta),
	\end{aligned}\right.	\end{equation}
    where $c$ is some positive constant. Then we have as $\tau \to +\infty$,
\begin{equation}
	R(z)=I+O\left(\tau^{-2}\right),
\end{equation}
where the error term is uniform for $z$ bounded away from the jump contour for $R$.

\subsubsection{Proof of \eqref{th4H}, \eqref{th4u} and \eqref{th4y}}\label{4.1.6}
By tracing back the series of invertible transformations
\begin{equation}
	\Phi \mapsto \Psi  \mapsto R,
\end{equation}
we obtain that as $\tau\to+\infty$, for $z\in \mathbb{C}\setminus (U(0,\delta)\cup  e^{\frac{\pi i}{4}}\mathbb{R}_{+}\cup e^{-\frac{\pi i}{4}}\mathbb{R}_{+}),$
\begin{equation}\label{4Psi}
	\Phi(\xi;s)=\Phi\left(e^{-\frac{\pi i}{4}}\tau z;e^{-\frac{\pi i}{4}}\tau\right)=\left(e^{-\frac{\pi i}{4}}\tau\right)^{-ik\sigma_{3}}\Psi(z)e^{-\frac{i\tau^{2}}{2}\varphi(z)\sigma_{3}},
\end{equation}
where
\begin{equation}
    \Psi(z)=R(z)P^{(\infty)}(z),
\end{equation}
 with $P^{(\infty)}$ given in \eqref{4N}.

As $z\to \infty$, we have the asymptotic expansion
\begin{equation}\label{R00_z}
    R(z)=I+\frac{R_{1}}{z}+\frac{R_{2}}{z^{2}}+O\left(z^{-3}\right).
\end{equation}
 As $\tau\to+\infty$, we have the asymptotics 
\begin{equation}
    J_{R}(z)=I+\frac{J_{R}^{(1)}(z)}{\tau^{2}}+O\left(\tau^{-4}\right), \quad z\in \partial U(0,\delta),
\end{equation}
where
\begin{equation}
    J_{R}^{(1)}(z)=\frac{1}{z(z+2)}\begin{pmatrix}
    -ik^{2} & -\frac{i\Gamma(1-ik)}{\Gamma(ik)}(1-\gamma)[\tau^{2}(2+z)]^{2ik} \\ \frac{i\Gamma(1+ik)}{(1-\gamma)\Gamma(-ik)}[\tau^{2}(2+z)]^{-2ik} & ik^{2}
\end{pmatrix}.\end{equation}
Thus as $\tau\to+\infty$, we have
\begin{equation}\label{4R00_s}
	R(z)=I+\frac{R^{(1)}(z)}{\tau^{2}}+O\left(\tau^{-4}\right), 
\end{equation}
where the error term is uniform for $z$ bounded away from the jump contour for $R$.
For $z\in\partial U(0,\delta)$, $R^{(1)}$ satisfies the jump condition
\begin{equation}
	R^{(1)}_{+}(z)-R^{(1)}_{-}(z)=J_{R}^{(1)}(z).
\end{equation}
We obtain that
\begin{equation}\label{4R(1)}
	R^{(1)}(z)=	\left\{\begin{aligned}
	&	\frac{A}{z},&\quad z\notin \overline{U(0,\delta)}	, \\	&\frac{A}{z}-J_{R}^{(1)}(z),&\quad z\in U(0,\delta),	
	\end{aligned}\right.
\end{equation}
where 
\begin{equation}
	A=\begin{pmatrix}
       -\frac{ik^{2}}{2} & -\frac{i(1-\gamma)\Gamma(1-ik)}{2\Gamma(ik)}(2\tau^{2})^{2ik}
       \\\frac{i\Gamma(1+ik)}{2(1-\gamma)\Gamma(-ik)}(2\tau^{2})^{-2ik} & \frac{ik^{2}}{2}
    \end{pmatrix}.
\end{equation}
Expanding $R^{(1)}$ into the Laurent expansion at infinity, we obtain the asymptotics for $R_{1}$ and $R_{2}$:
\begin{equation}\label{4R1}
	R_{1}=\frac{A}{\tau^{2}}+O\left(\tau^{-4}\right), \quad R_{2}=O(\tau^{-4})\quad \tau\to+\infty.
\end{equation}
Then $\Psi$ can be expressed in the following form
\begin{equation}\label{4Psi_infty}
    \Psi(z)=\left[I+\frac{R_{1}}{z}+\frac{R_{2}}{z^{2}}+O(z^{-3})\right]z^{-ik\sigma_{3}},\quad z\to\infty.
\end{equation}
As $\tau\to+\infty$, from \eqref{def_H}, \eqref{4Psi}, \eqref{expression_u} and \eqref{expression_yH}, we obtain the asymptotics of $\sigma_{IV}$, $u$ and $y$, as given in  \eqref{th4H}, \eqref{th4u}  and \eqref{th4y}.

\subsection{Asymptotic analysis of the Painlev\'e IV  equation for $\gamma\in(-1,1)$ as $\tau\to-\infty$}\label{4.2}

In this section, we consider the case $\gamma\in(-1,1)$. For $\tau<0$, the phase function $\varphi(z)=z^{2}-2z$ has a saddle point $z=1$.

\subsubsection{Deformation of the jump contour}\label{4.2.1}
We define 
\begin{figure}
    \centering
    \includegraphics[width=0.5\linewidth]{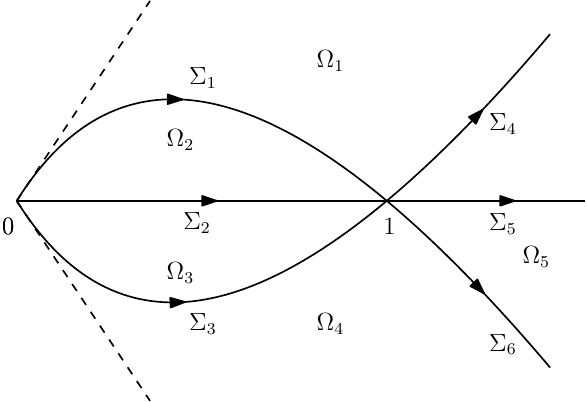}
    \caption{Deformation of the jump contour}
    \label{f5}
\end{figure}
\begin{equation}
	T(z)=
	\left\{\begin{aligned}
	&	\Psi(z)\begin{pmatrix}
			1& 0 \\
			\frac{\gamma}{1-\gamma}e^{i\tau^{2}\varphi(z)}  &1
		\end{pmatrix},&\quad z\in \Omega_{1},\\
    &   \Psi(z)\begin{pmatrix}
			1 & \frac{\gamma}{1+\gamma}e^{-i\tau^{2}\varphi(z)}\\ \frac{\gamma}{1-\gamma}e^{i\tau^{2}\varphi(z)} & \frac{1}{1-\gamma^{2}}
		\end{pmatrix},&\quad z\in \Omega_{2},\\
    &   \Psi(z)(1-\gamma)^{\sigma_{3}}\begin{pmatrix}
			\frac{1}{1-\gamma^{2}} & \frac{\gamma}{1-\gamma}e^{-i\tau^{2}\varphi(z)}\\ \frac{\gamma}{1+\gamma}e^{i\tau^{2}\varphi(z)} & 1
		\end{pmatrix},&\quad z\in \Omega_{3},\\
    &   \Psi(z)(1-\gamma)^{\sigma_{3}}\begin{pmatrix}
			1 & \frac{\gamma}{1-\gamma}e^{-i\tau^{2}\varphi(z)}\\ 0 & 1\end{pmatrix}, &\quad z\in \Omega_{4},   \\
    &   \Psi(z)(1-\gamma)^{\sigma_{3}}, &\quad z\in\Omega_{5},\\
    &   \Psi(z) &elsewhere,
	\end{aligned}\right.
\end{equation}
where the regions $\Omega_{i}$, for $i=1,\dots,5$, are illustrated in Figure \ref{f5}. Then $T$ solves the following RH problem.

\subsubsection*{RH problem for $T$}
\begin{description}
	\item(1)
    $T(z)$ is analytic for $z\in\mathbb{C}\setminus \Sigma_{T}$, where $\Sigma_{T}$ is shown in Fig \ref{f5}.

\item(2)
$T_{+}(z)=T_{-}(z)J_{T}(z)$ , for $z\in\Sigma_{T}$, where
\begin{equation}\label{5JT}
	J_{T}(z)=\left\{\begin{aligned}
&		 \begin{pmatrix}
		1 & -\frac{\gamma}{1+\gamma}e^{-i\tau^{2}\varphi(z)}\\ 0 & 1
		\end{pmatrix}
       , &\quad z\in\Sigma_{1},	\\
       &		(1+\gamma)^{\sigma_{3}}
       , &\quad z\in\Sigma_{2},	\\
    &   \begin{pmatrix}
			1	& 0\\
		\frac{\gamma}{1+\gamma}e^{i\tau^{2}\varphi(z)}& 1
		\end{pmatrix}, &\quad z\in\Sigma_{3},\\
        &		 \begin{pmatrix}
		1 & 0 \\ \frac{\gamma}{1-\gamma}e^{i\tau^{2}\varphi(z)} & 1
		\end{pmatrix}
       , &\quad z\in\Sigma_{4},	\\
   &     (1-\gamma)^{-\sigma_{3}}, &\quad z\in\Sigma_{5},\\
    &     \begin{pmatrix}
			1	& -\frac{\gamma}{1-\gamma}e^{-i\tau^{2}\varphi(z)}\\
			 0 & 1
		\end{pmatrix}, &\quad z\in\Sigma_{6}.
	\end{aligned}\right.
\end{equation}

\item(3)
  As $z\to\infty$, $T(z)= [I+O\left(z^{-1}\right)]z^{-ik\sigma_{3}}$.

\end{description}

\subsubsection{Global parametrix}

Since the jump conditions \eqref{5JT} tend to the identity matrices as $\tau\to-\infty$ except the ones on $\Sigma_{2}\cup\Sigma_{5}$, we need to construct a global parametrix $P^{(\infty)}$ that solves the following RH problem.

\subsubsection*{RH problem for $P^{(\infty)}$}
\begin{description}
	\item(1)
    $P^{(\infty)}(z)$ is analytic for $z\in \mathbb{C}\setminus [0,+\infty)$.
   
\item(2)
$P^{(\infty)}(z)$ satisfies the jump condition
\begin{equation}
        P^{(\infty)}_{+}(z)=P^{(\infty)}_{-}(z)\left\{\begin{aligned}
      &     (1+\gamma)^{\sigma_{3}},  &\quad z\in (0,1),  \\
     &      (1-\gamma)^{-\sigma_{3}},   & \quad z\in(1,+\infty).
        \end{aligned}\right.
    \end{equation}
    
\item(3)
As $z\to\infty$, we have
\begin{equation}
	P^{(\infty)}(z)=[I+O(z^{-1})]z^{-ik\sigma_{3}}.
\end{equation}
\end{description}

The solution to the above RH problem is given by
\begin{equation}\label{5N}
    P^{(\infty)}(z)=z^{il\sigma_{3}}(z-1)^{-i(k+l)\sigma_{3}},
\end{equation}
where the constants $k=\frac{1}{2\pi}\ln(1-\gamma)$ and $l=\frac{1}{2\pi}\ln(1+\gamma)$. The branches of $z^{il}$ and $(z-1)^{i(k+l)}$ chosen by specifying
\begin{equation}
\arg z \in \left(0,2\pi\right), \quad \arg(z-1)\in\left(0,2\pi\right).
\end{equation}

\subsubsection{Local parametrix near $z=0$}\label{4.2.2}
The local parametrix $P^{(0)}$ satisfies the following RH problem.

\subsubsection*{RH problem for $P^{(0)}$}
\begin{description}
	\item(1)
    $P^{(0)}(z)$ is analytic for $z\in U(0,\delta)\setminus \Sigma_{T}$.
   
\item(2)
$P^{(0)}(z)$ has the same jumps as $T(z)$ on $U(0,\delta)\cap\Sigma_{T}$. 

\item(3)
 On the boundary $\partial U(0,\delta)$, we have
\begin{equation}\label{5P0N-1}
	P^{(0)}(z)\{P^{(\infty)}(z)\}^{-1}=I+O(|\tau|^{-2}), \quad \tau \to -\infty.
\end{equation}
 
\end{description}

We define the conformal mapping 
\begin{equation}\label{5cm0}
    \zeta(z)=\tau^{2}(2z-z^{2}).
\end{equation}

Let $\Phi^{(\mathrm{CHF})}$ be the confluent hypergeometric parametrix with the parameter $\beta=il$ given in Appendix \ref{CHF}. Then the solution to the above RH problem can be constructed as follows:
\begin{equation}\label{5P0}
	P^{(0)}(z)=E^{(0)}(z)P^{(0)}_{0}(\zeta(z))e^{-\frac{\pi i}{2}\sigma_{3}}(1+\gamma)^{\frac{\sigma_{3}}{4}}e^{\frac{i}{2}|\tau|^{2}\varphi(z)\sigma_{3}},\quad z\in U(0,\delta),
\end{equation}
where 
\begin{equation}\label{5p0}
    P^{(0)}_{0}(z)=\left\{\begin{aligned}
&        \Phi^{(\mathrm{CHF})}(z)\begin{pmatrix}
    0 & -1 \\ 1 & 0
\end{pmatrix}, &\quad \arg z\in\left(0,\frac{\pi}{4}\right)\cup\left(\frac{2\pi}{3},\pi\right),\\
   &     \Phi^{(\mathrm{CHF})}(z)\begin{pmatrix}
            1 & 0 \\ e^{-l\pi}-e^{l\pi} & 1
        \end{pmatrix}\begin{pmatrix}
            0 & -1 \\ 1 & 0
        \end{pmatrix}, &\quad \arg z\in\left(\frac{\pi}{4},\frac{\pi}{3}\right),\\
         &     \Phi^{(\mathrm{CHF})}(z)\begin{pmatrix}
            1 & 0 \\ -e^{l\pi} & 1
        \end{pmatrix}\begin{pmatrix}
            0 & -1 \\ 1 & 0
        \end{pmatrix}, &\quad \arg z\in\left(\frac{\pi}{3},\frac{2\pi}{3}\right),\\
   &     \Phi^{(\mathrm{CHF})}(z)(1+\gamma)^{-\frac{\sigma_{3}}{2}}, &\quad \arg z\in\left(-\frac{\pi}{4},0\right)\cup\left(\pi,\frac{4}{3}\pi\right),\\
   & \Phi^{(\mathrm{CHF})}(z)\begin{pmatrix}
            1 & 0 \\ e^{l\pi} & 1
        \end{pmatrix}(1+\gamma)^{-\frac{\sigma_{3}}{2}}, &\quad \arg z\in\left(\frac{4\pi}{3},\frac{3\pi}{2}\right)\cup\left(-\frac{\pi}{2},-\frac{\pi}{3}\right),\\
  &      \Phi^{(\mathrm{CHF})}(z)\begin{pmatrix}
            1 & 0 \\ e^{l\pi}-e^{-l\pi} & 1
        \end{pmatrix}(1+\gamma)^{-\frac{\sigma_{3}}{2}}, &\quad \arg z\in\left(-\frac{\pi}{3},-\frac{\pi}{4}\right),
    \end{aligned}\right.
\end{equation}
and 
\begin{equation}\label{5E0}
	E^{(0)}(z)=P^{(\infty)}(z)e^{\frac{\pi i}{2}\sigma_{3}}(1+\gamma)^{-\frac{\sigma_{3}}{4}}[\tau^{2}(2z-z^{2})]^{-il\sigma_{3}}\begin{pmatrix}
	     0 & 1 \\ -1 & 0
	 \end{pmatrix}, \quad \arg z\in(0,2\pi).
\end{equation}
It follows from \eqref{5N} and \eqref{5cm0} that $E^{(0)}(z)$ is analytic for $z\in U(0,\delta)$. From \eqref{5N}, \eqref{5P0}-\eqref{5E0} and \eqref{CHF00}, as $\tau\to-\infty$, we have \eqref{5P0N-1}.

\subsubsection{Local parametrix near $z=1$}\label{4.2.3}
The local parametrix $P^{(1)}$ satisfies the following RH problem.

\subsubsection*{RH problem for $P^{(1)}$}
\begin{description}
	\item(1)
    $P^{(1)}(z)$ is analytic for $z\in U(1,\delta)\setminus \Sigma_{T}$.
   
\item(2)
$P^{(1)}(z)$ has the same jumps as $T(z)$ on $U(1,\delta)\cap\Sigma_{T}$. 

\item(3)
 On the boundary $\partial U(1,\delta)$, we have
\begin{equation}\label{5P1N-1}
	P^{(1)}(z)\{P^{(\infty)}(z)\}^{-1}=I+O(|\tau|^{-1}), \quad \tau \to -\infty.
\end{equation}
\end{description}

Let $\Phi^{(\mathrm{PC})}(z)$ be the parabolic cylinder parametrix with the parameter $\nu=-i(k+l)$ given in Appendix \ref{PC}. Then the solution to the above RH problem can be constructed as follows:
\begin{equation}\label{5P1}
    P^{(1)}(z)=E^{(1)}(z)P^{(1)}_{0}\left(\sqrt{2}e^{\frac{\pi i}{4}}|\tau|(z-1)\right)e^{\frac{i\tau^{2}}{2}\varphi(z)\sigma_{3}},\quad z\in U(1,\delta),
\end{equation}
where
\begin{equation}
   P^{(1)}_{0}(z)= \left\{\begin{aligned}
    &   \Phi^{(\mathrm{PC})}(z)\left(\frac{\sqrt{2\pi}(1-\gamma)^{\frac{7}{2}}(1+\gamma)^{\frac{1}{2}}}{\gamma\Gamma(i(k+l))}\right)^{\frac{\sigma_{3}}{2}}\sigma_{1}, &\quad \arg z\in\left(-\frac{\pi}{4},\frac{\pi}{4}\right),\\
    & \Phi^{(\mathrm{PC})}(z)\left(\frac{\sqrt{2\pi}(1-\gamma)^{\frac{3}{2}}(1+\gamma)^{\frac{1}{2}}}{\gamma\Gamma(i(k+l))}\right)^{\frac{\sigma_{3}}{2}}\sigma_{1}, &\quad \arg z\in\left(\frac{\pi}{4},\frac{5\pi}{4}\right),\\
   & \Phi^{(\mathrm{PC})}(z)\left(\frac{\sqrt{2\pi}(1-\gamma)^{\frac{3}{2}}(1+\gamma)^{\frac{5}{2}}}{\gamma\Gamma(i(k+l))}\right)^{\frac{\sigma_{3}}{2}}\sigma_{1}, &\quad \arg z\in\left(\frac{5\pi}{4},\frac{7\pi}{4}\right),
   \end{aligned} \right.
\end{equation}
and
\begin{small}
    \begin{equation}\label{5E1}\begin{aligned}
    E^{(1)}(z)=&P^{(\infty)}(z)e^{\frac{i\tau^{2}}{2}\sigma_{3}}\left(\frac{\sqrt{2\pi}(1-\gamma)^{\frac{3}{2}}(1+\gamma)^{\frac{1}{2}}}{\gamma\Gamma(i(k+l))}\right)^{\frac{\sigma_{3}}{2}}\left[\sqrt{2}e^{\frac{\pi i}{4}}|\tau|(z-1)\right]^{i(k+l)\sigma_{3}}
    \sigma_{1}
    \\ &\times 2^{-\frac{\sigma_{3}}{2}}\begin{pmatrix}
      \sqrt{2}e^{\frac{\pi i}{4}}|\tau|(z-1)    & 1  \\ 1 & 0
    \end{pmatrix}, \quad \arg (z-1)\in\left(0,\pi\right),\\
     E^{(1)}(z)=&P^{(\infty)}(z)e^{\frac{i\tau^{2}}{2}\sigma_{3}}\left(\frac{\sqrt{2\pi}(1-\gamma)^{\frac{3}{2}}(1+\gamma)^{\frac{5}{2}}}{\gamma\Gamma(i(k+l))}\right)^{\frac{\sigma_{3}}{2}}\left[\sqrt{2}e^{\frac{\pi i}{4}}|\tau|(z-1)\right]^{i(k+l)\sigma_{3}}
    \sigma_{1}
    \\ &\times 2^{-\frac{\sigma_{3}}{2}}\begin{pmatrix}
      \sqrt{2}e^{\frac{\pi i}{4}}|\tau|(z-1)    & 1  \\ 1 & 0
    \end{pmatrix}, \quad \arg (z-1)\in\left(\pi,2\pi\right).
\end{aligned}\end{equation}
\end{small}
It follows from \eqref{5N}  that $E^{(1)}(z)$ in \eqref{5E1} is analytic for $z\in U(1,\delta)$. From \eqref{5N}, \eqref{5P1}, \eqref{5E1} and \eqref{PC00}, as $\tau\to-\infty$, we have \eqref{5P1N-1}.

\subsubsection{Final transformation}\label{4.2.5}
The final transformation is defined as
\begin{equation}\label{5R}
	R(z)=
	\left\{\begin{aligned}
	&	T(z)P^{(0)}(z)^{-1}, &\quad z\in U(0,\delta)\setminus\Sigma_{T},\\
   &     T(z)P^{(1)}(z)^{-1}, &\quad z\in U(1,\delta)\setminus\Sigma_{T},\\
   &     T(z)P^{(\infty)}(z)^{-1}  &\quad elsewhere,
	\end{aligned}\right.
\end{equation}
where $P^{(\infty)}$ is defined in \eqref{5N} and $\Sigma_{T}$ is shown in Figure \ref{f5}. Then $R$ fulfills the following RH problem.

\subsubsection*{RH problem for $R$}
\begin{description}
	\item(1)
     $R(z)$ is analytic for $z\in\mathbb{C}\setminus \Sigma_{R}$, where the contour is shown in Figure \ref{f5R}.
\begin{figure}
    \centering
    \includegraphics[width=0.5\linewidth]{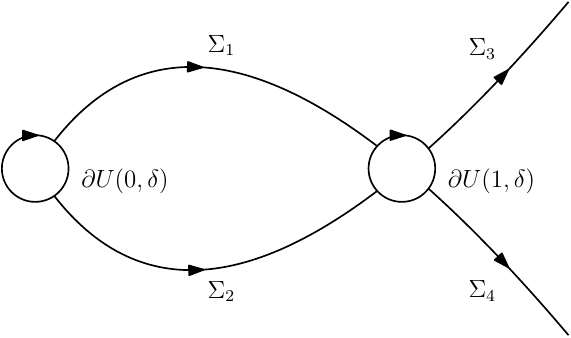}
    \caption{The jump contour of the RH problem for $R$}
    \label{f5R}
\end{figure}

\item(2)
$R_{+}(z)= R_{-}(z)J_{R}(z)$, for $z\in \Sigma_{R} $, where
\begin{equation}\label{5JR}
	J_{R}(z)=\left\{\begin{aligned}
&        P^{(0)}(z)P^{(\infty)}(z)^{-1}, &\quad z\in \partial U(0,\delta),\\
  &      P^{(1)}(z)P^{(\infty)}(z)^{-1}, &\quad z\in \partial U(1,\delta),\\
	&	P^{(\infty)}(z)  \begin{pmatrix}
		1 & -\frac{\gamma}{1+\gamma}e^{-i\tau^{2}\varphi(z)}\\ 0 & 1
		\end{pmatrix}P^{(\infty)}(z)^{-1}, &\quad z\in \Sigma_{1},\\
        &	P^{(\infty)}(z)  \begin{pmatrix}
			1	& 0\\
		\frac{\gamma}{1+\gamma}e^{i\tau^{2}\varphi(z)}& 1
		\end{pmatrix}P^{(\infty)}(z)^{-1}, &\quad z\in \Sigma_{2},\\&	P^{(\infty)}(z)  \begin{pmatrix}
		1 & 0 \\ \frac{\gamma}{1-\gamma}e^{i\tau^{2}\varphi(z)} & 1
		\end{pmatrix}P^{(\infty)}(z)^{-1}, &\quad z\in \Sigma_{3},\\
 &       P^{(\infty)}(z)    \begin{pmatrix}
			1	& -\frac{\gamma}{1-\gamma}e^{-i\tau^{2}\varphi(z)}\\
			 0 & 1
		\end{pmatrix} P^{(\infty)}(z)^{-1}, &\quad z\in\Sigma_{4}.
	\end{aligned}\right.		
\end{equation}

\item(3)
$R(z )=I+O\left(z^{-1}\right)$, as $z\to\infty$.
\end{description}

From the matching conditions \eqref{5P0N-1} and \eqref{5P1N-1}, we have as $\tau\to-\infty$,
\begin{equation}
	J_{R}(z)= I+O\left(|\tau|^{-1}\right),
\end{equation}
uniformly for $z\in\Sigma_{R}$.

\subsubsection{Proof of \eqref{th5H}, \eqref{th5u} and \eqref{th5y}}\label{4.2.6}

By tracing back the series of invertible transformations
\begin{equation}
	\Phi\mapsto \Psi \mapsto T \mapsto R,
\end{equation}
we obtain that as $\tau\to-\infty$, for $z\in \mathbb{C}\setminus(\cup_{i=1}^{5}\Omega_{i}\cup U(0,\delta)\cup U(1,\delta))$,
\begin{equation}\label{5Psi}
	\Phi(\xi;s)=\Phi\left(e^{-\frac{\pi i}{4}}|\tau| z;e^{-\frac{\pi i}{4}}\tau\right)=\left(e^{-\frac{\pi i}{4}}|\tau|\right)^{-ik\sigma_{3}}\Psi(z)e^{-\frac{i\tau^{2}}{2}\varphi(z)\sigma_{3}},
\end{equation}
where 
\begin{equation}
    \Psi(z)=R(z)P^{(\infty)}(z),
\end{equation}
with $P^{(\infty)}$ given in \eqref{5N} and the regions $\Omega_{i}$, for $i=1,\dots,5$, are shown in Figure \ref{f5}. As $z\to\infty$, the asymptotic expansion for $P^{(\infty)}$ in \eqref{5N} can be expressed as follows
\begin{equation}\label{5P00}
    P^{(\infty)}(z)=\left[I+\frac{P^{(\infty)}_{1}}{z}+\frac{P^{(\infty)}_{2}}{z^{2}}+O(z^{-3})\right]z^{-ik\sigma_{3}},
\end{equation}
where $P^{(\infty)}_{1}$ and $P^{(\infty)}_{2}$ are given by
\begin{equation}\label{5N1}
    P^{(\infty)}_{1}=i(k+l)\sigma_{3}, \quad
    P^{(\infty)}_{2}=\frac{i(k+l)}{2}\sigma_{3}-\frac{(k+l)^{2}}{2}I,
\end{equation}
with $k=\frac{1}{2\pi}\ln(1-\gamma)$ and $l=\frac{1}{2\pi}\ln(1+\gamma)$.

Next, we expand $R$ as $z\to\infty$,
\begin{equation}\label{5R00_z}
R(z)=I+\frac{R_{1}}{z}+O\left(z^{-2}\right).
\end{equation}
 As $\tau\to-\infty$, from the jump condition \eqref{5JR}, we have
\begin{equation}
    J_{R}(z)=I+\frac{J_{R}^{(1)}(z)}{|\tau|}+\frac{J_{R}^{(2)}(z)}{|\tau|^{2}}+O\left(|\tau|^{-3}\right),
\end{equation}
where $J_{R}^{(1)}$ is given by
\begin{small}
    \begin{equation}\begin{aligned}
    J_{R}^{(1)}(z)=&\frac{e^{-\frac{\pi i}{4}}}{\sqrt{2}(z-1)}P^{(\infty)}(z)e^{\frac{i\tau^{2}}{2}\sigma_{3}}\left(\frac{\sqrt{2\pi}(1-\gamma)^{\frac{3}{2}}(1+\gamma)^{\frac{1}{2}}}{\gamma\Gamma(i(k+l))}\right)^{\frac{\sigma_{3}}{2}}\left[\sqrt{2}e^{\frac{\pi i}{4}}|\tau|(z-1)\right]^{i(k+l)\sigma_{3}}
   \\ &\times  \begin{pmatrix}
        0 & 1 \\ -i(k+l) & 0
    \end{pmatrix}
    \left[\sqrt{2}e^{\frac{\pi i}{4}}|\tau|(z-1)\right]^{-i(k+l)\sigma_{3}}\left(\frac{\gamma\Gamma(i(k+l))}{\sqrt{2\pi}(1-\gamma)^{\frac{3}{2}}(1+\gamma)^{\frac{1}{2}}}\right)^{\frac{\sigma_{3}}{2}}
    \\ &\times e^{-\frac{i\tau^{2}}{2}\sigma_{3}}P^{(\infty)}(z)^{-1},\quad z\in \partial U (1,\delta),
    \end{aligned}\end{equation}
\end{small}
and $J_{R}^{(2)}$ is given by
    \begin{equation}\begin{aligned}
    J_{R}^{(2)}(z)=&-\frac{i}{2(z-1)^{2}}
    \begin{pmatrix}
       \frac{1}{2}(k+l)(k+l-i) & 0 \\ 0 & -\frac{1}{2}(k+l)(k+l+i)
    \end{pmatrix}
   ,\quad z\in \partial U (1,\delta),
    \end{aligned}\end{equation}
\begin{small}
    \begin{equation}\begin{aligned}
    J_{R}^{(2)}(z)=&\frac{1}{z(2-z)}P^{(\infty)}(z)e^{\frac{\pi i}{2}\sigma_{3}}(1+\gamma)^{-\frac{\sigma_{3}}{4}}\zeta(z)^{-il\sigma_{3}}
   \begin{pmatrix}
        il^{2} & -\frac{i\Gamma(1+il)}{(1+\gamma)^{\frac{1}{2}}\Gamma(-il)}\\ \frac{i(1+\gamma)^{\frac{1}{2}}\Gamma(1-il)}{\Gamma(il)} & -il^{2}
    \end{pmatrix} \\ &
   \times \zeta(z)^{il\sigma_{3}}(1+\gamma)^{\frac{\sigma_{3}}{4}}e^{-\frac{\pi i}{2}\sigma_{3}}P^{(\infty)}(z)^{-1}, \quad z\in \partial U(0,\delta),
    \end{aligned}\end{equation}
\end{small}
with $\zeta(z)$ given in \eqref{5cm0}. Here the global parametrix $P^{(\infty)}$ is given in \eqref{5N}.

 As $\tau\to-\infty$, we have
\begin{equation}\label{5R00_s}
	R(z)=I+\frac{R^{(1)}(z)}{|\tau|}+\frac{R^{(2)}(z)}{|\tau|^{2}}+O\left(|\tau|^{-3}\right),
\end{equation}
where the error term is uniform for $z$ bounded away from the jump contour for $R$.
From \eqref{5JR} and \eqref{5R00_s}, for $ z\in\partial U(0,\delta)\cup\partial U(1,\delta)$, $R^{(1)}$ and $R^{(2)}$ satisfy the jump conditions
\begin{equation}
	R^{(1)}_{+}(z)-R^{(1)}_{-}(z)=J_{R}^{(1)}(z),
\end{equation}
\begin{equation}
    R^{(2)}_{+}(z)-R^{(2)}_{-}(z)=R^{(1)}_{-}(z)J^{(1)}_{R}(z)+J^{(2)}_{R}(z).
\end{equation}
Then we obtain that
\begin{equation}
	R^{(1)}(z)=	\left\{\begin{aligned}
&	\frac{C}{z-1},&\quad z\notin \overline{U(1,\delta)}	, \\	&\frac{C}{z-1}-J_{R}^{(1)}(z),&\quad z\in U(1,\delta),	
	\end{aligned}\right.
\end{equation}
\begin{equation}
	R^{(2)}(z)=	\left\{\begin{aligned}
&	\frac{A}{z}+\frac{C_{1}}{z-1}+\frac{C_{2}}{(z-1)^{2}},&\quad z\notin \overline{U(0,\delta)\cup U(1,\delta)}	, \\	&\frac{A}{z}+\frac{C_{1}}{z-1}+\frac{C_{2}}{(z-1)^{2}}-R^{(1)}(z)J^{(1)}_{R}(z)-J^{(2)}_{R}(z),&\quad z\in U(0,\delta)\cup U(1,\delta),	
	\end{aligned}\right.
\end{equation}
where $A$, $C$, $C_{1}$ and $C_{2}$ are given by 
\begin{equation}\label{5A}
    A=\frac{1}{2}\begin{pmatrix}
          il^{2} & \frac{i(1-\gamma)\Gamma(1+il)}{\Gamma(-il)(2|\tau|^{2})^{2il}} \\
          -\frac{i\Gamma(1-il)(2|\tau|^{2})^{2il}}{(1-\gamma)\Gamma(il)} & -il^{2}
       \end{pmatrix},
\end{equation}
\begin{equation}
    C=e^{-\frac{\pi i}{4}}\begin{pmatrix}
        0 & e^{i\tau^{2}}\frac{\sqrt{\pi}(1-\gamma)^{\frac{5}{4}}(1+\gamma)^{\frac{1}{4}}}{\gamma\Gamma(i(k+l))}(2|\tau|^{2})^{i(k+l)}\\ -i(k+l)e^{-i\tau^{2}}\frac{\gamma\Gamma(i(k+l))}{2\sqrt{\pi}(1-\gamma)^{\frac{5}{4}}(1+\gamma)^{\frac{1}{4}}}(2|\tau|^{2})^{-i(k+l)} & 0
    \end{pmatrix},
\end{equation}
    \begin{equation}\label{5B1B2}
     C_{1}=il(k+l)\sigma_{3},\quad C_{2}=\begin{pmatrix}
        -\frac{i}{4}(k+l)(k+l-i) & 0 \\ 0 & \frac{i}{4}(k+l)(k+l+i)
    \end{pmatrix}.
    \end{equation}

Expanding $R^{(1)}$ and $R^{(2)}$ into the Laurent expansion at infinity, as $\tau\to-\infty$, we obtain the asymptotics for $R_{1}$ and $R_{2}$:
\begin{equation}\label{5R1}
	R_{1}=\frac{C}{|\tau|}+\frac{A+C_{1}}{|\tau|^{2}}+O(|\tau|^{-3}),\quad R_{2}=\frac{C}{|\tau|}+\frac{C_{1}+C_{2}}{|\tau|^{2}}+O(|\tau|^{-3}).
\end{equation}
Then, $\Psi$ can be expressed in the following form
\begin{equation}
    \Psi(z)=\left[I+\frac{\Psi_{1}}{z}+\frac{\Psi_{2}}{z^{2}}+O(z^{-3})\right]z^{-ik\sigma_{3}},\quad z\to\infty,
\end{equation}
where
\begin{equation}\label{5Y1Y2}
\Psi_{1}=P_{1}^{(\infty)}+R_{1},\quad\Psi_{2}=R_{2}+P_{2}^{(\infty)}+R_{1}P_{1}^{(\infty)}.
\end{equation}
As $\tau\to-\infty$, from \eqref{def_H}, \eqref{5N1}, \eqref{5R1}, \eqref{5Y1Y2}, \eqref{expression_u} and \eqref{expression_yH}, we obtain the asymptotics of $\sigma_{IV}$, $u$ and $y$ for $\gamma\in(-1,1)$, as given in \eqref{th5H}, \eqref{th5u} and \eqref{th5y}.

\subsection{Asymptotic analysis of the Painlev\'e IV equation for $\gamma=-1$ as $\tau\to-\infty$}

Introduce the $g$-function
\begin{equation}
    g(z)=z^{\frac{1}{2}}\left(z-\frac{4}{3}\right)^{\frac{3}{2}},
\end{equation}
where $\arg z\in\left(0,2\pi\right)$ and $\arg\left(z-\frac{4}{3}\right)\in(0,2\pi)$. Then $g(z)$ is analytic in $\mathbb{C}\setminus\left[0,\frac{4}{3}\right]$ and has the following asymptotics as $z\to\infty$,
\begin{equation}
    g(z)=z^{2}-2z+\frac{2}{3}+\frac{4}{27z}+\frac{2}{27z^{2}}+O(z^{-3}).
\end{equation}
Define
\begin{equation}
    \Psi(z)=e^{-\frac{i\tau^{2}}{3}\sigma_{3}}\left(e^{-\frac{\pi i}{4}}|\tau|\right)^{ik\sigma_{3}}\Phi\left(e^{-\frac{\pi i}{4}}|\tau|z,e^{-\frac{\pi i}{4}}\tau\right)e^{\frac{i\tau^{2}}{2}g(z)\sigma_{3}},
\end{equation}
where $\Phi$ solves the RH problem in Appendix \ref{PainleveIV} with the parameters $\Theta=0$ and $\Theta_{\infty}=ik$ and the Stokes multipliers $s_{1}=\frac{\gamma}{1-\gamma}$, $s_{2}=s_{3}=0$ and $s_{4}=-\frac{\gamma}{1-\gamma}$. Then $\Psi$ solves the following RH problem.

\subsubsection*{RH problem for $\Psi$}
\begin{description}
	\item(1)
    $\Psi(z)$ is analytic for $z\in\mathbb{C}\setminus \left([0,\frac{4}{3}]\cup e^{\frac{\pi i}{4}}\mathbb{R}_{+}\cup e^{-\frac{\pi i}{4}}\mathbb{R}_{+}\right)$.
    
\item(2)
 $\Psi(z)$ satisfies the following jump condition
\begin{equation}
	\Psi_{+}(z)=\Psi_{-}(z)\left\{\begin{aligned}
    & e^{-i\tau^{2}g_{-}(z)\sigma_{3}}, &\quad z\in (0,\frac{4}{3} ), \\
	   & \begin{pmatrix}
	   1 & 0 \\ -\frac{1}{2}e^{i\tau^{2}g(z)} & 1
	\end{pmatrix}, &\quad z\in e^{\frac{\pi i}{4}}\mathbb{R}_{+},  \\
	  & \begin{pmatrix}
	        1 & \frac{1}{2}e^{-i\tau^{2}g(z)} \\ 0 & 1
	    \end{pmatrix}2^{-\sigma_{3}}, &\quad z\in e^{-\frac{\pi i}{4}}\mathbb{R}_{+}.
	\end{aligned}\right.
\end{equation}
\item(3)
As $z \to\infty$, $\Psi(z)=\left[I+O\left(z^{-1}\right)\right]z^{-ik\sigma_{3}}$, where $\arg z\in(-\frac{\pi }{4},\frac{7\pi}{4})$.

\item(4)
As $z\to0$, $\Psi(z)=O(\ln z)$.
\end{description}

\subsubsection{Deformation of the jump contour}
Define 
\begin{figure}
    \centering
    \includegraphics[width=0.45\linewidth]{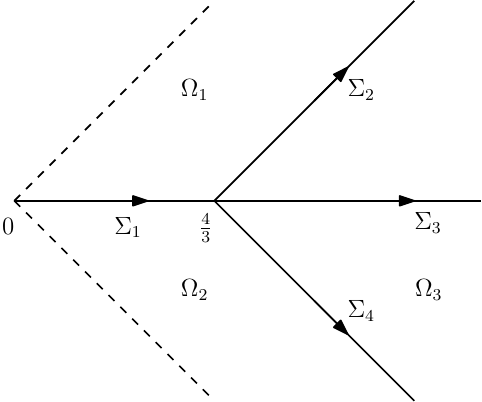}
    \caption{Deformation of the jump contour}
    \label{f5_1}
\end{figure}
\begin{equation}
	T(z)=
	\left\{\begin{aligned}
		&\Psi(z)\begin{pmatrix}
			1&0\\
			-\frac{1}{2}e^{i\tau^{2}g(z)} &1
		\end{pmatrix},&\quad z\in \Omega_{1},\\
      &\Psi(z)2^{\sigma_{3}}\begin{pmatrix}
			1& -\frac{1}{2}e^{-i\tau^{2}g(z)}\\ 0 & 1
		\end{pmatrix},&\quad z\in \Omega_{2} ,\\
        &\Psi(z)2^{\sigma_{3}}, &\quad z\in\Omega_{3}, \\
       & \Psi(z) &\quad elsewhere,
	\end{aligned}\right.
\end{equation}
where the regions $\Omega_{1}$, $\Omega_{2}$ and $\Omega_{3}$ are illustrated in Figure \ref{f5_1}. Then $T$ solves the following RH problem.

\subsubsection*{RH problem for $T$}
\begin{description}
	\item(1)
    $T(z)$ is analytic for $z\in\mathbb{C}\setminus \Sigma_{T}$, where $\Sigma_{T}$ is shown in Fig \ref{f5_1}.

\item(2)
$T_{+}(z)=T_{-}(z)J_{T}(z)$, for $z\in\Sigma_{T}$, where
\begin{equation}\label{5JT_1}
	J_{T}(z)=\left\{\begin{aligned}
	  &    \begin{pmatrix}
		0 & 1 \\ -1 & 2e^{i\tau^{2}g_{-}(z)}
		\end{pmatrix}, &\quad z\in\Sigma_{1},   \\
    &	\begin{pmatrix}
			1	& 0\\
			-\frac{1}{2}e^{i\tau^{2}g(z)} &1
		\end{pmatrix}, &\quad z\in\Sigma_{2},	\\
      &  2^{-\sigma_{3}},& \quad z\in\Sigma_{3},\\
   & \begin{pmatrix}
        1 & \frac{1}{2}e^{-i\tau^{2}g(z)} \\
        0& 1
    \end{pmatrix}, & \quad z\in\Sigma_{4}.
	\end{aligned}\right.
\end{equation}

\item(3)
  As $z\to\infty$, $T(z)= [I+O\left(z^{-1}\right)]z^{-ik\sigma_{3}}$.

 \item(4)
As $z\to0$, $T(z)=O(\ln z)$.
\end{description}

\subsubsection{Global parametrix}
From \eqref{5JT_1}, we have $J_{T}(z)\to I$, as $\tau\to-\infty$ for $z\in\Sigma_{T}\setminus(\Sigma_{1}\cup\Sigma_{3})$. As $\tau\to-\infty$, it is expected that $T$ can be approximated by a solution to the following RH problem with constant jump matrices along the line segment $(0,+\infty)$. 

\subsubsection*{RH problem for $P^{(\infty)}$}
\begin{description}
	\item(1)
    $P^{(\infty)}(z)$ is analytic for $z\in \mathbb{C}\setminus [0,+\infty)$.
   
\item(2)
$P^{(\infty)}(z)$ satisfies the jump condition
\begin{equation}
        P^{(\infty)}_{+}(z)=P^{(\infty)}_{-}(z)\left\{\begin{aligned}
          & \begin{pmatrix}
			0	& 1 \\
			-1 & 0
		\end{pmatrix},  &\quad z\in \left(0,\frac{4}{3}\right),  \\
      &    2^{-\sigma_{3}},   & \quad z\in \left(\frac{4}{3},+\infty\right).
        \end{aligned}\right.
    \end{equation}
    
\item(3)
 As $z\to\infty$, $P^{(\infty)}(z)=[I+O(z^{-1})]z^{-ik\sigma_{3}}$. 
\end{description}

Then the solution to the above RH problem can be constructed as follows:
\begin{equation}\label{5N_1} 
    P^{(\infty)}(z)=d_{\infty}^{-\sigma_{3}}P_{0}^{(\infty)}(z)d^{\sigma_{3}}(z),
\end{equation}
where 
\begin{equation}\label{5P_0infty_1}
    P_{0}^{(\infty)}(z)=\frac{1}{\sqrt{2}}\begin{pmatrix}
        1 & i \\ i & 1 
    \end{pmatrix}\left(\frac{z-\frac{4}{3}}{z}\right)^{\frac{\sigma_{3}}{4}}\frac{1}{\sqrt{2}}\begin{pmatrix}
        1 & -i \\ -i & 1
    \end{pmatrix},
\end{equation}
and $d(z)$ is the Szeg\H{o} function
\begin{equation}\label{5D_1}
d(z)=\left(\frac{\sqrt{z-\frac{4}{3}}-\sqrt{z}}{\sqrt{z-\frac{4}{3}}+\sqrt{z}}\right)^{ik},
\end{equation}
with the constant $k=\frac{\ln2}{2\pi}$; see \cite{KMAV2004,Szego1975}. The constant $d_{\infty}$ is defined by
\begin{equation}\label{5D_infty_1}
    d_{\infty}=\frac{1}{\sqrt{2}}3^{-ik}.
\end{equation}
The branches of the functions are chosen by specifying
\begin{equation}
    \arg z\in(0,2\pi), \quad \arg\left(z-\frac{4}{3}\right)\in (0,2\pi),
\end{equation}
and 
\begin{equation}
\arg\left(\frac{\sqrt{z-\frac{4}{3}}-\sqrt{z}}{\sqrt{z-\frac{4}{3}}+\sqrt{z}}\right)\in(-\pi,\pi).
\end{equation}

\subsubsection{Local parametrix near $z=0$}
The local parametrix $P^{(0)}$ satisfies the following RH problem.

\subsubsection*{RH problem for $P^{(0)}$}
\begin{description}
	\item(1)
    $P^{(0)}(z)$ is analytic for $z\in U(0,\delta)\setminus \Sigma_{T}$.
   
\item(2)
$P^{(0)}(z)$ has the same jumps as $T(z)$ on $U(0,\delta)\cap\Sigma_{T}$. 

\item(3)
 On the boundary $\partial U(0,\delta)$, we have 
\begin{equation}\label{5P0N-1_1}
	P^{(0)}(z) P^{(\infty)}(z)^{-1}=I+O\left(\tau^{-2}\right), \quad \tau \to -\infty.
\end{equation}
\end{description}

We define the conformal mapping
\begin{equation}\label{5cm0_1}\begin{aligned}
    \zeta(z)=-\frac{1}{16}|\tau|^{4}g^{2}(z)=-\frac{1}{16}|\tau|^{4}z\left(z-\frac{4}{3}\right)^{3}.
\end{aligned}\end{equation}
Then as $z\to0$, we have
\begin{equation}\label{5Cm0_1}
    \zeta(z)=\frac{4}{27}|\tau|^{4}z+O(z^{2}).
\end{equation}
Let $\Phi^{(\Bes)}$ be the Bessel parametrix with the parameter $\alpha=0$, as given in Appendix \ref{Bes}. Then the solution to the above RH problem can be constructed as follows:
\begin{equation}\label{5P0_1}
	P^{(0)}(z)=E^{(0)}(z)P^{(0)}_{0}(\zeta(z))e^{\frac{i}{2}|\tau|^{2}g(z)\sigma_{3}},\quad z\in U(0,\delta),
\end{equation}
where 
\begin{equation}
    P^{(0)}_{0}(z)=P^{(-1)}_{0}(z)\sigma_{1},
\end{equation}
with $P_{0}^{(-1)}(z)$ given in \eqref{2P0-1_1} and 
\begin{equation}\label{5E0_1}
	E^{(0)}(z)=\left\{\begin{aligned}
	    &P^{(\infty)}(z)\sigma_{1}\frac{1}{\sqrt{2}}\begin{pmatrix}
	    1 & -i \\ -i & 1 
	\end{pmatrix}\zeta(z)^{\frac{\sigma_{3}}{4}}(2\pi)^{\frac{\sigma_{3}}{2}}, & \quad \arg z\in(0,\pi),\\ 
    &P^{(\infty)}(z)\sigma_{3}\frac{1}{\sqrt{2}}\begin{pmatrix}
	    1 & -i \\ -i & 1 
\end{pmatrix}\zeta(z)^{\frac{\sigma_{3}}{4}}(2\pi)^{\frac{\sigma_{3}}{2}}, & \quad \arg z\in(-\pi,0).
	\end{aligned}\right.
\end{equation}
It follows from \eqref{5N_1} and \eqref{5Cm0_1} that $E^{(0)}(z)$ is analytic for $z\in U(0,\delta)$. From \eqref{5N_1}, \eqref{5P0_1}-\eqref{5E0_1} and \eqref{Bes00}, as $\tau\to-\infty$, we have \eqref{5P0N-1_1}.

\subsubsection{Local parametrix near $z=\frac{4}{3}$}
The local parametrix $P^{\left(\frac{4}{3}\right)}$ satisfies the following RH problem.

\subsubsection*{RH problem for $P^{\left(\frac{4}{3}\right)}$}
\begin{description}
	\item(1)
    $P^{\left(\frac{4}{3}\right)}(z)$ is analytic for $z\in U(\frac{4}{3},\delta)\setminus \Sigma_{T}$.

\item(2)
 $P^{\left(\frac{4}{3}\right)}(z)$ has the same jumps as $T(z)$ on $U(\frac{4}{3},\delta)\cap\Sigma_{T}$.
 
\item(3)
 On the boundary $\partial U(\frac{4}{3},\delta)$,  we have 
\begin{equation}\label{5PaN-1_1}
	P^{\left(\frac{4}{3}\right)}(z)P^{(\infty)}(z)^{-1}=I+O\left(\tau^{-2}\right), \quad \tau \to -\infty.
\end{equation}

\end{description}

We define the conformal mapping
\begin{equation}\label{5cma_1}
    \zeta(z)=\left(\frac{3i}{4}|\tau|^{2}\right)^{\frac{2}{3}}z^{\frac{1}{3}}\left(z-\frac{4}{3}\right).
\end{equation}
The branches are chosen so that $\zeta(z)$ is analytic in $U(\frac{4}{3},\delta)$ and $\zeta(z)$ has the asymptotics
\begin{equation}\label{5Cma_1}
    \zeta(z)=-\left(\frac{3}{4}|\tau|^{4}\right)^{\frac{1}{3}}\left(z-\frac{4}{3}\right)\left(1+O\left(z-\frac{4}{3}\right)\right),\quad z\to\frac{4}{3}.
\end{equation}
Let $\Phi^{(\Ai)}$ be the Airy parametrix, as given in Appendix \ref{Airy}. Then the solution to the above RH problem can be constructed as follows:
\begin{equation}\label{5Pa_1}
    P^{\left(\frac{4}{3}\right)}(z)=E^{\left(\frac{4}{3}\right)}(z)P^{\left(\frac{4}{3}\right)}_{0}(\zeta(z))e^{\frac{i}{2}\tau^{2}g(z)\sigma_{3}}, \quad z\in U(\frac{4}{3},\delta),
\end{equation}
where
\begin{equation}
   P^{\left(\frac{4}{3}\right)}_{0}(z)=\left\{\begin{aligned}
   &  \Phi^{(\Ai)}(z)2^{-\frac{\sigma_{3}}{2}}\begin{pmatrix}
       0 & 1 \\ -1 & 0
   \end{pmatrix},   &\quad \Im z>0,  \\
    &  \Phi^{(\Ai)}(z)2^{-\frac{\sigma_{3}}{2}},  &\quad \Im z<0 ,
   \end{aligned}\right.
\end{equation}
and
\begin{equation}\label{5Ea_1}
    E^{\left(\frac{4}{3}\right)}(z)=\left\{\begin{aligned}
    &   P^{(\infty)}(z)2^{\frac{\sigma_{3}}{2}}\frac{1}{\sqrt{2}}\begin{pmatrix}
        1 & -i \\ -i & 1
\end{pmatrix}\zeta(z)^{\frac{\sigma_{3}}{4}},  &\quad \arg z\in(0,\pi),  \\
    &  P^{(\infty)}(z)2^{-\frac{\sigma_{3}}{2}}\begin{pmatrix}
        0 & -1 \\ 1 & 0
    \end{pmatrix}\frac{1}{\sqrt{2}}\begin{pmatrix}
        1 & -i \\ -i & 1
\end{pmatrix}\zeta(z)^{\frac{\sigma_{3}}{4}},  &\quad\arg z\in(-\pi,0).
    \end{aligned}\right.
\end{equation}
It follows from \eqref{5N_1} and \eqref{5Cma_1} that $E^{\left(\frac{4}{3}\right)}(z)$ is analytic for $z\in U(\frac{4}{3},\delta)$. From \eqref{5N_1}, \eqref{5Pa_1}-\eqref{5Ea_1} and \eqref{Ai00}, as $\tau\to-\infty$, we have \eqref{5PaN-1_1}.

\subsubsection{Final transformation}
The final transformation is defined as
\begin{equation}
	R(z)=
	\left\{\begin{aligned}
	&	T(z)P^{(0)}(z)^{-1}, &\quad z\in U(0,\delta)\setminus\Sigma_{T},\\
   &     T(z)P^{\left(\frac{3}{4}\right)}(z)^{-1}, &\quad z\in U(\frac{4}{3},\delta)\setminus\Sigma_{T},\\
   &     T(z)P^{(\infty)}(z)^{-1}  &\quad elsewhere,
	\end{aligned}\right.
\end{equation}
where $P^{(\infty)}$ is defined in \eqref{5N_1}. Then $R$ fulfills the following RH problem.

\subsubsection*{RH problem for $R$}
\begin{description}
	\item(1)
     $R(z)$ is analytic for $z\in\mathbb{C}\setminus \Sigma_{R}$, where the contour is shown in Figure \ref{f5R_1}.
\begin{figure}
    \centering    \includegraphics[width=0.45\linewidth]{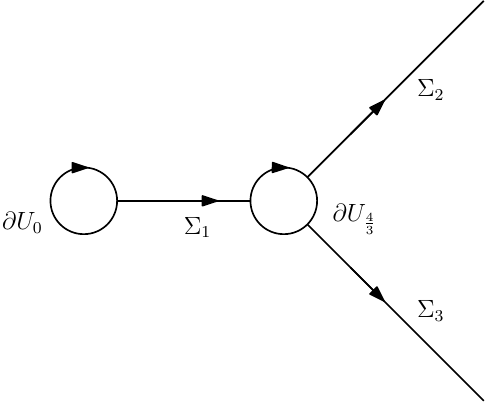}
    \caption{The jump contour of the RH problem for $R$}
    \label{f5R_1}
\end{figure}

\item(2)
$R_{+}(z)= R_{-}(z)J_{R}(z)$, for $z\in\Sigma_{R} $, where
\begin{equation}
	J_{R}(z)=\left\{\begin{aligned}
		&P^{(0)}(z)P^{(\infty)}(z)^{-1}, &\quad z\in \partial U(0,\delta),\\
        &P^{\left(\frac{4}{3}\right)}(z)P^{(\infty)}(z)^{-1}, &\quad z\in \partial U(\frac{4}{3},\delta),\\
      &  P_{-}^{(\infty)}(z) \begin{pmatrix} 
    1 &  0 \\ 2e^{i\tau^{2}g_{-}(z)} & 1
      \end{pmatrix}P_{-}^{(\infty)}(z)^{-1}, &\quad z\in \Sigma_{1},\\
		&P^{(\infty)}(z) \begin{pmatrix} 1 & 0\\-\frac{1}{2}e^{i\tau^{2}g(z)} &1 \end{pmatrix}P^{(\infty)}(z)^{-1}, &\quad z\in \Sigma_{2},\\
       & P^{(\infty)}(z) \begin{pmatrix} 1 & \frac{1}{2}e^{-i\tau^{2}g(z)}\\ 0& 1 \end{pmatrix}P^{(\infty)}(z)^{-1}, &\quad z\in \Sigma_{3}.
	\end{aligned}\right.		
\end{equation}

\item(3)
$R(z )=I+O\left(z^{-1}\right)$, as $z\to\infty$.
\end{description}

From the matching conditions \eqref{5P0N-1_1} and \eqref{5PaN-1_1}, we have as $\tau\to-\infty$,
\begin{equation}\label{5JR_1}
	J_{R}(z)=\left\{\begin{aligned}
  & I+O(\tau^{-2}),&\quad z\in\partial U(0,\delta)\cup\partial U(\frac{4}{3},\delta),\\
	&I+O(e^{-c\tau^{2}}),&\quad z\in\Sigma_{1}\cup\Sigma_{2}\cup\Sigma_{3},
	\end{aligned}\right.
\end{equation}
where $c$ is some positive constant. Then we have as $ \tau\to- \infty$,
\begin{equation}
	R(z)=I+O\left(\tau^{-2}\right),
\end{equation}
where the error term is uniform for $z$ bounded away from the jump contour for $R$.

\subsubsection{Proof of \eqref{th5H_1}, \eqref{th5u_1} and \eqref{th5y_1}}
By tracing back the series of invertible transformations
\begin{equation}
	\Phi\mapsto \Psi \mapsto T \mapsto R,
\end{equation}
we obtain that as $\tau\to-\infty$, for $z\in\mathbb{C}\setminus(\Omega_{1}\cup\Omega_{2}\cup \Omega_{3}\cup U(0,\delta)\cup U(\frac{4}{3},\delta))$,
\begin{equation}\label{5transform_1}
\Phi(\xi;s)=\Phi(e^{-\frac{\pi i}{4}}|\tau|z;e^{-\frac{\pi i}{4}}\tau)=e^{\frac{i\tau^{2}}{3}\sigma_{3}}(e^{-\frac{\pi i}{4}}|\tau|)^{-ik\sigma_{3}}\Psi(z)e^{-\frac{i\tau^{2}}{2}g(z)\sigma_{3}}, 
\end{equation}
where
\begin{equation}\label{5transform0_1}
    \Psi(z)=R(z)P^{(\infty)}(z),
\end{equation}
with $P^{(\infty)}$ defined in \eqref{5N_1} and $\Omega_{i}$, for $i=1,2,3$, are given in Figure \ref{f5_1}. As $z\to\infty$, we have the asymptotics of $P^{(\infty)}(z)$,
\begin{equation}\label{5P00_1}
    P^{(\infty)}(z)=\left[I+\frac{P_{1}^{(\infty)}}{z}+\frac{P^{(\infty)}_{2}}{z^{2}}+O(z^{-3})\right]z^{-ik\sigma_{3}},
\end{equation}
where 
\begin{equation}\label{5N1N2}
    P_{1}^{(\infty)}=\begin{pmatrix}
        \frac{2ik}{3} & \frac{i}{3}d^{-2}_{\infty}\\
        -\frac{i}{3}d^{2}_{\infty} & -\frac{2ik}{3}
    \end{pmatrix},\quad 
    P_{2}^{(\infty)}=\begin{pmatrix}
       \frac{1}{18}-\frac{2k^{2}}{9}+\frac{ik}{3} & \frac{2}{9}(k+i)d^{-2}_{\infty} \\
       \frac{2}{9}(k-i)d^{2}_{\infty} & \frac{1}{18}-\frac{2k^{2}}{9}-\frac{ik}{3}
    \end{pmatrix},
\end{equation}
with $d_{\infty}$ given in \eqref{5D_infty_1}. Then we expand $R$ as $z\to\infty$,
\begin{equation}\label{5R00_lambda_1}
R(z)=I+\frac{R_{1}}{z}+\frac{R_{2}}{z^{2}}+O\left(z^{-3}\right).
\end{equation}
 As $\tau\to-\infty$, from the jump condition \eqref{5JR_1}, we have
\begin{equation}
    J_{R}(z)=I+\frac{J_{R}^{(1)}(z)}{\tau^{2}}+O\left(\tau^{-4}\right),
\end{equation}
where for $z\in\partial U(0,\delta)$,
\begin{equation}\label{5J_R0_1}
    J_{R}^{(1)}(z)=\frac{1}{4iz^{\frac{1}{2}}\left(z-\frac{4}{3}\right)^{\frac{3}{2}}}P^{(\infty)}(z)\begin{pmatrix}
        1 & -2i \\ -2i & -1
    \end{pmatrix}P^{(\infty)}(z)^{-1},
\end{equation}
 for $z\in\partial U(\frac{4}{3},\delta)$,
    \begin{equation}\label{5J_a_1}  
   J_{R}^{(1)}(z)=\left\{ \begin{aligned}
   & \frac{1}{36iz^{\frac{1}{2}}\left(z-\frac{4}{3}\right)^{\frac{3}{2}}}P^{(\infty)}(z)\begin{pmatrix}
        1 & 12i \\ 3i & -1
    \end{pmatrix}P^{(\infty)}(z)^{-1},&\quad \Im z>0,\\
     & \frac{1}{36iz^{\frac{1}{2}}\left(z-\frac{4}{3}\right)^{\frac{3}{2}}}P^{(\infty)}(z)\begin{pmatrix}
        1 & 3i \\ 12i & -1
    \end{pmatrix}P^{(\infty)}(z)^{-1},&\quad \Im z<0.
   \end{aligned}\right.\end{equation}
Here $P^{(\infty)}$ is given in \eqref{5N_1}.
Thus, as $\tau\to-\infty$, we have
\begin{equation}\label{5R00t_1}
	R(z)=I+\frac{R^{(1)}(z)}{\tau^{2}}+O\left(\tau^{-4}\right),
\end{equation}
where the error term is uniform for $z$ bounded away from the jump contour for $R$. 
Moreover, since the coefficient $R^{(1)}$ in \eqref{5R00t_1} satisfies the jump condition 
\begin{equation}
	R^{(1)}_{+}(z)-R^{(1)}_{-}(z)=J_{R}^{(1)}(z),\quad z\in\partial U(0,\delta)\cup\partial U(\frac{4}{3},\delta),
\end{equation}
we obtain that
    \begin{equation}
	R^{(1)}(z)=	\left\{\begin{aligned}
	&\frac{A}{z}+\frac{B_{1}}{z-\frac{4}{3}}+\frac{B_{2}}{\left(z-\frac{4}{3}\right)^{2}},&\quad z\notin \overline{U(0,\delta)\cup U(\frac{4}{3},\delta)	}, \\	&\frac{A}{z}+\frac{B_{1}}{z-\frac{4}{3}}+\frac{B_{2}}{\left(z-\frac{4}{3}\right)^{2}}-J_{R}^{(1)}(z),&\quad z\in U(0,\delta)\cup U(\frac{4}{3},\delta),	
	\end{aligned}\right.
\end{equation}
where the coefficients $A$, $B_{1}$ and $B_{2}$ are given by
 \begin{equation}
       A=\frac{3}{32}\begin{pmatrix}
           -i & d_{\infty}^{-2}\\
           d_{\infty}^{2} & i
       \end{pmatrix},
    \end{equation}
   \begin{small}
     \begin{equation}
        B_{1}=\frac{1}{96}
            \begin{pmatrix}
      -7i-48ik^{2} & d_{\infty}^{-2}[-48ik+7-48k^{2}]\\
      d_{\infty}^{2}[48ik+7-48k^{2}] & 7i+48ik^{2}
    \end{pmatrix},
    \end{equation}   
   \end{small}
   and
     \begin{equation}
       B_{2}=\frac{1}{72}\begin{pmatrix}
           5i & 5d_{\infty}^{-2}\\
            5d_{\infty}^{2} & -5i
       \end{pmatrix}.
    \end{equation}
Here $d_{\infty}$ is given in \eqref{5D_infty_1}.
Expanding $R^{(1)}$ into the Laurent expansion at infinity, as $\tau\to-\infty$, we obtain the asymptotics of $R_{1}$ and $R_{2}$:
\begin{equation}\label{5R1R2_1}
	R_{1}=\frac{1}{\tau^{2}}(A+B_{1})+O(\tau^{-4}),  
\quad
    R_{2}=\frac{1}{\tau^{2}}\left(\frac{4}{3}B_{1}+B_{2}\right)+O(\tau^{-4}).
\end{equation}
From \eqref{5transform0_1}, \eqref{5P00_1} and \eqref{5R00_lambda_1}, the asymptotics of $\Psi$ can be expressed in the following form
\begin{equation}
    \Psi(z)=\left[I+\frac{\Psi_{1}}{z}+\frac{\Psi_{2}}{z^{2}}+O(z^{-3})\right]z^{-ik\sigma_{3}},\quad z\to\infty,
\end{equation}
where the coefficients are defined by
\begin{equation}\label{5Y1Y2_1}
\Psi_{1}=R_{1}+P^{(\infty)}_{1},
\quad 
\Psi_{2}=R_{1}P^{(\infty)}_{1}+R_{2}+P^{(\infty)}_{2},
\end{equation}
with $P^{(\infty)}_{1}$, $P^{(\infty)}_{2}$, $R_{1}$ and $R_{2}$ given in \eqref{5N1N2} and \eqref{5R1R2_1}. 
It follows from \eqref{5transform_1} we have 
\begin{equation}
    \Phi(\xi)=\left[I+\frac{\Phi_{1}}{\xi}+\frac{\Phi_{2}}{\xi^{2}}+O(\xi^{-3})\right]e^{\left(\frac{\xi^{2}}{2}+s\xi\right)\sigma_{3}}\xi^{-ik\sigma_{3}},
\end{equation}
where 
\begin{equation}\label{5Y1_1}
    \Phi_{1}=-\frac{2s^{3}}{27}\sigma_{3}-se^{-\frac{s^{2}}{3}\sigma_{3}}(e^{-\pi i}s)^{-ik\sigma_{3}}\Psi_{1}(e^{-\pi i}s)^{ik\sigma_{3}}e^{\frac{s^{2}}{3}\sigma_{3}}+O(s^{-3}),
\end{equation}
\begin{equation}\label{5Y2_1}\begin{aligned}
    \Phi_{2}=&\frac{2s^{6}}{729}I+\frac{s^{4}}{27}\sigma_{3}+\frac{2s^{4}}{27}e^{-\frac{s^{2}}{3}\sigma_{3}}(e^{-\pi i}s)^{-ik\sigma_{3}}\Psi_{1}(e^{-\pi i}s)^{ik\sigma_{3}}e^{\frac{s^{2}}{3}\sigma_{3}}\sigma_{3} \\
    &+s^{2}e^{-\frac{s^{2}}{3}\sigma_{3}}(e^{-\pi i}s)^{-ik\sigma_{3}}\Psi_{2}(e^{-\pi i}s)^{ik\sigma_{3}}e^{\frac{s^{2}}{3}\sigma_{3}}.
\end{aligned}\end{equation}
As $\tau\to-\infty$, from \eqref{def_H}, \eqref{5Y1Y2_1}, \eqref{5Y1_1}, \eqref{5Y2_1}, \eqref{expression_u} and \eqref{expression_yH}, we obtain the asymptotics of $\sigma_{IV}$, $u$ and $y$ for $\gamma=-1$, as given in \eqref{th5H_1}, \eqref{th5u_1} and \eqref{th5y_1}.

\section*{Acknowledgements} 
The work of Shuai-Xia Xu was supported in part by the National Natural Science Foundation of China under grant numbers  12431008, 12371257 and 11971492, and by  Guangdong Basic and Applied Basic Research Foundation (Grant No. 2022B1515020063). Yu-Qiu Zhao was supported in part by the National Natural Science Foundation of China under grant numbers  11971489 and 12371077. 
\appendix

\begin{appendix}

\section{Airy parametrix}\label{Airy}
As shown in \cite{D1999}, the Airy parametrix $\Phi^{(\Ai)}(\xi)$ satisfies the following RH problem.

\subsubsection*{RH problem for $\Phi^{(\Ai)}$}
\begin{description}
	\item(1)
     $\Phi^{(\Ai)}(\xi)$ is analytic in $\mathbb{C}\setminus{\cup^{4}_{i=1}\Sigma_{i}}$, where $\Sigma_{i}$, $i=1,2,\dots,4$, are shown in Figure \ref{fAi}.
     \begin{figure}
         \centering
         \includegraphics[width=0.4\linewidth]{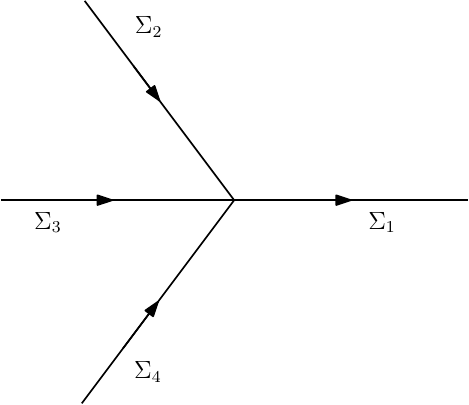}
         \caption{The jump contour for the RH problem $\Phi^{(\Ai)}$}
         \label{fAi}
     \end{figure}
     
\item(2)
 $ \Phi^{(\Ai)}_{+}(\xi)=\Phi^{(\Ai)}_{-}(\xi)J^{(Ai)}_{i}$, for $\xi\in\Sigma_{i}$ and $i=1,2,\dots,4$, where 
 \begin{equation}
     J^{(Ai)}_{1}= \begin{pmatrix}
             1&1\\0 & 1
         \end{pmatrix}, \quad  J_{2}^{(Ai)}=J_{4}^{(Ai)}=\begin{pmatrix}
             1 & 0 \\ 1 & 1
         \end{pmatrix}, \quad J_{3}^{(Ai)}= \begin{pmatrix}
             0 & 1\\ -1& 0
         \end{pmatrix}.
 \end{equation}

\item(3)
As $\xi\to\infty$, 
\begin{equation}\label{Ai00}
    \Phi^{(\Ai)}(\xi)=\xi^{-\frac{\sigma_{3}}{4}}\frac{1}{\sqrt{2}}\begin{pmatrix}
        1 & i \\ i & 1
    \end{pmatrix}\left(I+\frac{1}{48\xi^{\frac{3}{2}}}\begin{pmatrix}
        1 & 6i \\ 6i & -1
    \end{pmatrix}+O(\xi^{-3})\right)e^{-\frac{2}{3}\xi^{\frac{3}{2}}\sigma_{3}}.
\end{equation}
\end{description}

Then $\Phi^{(\Ai)}(\xi)$ can be constructed as follows:
\begin{small}\begin{equation}
    \Phi^{(\Ai)}(\xi)=\sqrt{2\pi}e^{\frac{1}{6}\pi i}\begin{pmatrix}
        1 & 0 \\ 0 & -i
    \end{pmatrix}\left\{\begin{aligned}
   &   \begin{pmatrix}
          \Ai(\xi) & \Ai(e^{-\frac{2\pi i}{3}}\xi) \\
          \Ai'(\xi) & e^{-\frac{2\pi i}{3}}\Ai'(e^{-\frac{2\pi i}{3}} \xi)
      \end{pmatrix}e^{-\frac{\pi i}{6}\sigma_{3}},   & \arg \xi\in(0,\frac{2\pi}{ 3}),  \\
    &  \begin{pmatrix}
          \Ai(\xi) & \Ai(e^{-\frac{2\pi i}{3}}\xi)\\
          \Ai'(\xi) & e^{-\frac{2\pi i}{3}}\Ai'(e^{-\frac{2\pi i}{3}}\xi)
      \end{pmatrix}e^{-\frac{\pi i}{6}\sigma_{3}}\begin{pmatrix}
          1 & 0 \\ -1 & 1
      \end{pmatrix},   &  \arg \xi\in\left(\frac{2\pi}{3},\pi\right),\\
    &    \begin{pmatrix}
          \Ai(\xi) & -e^{-\frac{2\pi i}{3}}\Ai(e^{\frac{2\pi i}{3}}\xi)\\
          \Ai'(\xi) & -\Ai'(e^{\frac{2\pi i}{3}}\xi)
      \end{pmatrix}e^{-\frac{\pi i}{6}\sigma_{3}}
     \begin{pmatrix}1 & 0 \\ 1 & 1 \end{pmatrix}, &  \arg \xi \in\left(-\pi,-\frac{2\pi}{3}\right),\\
    &  \begin{pmatrix}
          \Ai(\xi) & -e^{-\frac{2\pi i}{3}}\Ai(e^{\frac{2\pi i}{3}}\xi)\\
          \Ai'(\xi) & -\Ai'(e^{\frac{2\pi i}{3}}\xi)
      \end{pmatrix}e^{-\frac{\pi i}{6}\sigma_{3}}, &  \arg \xi\in\left(-\frac{2\pi}{3},0\right),
    \end{aligned}\right.
\end{equation}
\end{small}
where $\Ai(\xi)$ is Airy function; see \cite[Chapter 9]{Olver}.

\section{Bessel parametrix}\label{Bes}

As shown in \cite{KMAV2004}, the Bessel parametrix $\Phi^{(\Bes)}(\xi)=\Phi^{(\Bes)}(\xi;\alpha)$ with a parameter $\alpha$, satisfies the following RH problem.
\begin{figure}
    \centering
    \includegraphics[width=0.4\linewidth]{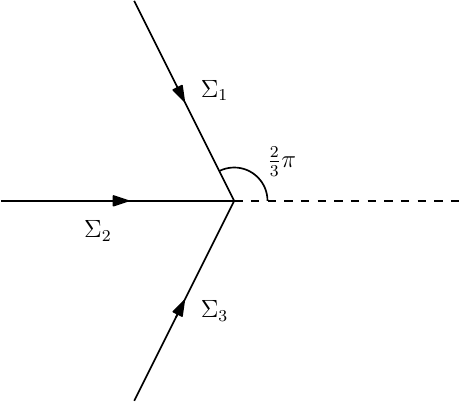}
    \caption{The jump contour for the RH problem $\Phi^{(\Bes)}$}
    \label{fBes}
\end{figure}

\subsubsection*{RH problem for $\Phi^{(\Bes)}$}
\begin{description}
	\item(1)
     $\Phi^{(\Bes)}(\xi)$ is analytic in $\mathbb{C}\setminus{\cup^{3}_{i=1}\Sigma_{i}}$, where $\Sigma_{i}$, $i=1,2,3$, are shown in Figure \ref{fBes}.
     
\item(2)
 $\Phi^{(\Bes)}_{+}(\xi)=\Phi^{(\Bes)}_{-}(\xi)J_{i}^{(\Bes)}$, for $i=1,2,3$, where
 \begin{equation}
     J_{1}^{(\Bes)}=\begin{pmatrix}
             1&0\\e^{\alpha\pi i} & 1
         \end{pmatrix}, \quad J_{2}^{(\Bes)}=\begin{pmatrix}
             0 & 1\\ -1& 0
         \end{pmatrix} \quad J_{3}^{(Bes)}=\begin{pmatrix}
             1&0\\e^{-\alpha\pi i} &1
         \end{pmatrix}.
 \end{equation}
 
\item(3)
As $\xi\to\infty$, 
\begin{equation}
    \Phi^{(\Bes)}(\xi)=\left(2\pi \right)^{-\frac{\sigma_{3}}{2}}\xi^{-\frac{\sigma_{3}}{4}}\frac{1}{\sqrt{2}}\begin{pmatrix}
        1 & i\\i &1
    \end{pmatrix}\left[I+O\left(\xi^{-\frac{1}{2}}\right)\right]e^{2\xi^{\frac{1}{2}}\sigma_{3}}.
\end{equation}

\item(4) 
 For $\alpha<0$, as $\xi\to0$,
\begin{equation}
    \Phi^{(\Bes)}(\xi)=O(|\xi|^{\frac{\alpha}{2}}).
\end{equation}
For $\alpha=0$, as $\xi\to0$,
\begin{equation}
    \Phi^{(\Bes)}(\xi)=O(\ln|\xi|).
\end{equation}
For $\alpha>0$, as $\xi\to0$,
\begin{equation}
    \Phi^{(\Bes)}(\xi)=\left\{\begin{aligned}
      & \begin{pmatrix}
           O(|\xi|^{\frac{\alpha}{2}}) &O(|\xi|^{-\frac{\alpha}{2}}) \\O(|\xi|^{\frac{\alpha}{2}}) &O(|\xi|^{-\frac{\alpha}{2}})
       \end{pmatrix},  &\quad \arg \xi\in(-\frac{2\pi}{3},\frac{2\pi}{3}),  \\  &O(|\xi|^{-\frac{\alpha}{2}}), &\quad \arg \xi\in(-\pi,-\frac{2\pi}{3})\cup(\frac{2\pi}{3},\pi). 
    \end{aligned}\right.
\end{equation}
\end{description}

By using the (modified) Bessel functions of order $\alpha$, $\Phi^{(\Bes)}(\xi)$ can be constructed as follows:
\begin{small}
   \begin{equation}
    \Phi^{(\Bes)}(\xi)=\left\{\begin{aligned}
&        \begin{pmatrix}
            I_{\alpha}\left(2\xi^{\frac{1}{2}}\right) & \frac{i}{\pi}K_{\alpha}\left(2\xi^{\frac{1}{2}}\right) \\2\pi i \xi^{\frac{1}{2}}I^{'}_{\alpha}\left(2\xi^{\frac{1}{2}}\right) & -2\xi^{\frac{1}{2}}K^{'}_{\alpha}\left(2\xi^{\frac{1}{2}}\right)
        \end{pmatrix}, & \arg \xi\in\left(-\frac{2\pi}{3},\frac{2\pi}{3}\right),  \\
     &   \begin{pmatrix}
            \frac{1}{2}H^{(1)}_{\alpha}\left(2(-\xi)^{\frac{1}{2}}\right) & \frac{1}{2}H^{(2)}_{\alpha}\left(2(-\xi)^{\frac{1}{2}}\right)\\ \pi \xi^{\frac{1}{2}}\left(H^{(1)}_{\alpha}\right)'\left(2(-\xi)^{\frac{1}{2}}\right) & \pi \xi^{\frac{1}{2}}\left(H^{(2)}_{\alpha}\right)'\left(2(-\xi)^{\frac{1}{2}}\right)
        \end{pmatrix}e^{\frac{1}{2}\alpha\pi i\sigma_{3}},
         & \arg \xi\in\left(\frac{2\pi}{3},\pi \right),\\
      &   \begin{pmatrix}
             \frac{1}{2}H^{(2)}_{\alpha}\left(2(- \xi)^{\frac{1}{2}}\right) & -\frac{1}{2}H_{\alpha}^{(1)}\left(2(- \xi)^{\frac{1}{2}}\right) \\ -\pi \xi^{\frac{1}{2}}\left(H^{(2)}_{\alpha}\right)'\left(2(- \xi)^{\frac{1}{2}}\right) &\pi \xi^{\frac{1}{2}}\left(H_{\alpha}^{(1)}\right)'\left(2(- \xi)^{\frac{1}{2}}\right)
         \end{pmatrix}e^{-\frac{1}{2}\alpha\pi i\sigma_{3}}, &\arg \xi\in\left(-\pi,-\frac{2\pi}{3}\right),
    \end{aligned}\right.
\end{equation} 
\end{small}
where $I_{\alpha}$ and $K_{\alpha}$ are the modified Bessel functions, and $H^{(1)}_{\alpha}$ and $H^{(2)}_{\alpha}$ are the Hankel functions; see \cite[Chapter 10]{Olver}. Then for $\alpha=0$ and $\arg \xi\in\left(-\frac{2\pi}{3},\frac{2\pi}{3}\right)$, as $\xi\to\infty$, we have 
\begin{small}
\begin{equation}\label{Bes00}
\begin{aligned}
    \Phi^{(\Bes)}( \xi)=&\left(2\pi \right)^{-\frac{\sigma_{3}}{2}}\xi^{-\frac{\sigma_{3}}{4}}\frac{1}{\sqrt{2}}\begin{pmatrix}
        1 &i \\i &1
    \end{pmatrix}\\
    &\left[I+\frac{1}{16 \xi^{\frac{1}{2}}}\begin{pmatrix}
        -1 & -2i \\ -2i &1
    \end{pmatrix}+\frac{1}{512 \xi}\begin{pmatrix}
        -3 & 12i \\-12i & -3
    \end{pmatrix}+O\left( \xi^{-\frac{3}{2}}\right)\right]e^{2 \xi^{\frac{1}{2}}\sigma_{3}}.
\end{aligned}\end{equation}
\end{small}

\section{Confluent hypergeometric parametrix}\label{CHF}
As shown in \cite{IK2008}, the confluent hypergeometric parametrix $\Phi^{(\mathrm{CHF})}( \xi)=\Phi^{(\mathrm{CHF})}( \xi;\beta)$, with a parameter $\beta$, is a solution to the following RH problem.
\begin{figure}
    \centering
    \includegraphics[width=0.45\linewidth]{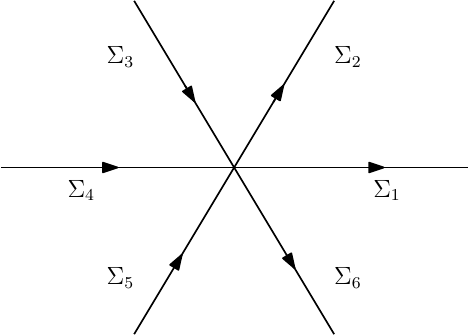}
    \caption{The jump contour for the RH problem for $\Phi^{(\mathrm{CHF})}$}
    \label{fCHF}
\end{figure}

\subsubsection*{RH problem for $\Phi^{(\mathrm{CHF})}$}
\begin{description}
	\item(1)
     $\Phi^{(\mathrm{CHF})}( \xi)$ is analytic in $\mathbb{C}\setminus{\bigcup^{6}_{i=1}\Sigma_{i}}$, where $\Sigma_{i}$, for $i=1,\dots,6$, are shown in Figure \ref{fCHF}.

\item(2)
 $\Phi^{(\mathrm{CHF})}_{+}( \xi)=\Phi^{(\mathrm{CHF})}_{-}( \xi)J_{i}^{(CHF)}$, for  $ \xi\in\Sigma_{i}$ and $i=1,\dots,6$, where
\begin{equation}\begin{aligned}
	J_{1}^{(CHF)}=\begin{pmatrix}
		0 & e^{-\beta\pi i}\\-e^{\beta\pi i} & 0
	\end{pmatrix}, \quad
	J_{2}^{(CHF)}=\begin{pmatrix}
		1&0\\e^{\beta\pi i} & 1
	\end{pmatrix},\quad
	J_{3}^{(CHF)}=\begin{pmatrix}
			1&0\\e^{-\beta\pi i} & 1
	\end{pmatrix},\\\quad
	J_{4}^{(CHF)}=\begin{pmatrix}
	0 & e^{\beta\pi i}\\-e^{-\beta\pi i} & 0
	\end{pmatrix}, \quad
	J_{5}^{(CHF)}=\begin{pmatrix}
		1&0\\e^{-\beta\pi i} & 1
	\end{pmatrix},\quad
	J_{6}^{(CHF)}=\begin{pmatrix}
	1&0\\e^{\beta\pi i} & 1
	\end{pmatrix}.
\end{aligned}\end{equation}

\item(3)
 As $ \xi\to\infty$,
\begin{align}
    \Phi^{(\mathrm{CHF})}( \xi)=\left(I+O( \xi^{-1})\right) \xi^{-\beta\sigma_{3}}e^{-\frac{i \xi}{2}\sigma_{3}}\left\{\begin{aligned}
  &  I, &\quad 0<\arg \xi<\pi,	\\
  &  \begin{pmatrix}
    	0& -e^{\beta\pi i}\\ e^{-\beta\pi i} &0
    \end{pmatrix}, &\quad \pi<\arg \xi<\frac{3}{2}\pi,	\\
    &	\begin{pmatrix}
    		0&-e^{-\beta\pi i}\\e^{\beta\pi i}& 0
    	\end{pmatrix}, &\quad -\frac{\pi}{2}<\arg  \xi<0.
    \end{aligned}\right.
\end{align}

\item(4)
As $ \xi\to 0$, $\Phi^{(\mathrm{CHF})}( \xi)=O(\ln | \xi|)$.
\end{description}

For $ \arg\xi\in(0,\frac{\pi}{3})$, the solution to the RH problem can be constructed by using the confluent hypergeometric function $\psi(a,b; \xi)$  \cite{IK2008}: 
\begin{equation}\label{CHF1}
	\Phi^{(\mathrm{CHF})}( \xi)=\begin{pmatrix}
	\psi(\beta,1,e^{\frac{\pi i}{2}} \xi)e^{\frac{\beta\pi i}{2}} &-\frac{\Gamma(1-\beta)}{\Gamma(\beta)}\psi(1-\beta,1,e^{-\frac{\pi i}{2}} \xi)e^{-\frac{\beta\pi i}{2}} \\
	-\frac{\Gamma(1+\beta)}{\Gamma(-\beta)}\psi(1+\beta,1,e^{\frac{\pi i}{2}} \xi)e^{\frac{3\beta\pi i}{2}} &
	\psi(-\beta,1,e^{-\frac{\pi i}{2}} \xi)e^{\frac{\beta\pi i}{2}}
	\end{pmatrix}e^{-\frac{i \xi}{2}\sigma_{3}},
\end{equation}
where $\psi(a,b; \xi)$ is the unique solution to the Kummer's equation \cite[Chapter 13]{Olver}
\begin{equation}
	 \xi\frac{d^{2}y}{d \xi^{2}}+(b- \xi)\frac{dy}{d \xi}-ay=0,
\end{equation}
characterized
by $\psi(a,b;\xi)\sim\xi^{-a}$. Then as $\xi\to\infty$ and $\arg\xi\in(0,\pi)$, $\Phi^{(\mathrm{CHF})}$ has the following asymptotics,  
\begin{equation}\label{CHF00}
	\Phi^{(\mathrm{CHF})}( \xi)=\left(I+\frac{1}{ \xi}\begin{pmatrix}
		i\beta^{2} & -i\frac{\Gamma(1-\beta)}{\Gamma(\beta)}e^{-\beta\pi i}\\
		i\frac{\Gamma(1+\beta)}{\Gamma(-\beta)}e^{\beta\pi i} &-i\beta^{2}
	\end{pmatrix}+O( \xi^{-2})\right) \xi^{-\beta \sigma_{3}}e^{-\frac{i \xi}{2}\sigma_{3}}.
\end{equation}

\section{Parabolic cylinder parametrix}\label{PC}
The parabolic cylinder parametrix $\Phi^{(PC)}(\xi)=\Phi^{(PC)}(\xi;\nu)$ with a parameter $\nu$, is a solution to the following RH problem.
\subsubsection*{RH problem for $\Phi^{(PC)}$}

\begin{description}
	\item(1)
     $\Phi^{(PC)}(\xi)$ is analytic in $\mathbb{C}\setminus{\cup^{4}_{i=0}\Sigma_{i}}$, where $\Sigma_{i}$, for $i=0,\dots,4$, are shown in Figure \ref{fPC}.
     \begin{figure}
         \centering
         \includegraphics[width=0.45\linewidth]{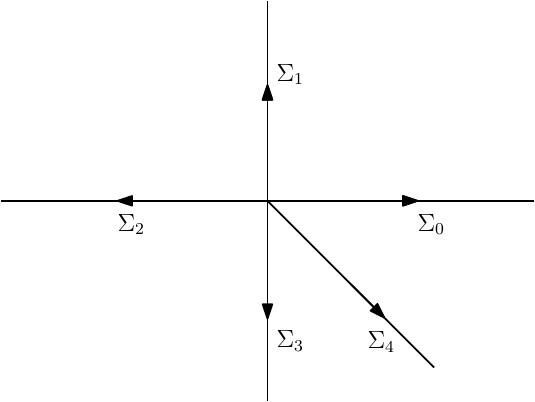}
         \caption{The jump contour for the RH problem for $\Phi^{(PC)}$}
         \label{fPC}
     \end{figure}

\item(2)
 $\Phi^{(PC)}_{+}(\xi)=\Phi^{(PC)}_{-}(\xi)H_{i}$,  for $\xi\in\Sigma_{i}$ and $i=0,\dots,3$, where
\begin{align*}
	H_{0}=\begin{pmatrix}
		1&0 \\ h_{0}&1
	\end{pmatrix}, \quad
	H_{1}=\begin{pmatrix}
		1&h_{1}\\0 & 1
	\end{pmatrix},\quad
	H_{n+2}=e^{i\pi \left(\nu+\frac{1}{2}\right)\sigma_{3}}H_{n}e^{-i\pi\left(\nu+\frac{1}{2}\right)\sigma_{3}}, \quad n=0,1,
\end{align*}
with
\begin{equation}
    h_{0}=-\frac{i\sqrt{2\pi}}{\Gamma(\nu+1)},\quad h_{1}=\frac{\sqrt{2\pi}}{\Gamma(-\nu)}e^{i\pi \nu},\quad 1+h_{0}h_{1}=e^{2\pi i\nu},
\end{equation}
and 
\begin{equation}
    \Phi^{(PC)}_{+}(\xi)=\Phi_{-}^{PC}(\xi)e^{2\pi i \nu\sigma_{3}}, \quad \xi\in \Sigma_{4}.
\end{equation} 
\item(3)
 As $\xi\to\infty$,
\begin{equation}
    \Phi^{(PC)}(\xi)=\begin{pmatrix}
        0&1\\1 &-\xi \end{pmatrix}2^{\frac{\sigma_{3}}{2}}\left(I+O(\xi^{-1})\right)\xi^{-\nu\sigma_{3}}e^{\frac{\xi^{2}}{4}\sigma_{3}},
\end{equation}
where the branch for $\xi^{-\nu}$ is taken such that $\arg \xi\in\left(-\frac{\pi}{4},\frac{7\pi}{4}\right)$.
\end{description}

Then the function
\begin{equation}
    \Phi^{(PC)}(\xi)=\left\{\begin{array}{ll}
       \mathbf{D}(\xi),  &\quad \arg\xi\in(-\frac{\pi}{4},0),  \\
       \mathbf{D}(\xi)H_{0},  &\quad \arg\xi\in(0,\frac{\pi}{2}),\\ 
       \mathbf{D}(\xi)H_{0}H_{1},  &\quad \arg\xi\in(\frac{\pi}{2},\pi),\\ 
       \mathbf{D}(\xi)H_{0}H_{1}H_{2},  &\quad \arg\xi\in(\pi,\frac{3\pi}{2}),\\ 
       \mathbf{D}(\xi)H_{0}H_{1}H_{2}H_{3},  &\quad \arg\xi\in(\frac{3\pi}{2},\frac{7\pi}{4}),
    \end{array}
    \right.
\end{equation}
with
\begin{equation}
    \mathbf{D}(\xi)=2^{-\frac{\sigma_{3}}{2}}\begin{pmatrix}
        D_{-\nu-1}(i\xi) & D_{\nu}(\xi)  \\  iD^{'}_{-\nu-1}(i\xi)  & D^{'}_{\nu}(\xi)
    \end{pmatrix}\begin{pmatrix}
        e^{i\frac{\pi}{2}(\nu+1)} &0\\0&1
    \end{pmatrix},
\end{equation}
where $D_{\nu}(\xi)$ denotes the standard parabolic cylinder function \cite[Chapter 12]{Olver}. 
Then $\Phi^{(PC)}$ has the following asymptotics 
\begin{small}
    \begin{equation}\label{PC00}\begin{aligned}
   \Phi^{(PC)}(\xi)=&\begin{pmatrix}
        0&1\\1 &-\xi \end{pmatrix}2^{\frac{\sigma_{3}}{2}}\left(I+\frac{1}{\xi}\begin{pmatrix}
            0& \nu \\  1&0
        \end{pmatrix}+ \frac{1}{\xi^{2}}\begin{pmatrix}
      \frac{\nu(\nu+1)}{2}  & 0 \\ 0 &-\frac{\nu(\nu-1)}{2}
        \end{pmatrix}+O(\xi^{-3})\right)\xi^{-\nu\sigma_{3}}e^{\frac{\xi^{2}}{4}\sigma_{3}}.
        \end{aligned}\end{equation}\end{small}

\section{RH problem for the Painlev\'e IV equation}\label{PainleveIV}
The matrix-valued function $\Phi(\xi;s)$ with parameters $\Theta$ and $\Theta_{\infty}$ is a solution to the following RH problem; see \cite{FIK2006}.

\subsubsection*{RH problem for $\Phi$ }
\begin{description}
\item(1)
$\Phi(\xi)=\Phi(\xi;s)$ is analytic for $\xi\in\mathbb{C}\setminus{\cup^{4}_{i=1}\Sigma_{i}}$, where $\Sigma_{i}$, $i=1,\dots,4$, are shown in Figure \ref{PIV1}. 
\begin{figure}
    \centering
    \includegraphics[width=0.55\linewidth]{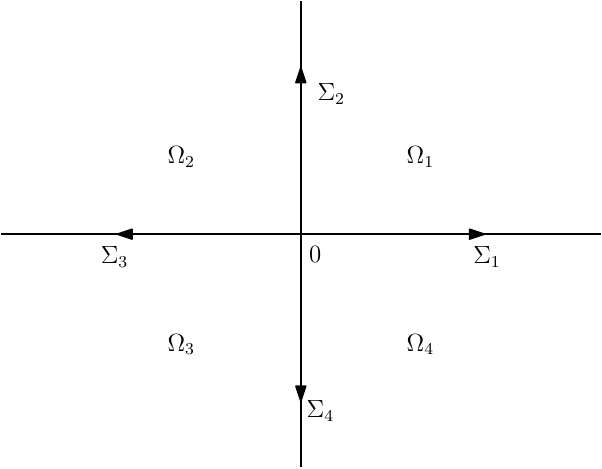}
    \caption{The jump contour of the RH problem for $\Phi$}
    \label{PIV1}
\end{figure}

\item(2)
$\Phi_{+}(\xi)=\Phi_{-}(\xi)S_{i}$, for $\xi\in\bigcup^{3}_{i=1}\Sigma_{i}$ and $\Phi_{+}(\xi)=\Phi_{-}(\xi)S_{4}e^{2\pi i\Theta_{\infty}\sigma_{3}}$ for $\xi\in \Sigma_{4}$, where
\begin{equation}\label{j_P4}
S_{1}=\begin{pmatrix}
    1&0\\s_{1}&1
\end{pmatrix},\quad
S_{2}=\begin{pmatrix}
    1&s_{2}\\0&1
\end{pmatrix},\quad
S_{3}=\begin{pmatrix}
    1&0\\s_{3}&1
\end{pmatrix},\quad
S_{4}=\begin{pmatrix}
    1&s_{4}\\0&1
\end{pmatrix}.
\end{equation}
The Stokes multipliers $s_{i}$ satisfy the following relation
 \begin{equation}
(1+s_{2}s_{3})e^{2\pi i\Theta_{\infty}}+[s_{1}s_{4}+(1+s_{3}s_{4})(1+s_{1}s_{2})]e^{-2\pi i\Theta_{\infty}}=2\cos 2\pi\Theta.
\end{equation}
\item(3)
As $\xi\to\infty$,
\begin{equation}\label{Psiinfty}
	\Phi(\xi)=\left(I+\frac{\Phi_{1}(s)}{\xi}+\frac{\Phi_{2}(s)}{\xi^{2}}+O(\xi^{-3})\right)e^{(\frac{\xi^{2}}{2}+s\xi)\sigma_{3}} \xi^{-\Theta_{\infty}\sigma_{3}},
\end{equation}
where the branch for  $\xi^{\Theta_{\infty}}$ is chosen such that $\arg \xi\in(-\frac{\pi}{2},\frac{3\pi}{2})$.

\item(4)
As $\xi\to 0$, for $\Theta=0$,
\begin{equation}
    \Phi(\xi)=O(\ln|\xi|),
\end{equation}
where the branch is chosen such that $\arg\xi\in\left(-\frac{\pi}{2},\frac{3\pi}{2}\right)$.

\end{description}
Then the solution to the Painlev\'e IV equation $u$, the quantities $y$ and $H$ can be expressed as
\begin{equation}\label{expression_u}
    u(s)=2(\Phi_{1})_{22}(s)-2s-2\frac{(\Phi_{2})_{12}(s)}{(\Phi_{1})_{12}(s)},
\end{equation}
\begin{equation}\label{expression_yH}
    y(s)=-2(\Phi_{1})_{12}(s), \quad H(s)=(\Phi_{1})_{22}(s).
\end{equation}
In our context, we take the parameters $\Theta=0$ and $\Theta_{\infty}=ik$, together with the Stokes multipliers $s_{1}=\frac{\gamma}{1-\gamma}$, $s_{2}=s_{3}=0$ and $s_{4}=-\frac{\gamma}{1-\gamma}$. In this case, we have the lemma.

\begin{lemma}\label{smallnorm}
  For any constant $L>0$, there exists a sufficiently large constant $M>0$ such that the error term in \eqref{Psiinfty} holds as $\xi\to\infty$ uniformly for $M\le e^{\frac{\pi i}{4}}s\le L|\xi|$.
\end{lemma}
\begin{proof}
  Review the RH analysis in Section \ref{4.1}. From the matching condition \eqref{4P0N-1}, for the constants $c_{1},c_{2}>0$, $R(z)$ satisfies a small norm RH problem with the jump satisfying
\begin{equation}
|J_{R}(z)-I|\le\left\{\begin{aligned}
	& c_{1}\tau^{-2},&\quad z\in \partial U(0,\delta),\\
 &c_{1}e^{-c_{2}\tau^{2}}, &\quad z\in  \Sigma_{R}\setminus \partial U(0,\delta),
	\end{aligned}\right.	\end{equation}
uniformly for $\tau\ge M$, where $M>0$ is a large fixed constant. Then we have as $z\to\infty$,
\begin{equation}\label{4expression_R}
    R(z)=I+\frac{1}{2\pi i}\int_{\Sigma_{R}}\frac{R_{-}(w)(J_{R}(w)-I)}{w-z}\mathrm{d}w=I+\frac{R_{1}(\tau)}{z}+\frac{R_{2}(\tau)}{z^{2}}+E(z;\tau),
\end{equation}
where
\begin{equation}
    R_{j}(\tau)=-\frac{1}{2\pi i}\int_{\Sigma_{R}}w^{j-1}R_{-}(w)(J_{R}(w)-I)\mathrm{d}w=O(\tau^{-2j}), \quad j=1,2,
\end{equation}
and the error term
\begin{equation}\label{4E}
    |E(z;\tau)|=\left|\frac{1}{2\pi i z^{2}}\int_{\Sigma_{R}}\frac{w^{2}R_{-}(w)(J_{R}(w)-I)}{w-z}\mathrm{d}w\right|\le\frac{C}{\tau^{4}|z|^{3}},
\end{equation}
with $C$ a positive constant. From \eqref{4PhitoPsi}, \eqref{4TR}, \eqref{R00_z}, \eqref{4R1}, \eqref{4expression_R} and \eqref{4E}, we have
as $\tau=e^{\frac{\pi i}{4}}s\to+\infty$ and $z=\frac{\xi}{s}\to\infty$,
\begin{equation}
\begin{aligned}
	\Phi(\xi;s)=&\Phi\left(e^{-\frac{\pi i}{4}}\tau z;e^{-\frac{\pi i}{4}}\tau\right)=\left(e^{-\frac{\pi i}{4}}\tau\right)^{-ik\sigma_{3}}R(z)P^{(\infty)}(z)e^{-\frac{i\tau^{2}}{2}\varphi(z)\sigma_{3}}
    \\=&\left(I+\frac{\Phi_{1}(s)}{\xi}+\frac{\Phi_{2}(s)}{\xi^{2}}+\mathcal{E}(\xi;s)\right)e^{\left(\frac{\xi^{2}}{2}+s\xi\right)\sigma_{3}}\xi^{-ik\sigma_{3}},
\end{aligned}\end{equation}
where
\begin{equation}\label{Psi1Psi2}
    \Phi_{1}(s)=O(|s|^{-1}), \quad \Phi_{2}(s)=O(|s|^{-2}),
\end{equation}
and 
\begin{equation}
     \mathcal{E}(\xi;s)=O(|s|^{-1}|\xi|^{-3}).
\end{equation}
Then we have that the error term in \eqref{Psiinfty} is uniform for $M\le e^{\frac{\pi i}{4}}s\le L|\xi|$.
\end{proof}

Moreover, following the RH analysis in Section \ref{4.1}, as $e^{\frac{\pi i}{4}}s\to+\infty$ and for any fixed $L>0$, the asymptotics of $\Phi$ is given by
\begin{small}
\begin{equation}\label{psiinfty}\begin{aligned}
        \Phi(\xi;s)=&\left(I+\frac{1}{s\xi}\begin{pmatrix}
            -\frac{k^{2}}{2} & -\frac{(1-\gamma)^{\frac{1}{2}}\Gamma(1-ik)}{2\Gamma(ik)}2^{2ik}s^{2ik}
\\ \frac{\Gamma(1+ik)}{2(1-\gamma)^{\frac{1}{2}}\Gamma(-ik)}2^{-2ik}s^{-2ik} & \frac{k^{2}}{2} \end{pmatrix}+O(|s\xi|^{-2})\right)
\\ &\times e^{^{\left(\frac{\xi^{2}}{2}+s\xi\right)\sigma_{3}}}\xi^{-ik\sigma_{3}},
    \end{aligned}  \end{equation}
\end{small}
  uniformly for all $|\xi|>L|s|$.

\end{appendix}

\end{document}